\documentclass[12pt]{paper}
\usepackage[centertags]{amsmath}
\usepackage{hyperref}
\usepackage{color}
\usepackage{amsfonts}
\usepackage{amssymb}
\usepackage{mathrsfs}
\usepackage{amsthm}
\usepackage{cite}
\usepackage{fullpage}
\usepackage{graphicx}
\usepackage{pgf}
\usepackage{graphics}
\usepackage{tikz}
\usepackage{rotating}
\usepackage{bm}
\usepackage{authblk}
\makeatletter
\renewcommand{\AB@authnote}[1]{\textsuperscript{\normalfont\ignorespaces#1\unskip}}
\makeatother
\IfFileExists{bbold.sty}{\usepackage{bbold}}{}
\usepackage{xcolor}
\usepackage{longtable}

\usepackage{tikz-cd}
\usepackage{tabularray}

\newcommand{\sign}{{\rm Sign} \, }
\newcommand{\res}{{\rm Res} \,}
\newcommand{\Tr}{{\rm Tr} \,}
\newcommand{\ii}{{\rm i} }
\newcommand{\ee}{{\rm e} }
\newcommand{\dd}{{\rm d} }
\newcommand{\jk}{ {\rm JKRes}_{\mathcal{C},\kappa} \,}

\newcommand{\divl}[1]{(#1)}
\newcommand{\patl}[1]{[#1]}

\newtheorem*{exampletwo*}{Example: SU(2)}
\newtheorem*{examplethree*}{Example: SU(3)}

\title{\center Gauge theory meets Klyachko's filtrations:  \\higher rank Donaldson invariants as JK-residues}
\author[1,2,3]{Giulio Bonelli}
\author[4 ]{Aleksei Bykov}
\author[ ]{Ekaterina Sysoeva}
\author[1,2,3]{Alessandro Tanzini}
\affil[1]{SISSA, Via Bonomea 265, 34136 Trieste, Italy}
\affil[2]{INFN, Sezione di Trieste, Trieste, Italy}
\affil[3]{Institute for Geometry and Physics (IGAP), Via Beirut 2, 34136 Trieste, Italy}
\affil[4]{Faculty of Mathematics, University of Vienna, Kolingasse 14-16, 1090, 
Vienna, Austria}

\date{\vspace{-5ex}}

\begin{document}

\numberwithin{equation}{section}
\maketitle
\begin{abstract}
We study equivariant Donaldson--Witten invariants of smooth compact toric surfaces using twisted $U(N)$ gauge theory. The central difficulty is the integration over non-abelian fixed loci, which can have positive dimension. Klyachko's filtrations and bifiltrations provide a finite-dimensional description of these loci and of their point-like instanton compactification. { We provide a path integral argument to reduce to this finite dimensional locus along with a physical interpretation of bifiltrations in terms of the behaviour of gauge connections nearby equivariant divisors and their intersections.} We implement stability by means of a moment map and apply Jeffrey--Kirwan localisation to express the remaining integration as residues of products of Nekrasov partition functions. The construction recovers the rank-two prescription and provides its higher-rank extension. We describe an evaluation algorithm in terms of iterated residues parametrised by flags, examine Weyl symmetry and the cancellation of unstable sectors, and discuss the assumptions needed for a finite non-equivariant limit. Rank-three expansions on $\mathbb{P}^2$ illustrate the method. The full differential-geometric construction and analytic details of the reduction are deferred to a forthcoming work.
\end{abstract}

\tableofcontents

\section{Introduction}

Supersymmetric localisation in four dimensions provides a direct link between gauge theory and topological invariants of four-manifolds. In topologically twisted $\mathcal{N}=2$ theories, correlation functions of protected observables compute Donaldson--Witten invariants and their equivariant extensions \cite{Witten:1988ze}. Localisation reduces the path integral to BPS configurations, but on a compact manifold these configurations can form a non-trivial moduli space. Evaluating the residual integral is therefore an essential part of the calculation. Here we address this problem for smooth compact toric surfaces and gauge groups of arbitrary rank.

In \cite{nekrasov2006localizing} Nekrasov proposed to assemble the partition function on a toric surface from contributions near the fixed points of the torus action. Each neighbourhood contributes a partition function on $\mathbb{C}^2$ \cite{Nekrasov:2002qd}. On non-compact toric surfaces, a framing supplies a global gauge symmetry, and localisation with respect to its Cartan torus reduces the calculation to isolated fixed points \cite{Bonelli:2012ny}. 
This framing is provided by the asymptotic value of the scalar field of the ${\cal N}=2$ vector multiplet at space-time infinity \cite{BellisaiFucitoTanziniTravaglini2000}.
For compact surfaces, this framing is absent and the contributing configurations need not be abelian. According to \cite{nekrasov2006localizing}, the framing dependence of the Nekrasov factors has to be integrated out along a suitable contour. The choice of the contour is a delicate issue. In the rank-two case, suitable deformations of the gauge theory action provide a contour that reproduces the rank-two equivariant Donaldson invariants \cite{Bershtein:2015xfa,Bershtein:2016mxz,Bonelli:2020xps}. This approach, however, does not have an obvious generalisation for higher rank.

In this paper, we do not assume Nekrasov's conjecture beforehand. Instead, we start from the original path integral of the gauge theory, and carefully localise it to the locus of equivariant instantons. The ratio of the fermionic and bosonic determinants over the normal modes yields a finite factor, which relates to the desired product of Nekrasov partition functions, which has to be integrated over.
The difficulty of this computation is rooted in the geometry of the moduli space, which can be identified with the moduli space of equivariant torsion-free sheaves. G\"ottsche, Nakajima and Yoshioka  gave a direct localisation calculation for the rank-two equivariant Donaldson invariants on $\mathbb{P}^2$ \cite{gottsche2008instanton}, in which case the relevant fixed loci are essentially isolated\footnote{See Subsection \ref{ssec:iso-fp}}. In more general situations, equivariant sheaves can instead form positive-dimensional families \cite{kool2011fixed,klyachko1990equivariant}, providing an obstruction to this method. In \cite{gottsche2008instanton}, for the rank-two case the relation between instanton counting and Donaldson invariants was established via wall-crossing for general manifolds. In \cite{Kool2015}, the Euler characteristics of those moduli spaces were computed in some cases. Integrating general observables over these families is substantially harder.

In this paper, we explain how the gauge theory can be used to deal with this integral.
We recast the main ingredients of Klyachko's classification of equivariant sheaves in the differential-geometric language of bundles and connections, so that the filtration data acquire a direct interpretation in the gauge-theory path integral. A filtration specifies the boundary behaviour of the connection along an equivariant divisor. Its description by a flag variety is consistent with the role of flags in surface defects on $\mathbb{C}^2$ \cite{Kanno:2011fw,Bullimore:2014awa,Bonelli:2019lal}. At intersections of divisors, bifiltrations describe the local sheaf data and incorporate point-like instantons at the torus fixed points. 

The essential step is to pass to integration over the full space of bifiltration data, including unstable configurations and without taking the $PGL(N)$ quotient, which removes redundancy from Klyachko's data. We explain how this can be done in the gauge theory. The integral over the full space of bifiltrations can then be evaluated by equivariant localisation with respect to the maximal torus of $PGL(N)$, whose action has only isolated fixed points. This can be understood as a variant of Jeffrey--Kirwan--Witten localisation, but with all necessary ingredients already present in the gauge theory integral. In this light, it is not a surprise that we end up with a Jeffrey-Kirwan residue of the product of Nekrasov's partition functions.
In this way we derive Nekrasov's conjectural formula for arbitrary rank on an arbitrary compact toric manifold, with a gauge-theoretic explanation of the contour prescription. At rank two, the formula reproduces the results of \cite{Bershtein:2015xfa,Bershtein:2016mxz,Bonelli:2020xps}. We explain the construction, analyse the resulting expression and illustrate its implementation at rank three. { The gauge-theory derivation is given at the level of the supersymmetric path integral as described in Section~\ref{sec:sketch}. More details on the differential-geometric contruction are deferred to the companion work~\cite{BonelliToAppear}.}
{ Our gauge-theory derivation is restricted to irreducible connections. We evaluate strictly semistable sectors using the boundary prescription for the full JK expression specified in Section~\ref{sec:math-comparison}; its geometric extension beyond the stable locus is an additional assumption, supported by the checks described below.} In the rank two case it reduces to a universal factor $1/2$ relative to the strictly stable configurations. Evidence for this was already provided for Donaldson invariants in \cite{Bershtein:2015xfa,Bonelli:2020xps} whose non-equivariant limit is in agreement with \cite{gottsche2008instanton}. Further evidence is found in the study of refined {Vafa--Witten} invariants \cite{Khlaif:2026rnb,KhlaifPiolineTanziniRVWToAppear}.

For higher rank, no analogous universal factor has been established, but the JK prescription assigns a weight to each strictly semistable sheaf. Supporting evidence for Donaldson invariants is provided in this paper by the finiteness of non-equivariant limit of rank three results. Further support is given by the 
refined Vafa--Witten calculation of \cite{KhlaifPiolineTanziniRVWToAppear}, in which the JK origin residues, together with the separate mass-sector contributions, reproduce the rank three rational refined invariants. Those additional mass sectors are absent in the Donaldson--Witten theory considered here. Section~\ref{sec:math-comparison} discusses this distinction and the interpretation of the non-coprime rank-three coefficients.

The relation between path integrals and moduli-space geometry extends beyond Donaldson invariants. Circle compactification of five-dimensional gauge theory gives access to $K$-theoretic Donaldson invariants, as studied in \cite{Kim:2025fpz}. With adjoint matter, related constructions yield refined Vafa--Witten invariants on toric surfaces \cite{Khlaif:2026rnb,KhlaifPiolineTanziniRVWToAppear}. Four-dimensional theories with fundamental hypermultiplets instead lead to Segre invariants and their equivariant extensions { \cite{Furrer:2026byd,Dennemann:2026idg,Furrer:2026aea}}. 
We expect the techniques developed in this paper to apply also to those cases. 

The paper is organised as follows. Section~\ref{sec:setup} introduces the twisted gauge theory, its equivariant observables and the localisation equations, including the treatment of central zero modes. Section~\ref{sec:sketch} relates the gauge-theory integral to Klyachko's filtration data and derives the Jeffrey--Kirwan residue representation. Section~\ref{sec:residues} explains its evaluation through iterated residues parametrised by flags, with explicit rank-two and rank-three examples. Section~\ref{sec:analysis} analyses the analytic properties of the results, such as Weyl symmetry, the non-equivariant limit, cancellation of unstable contributions and finiteness at fixed instanton order. Section \ref{app:algorithm} explains some technical details of the computation. Section~\ref{sec:cp2-results} presents the rank-three expansions on $\mathbb{P}^2$ and compares their non-equivariant coefficients with some partial results available in the literature. Appendix~\ref{app:toric} collects the toric geometry conventions.

\paragraph{Acknowledgements.}
We are grateful to M. Bershtein, L. G\"ottsche, H. Nakajima and M. Ronzani for useful discussions. We thank O. Khlaif, M. Kool and B. Pioline for comments on the manuscript.
A.T. is grateful to O. Khlaif and B. Pioline for collaboration on the
related project~\cite{KhlaifPiolineTanziniRVWToAppear}.  
A.B. and E.S. thank SISSA and IGAP for hospitality.
The research of A.B. is supported by the Austrian Science Fund (FWF) \href{https://doi.org/10.55776/EFP6}{10.55776/EFP6}.
The research of G.B. is partly supported by the INFN Iniziativa Specifica ST\&FI.
The research of A.T. is partly supported by the INFN Iniziativa Specifica GAST, INdAM GNFM and  the EU project Caligola (HORIZON-MSCA-2021-SE-01). AI was used for checking the typesetting of the manuscript. The authors assume responsibility for the results herein.

For open access purposes, the authors have applied a CC BY public copyright license to any author accepted manuscript version arising from this submission.

\section{Gauge theory set-up}\label{sec:setup}

We work on a smooth compact toric surface $M$, with K\"ahler form $\omega$ and geometric torus $T=U(1)^2$. The conventions for its infinitesimal generator $V$ are given in Appendix~\ref{app:toric}. We write $\chi=\chi(M)$ for its Euler characteristic. Our conventions for the affine patches $U_{\patl{\ell}}$, invariant divisors $D_{\divl{\ell}}$ and local equivariant weights $\epsilon_i^{\patl{\ell}}$ are collected in Appendix~\ref{app:toric}; indices in $\divl{\ell}$ and $\patl{\ell}$ refer to divisors and patches, respectively, and are read modulo $\chi$.

We fix a smooth complex vector bundle $\mathcal{E}_{\mathrm{top}}$ of rank $N$ with a Hermitian metric.

Let $A$ be a Hermitian connection on $\mathcal{E}_{\mathrm{top}}$, with covariant derivative $\mathcal D$. In a unitary trivialisation, $\mathcal{D}=d-\ii A$, where $A$ is a one-form with values in Hermitian matrices and $F=dA-\ii A\wedge A$.

The remaining fields are differential forms valued in $\mathrm{End}(\mathcal{E}_{\mathrm{top}})$
The bosonic fields are the scalars $\Phi,\bar\Phi$ and the self-dual two-form $B^+$. The fermionic fields are the one-form $\Psi$, scalar $\eta$ and self-dual two-form $\chi^+$. The supercharge $\mathcal{Q}$ acts as
    \begin{equation}
         \begin{aligned}
            &{\cal Q} A=\Psi, &\quad &{\cal Q}\Psi=\ii \,\iota_V F + \mathcal{D}\Phi, &\quad& {\cal Q} \Phi= \ii \,\iota_V\Psi,\\
            &{\cal Q}{\bar\Phi}=\eta, &\quad &{\cal Q}\eta= \ii \iota_V \mathcal{D}{\bar\Phi}+ \ii [\Phi,{\bar\Phi}], \\
            &{\cal Q}\chi^+=B^+, &\quad &{\cal Q} B^+={\rm i} \, \mathcal{L}_V\chi^++\ii [\Phi,\chi^+],
        \end{aligned}
    \end{equation}

Here $\mathcal{L}_V=\mathcal{D}\iota_V+\iota_V\mathcal{D}=-\delta_V$ is the covariant Lie derivative, $\mathcal{D}=d-\ii[A,\cdot]$ is the adjoint covariant derivative and $F$ is the curvature.
    \par We consider the Lagrangian
    \begin{equation} \label{eqn:action}
        \mathcal{L}=\frac{\ii \tau}{4 \pi} \left( \Tr (F\wedge F) - c \, \Tr F \wedge \Tr F \right)+ \gamma \wedge \Tr F + \mathcal{Q}\mathcal{V},
    \end{equation}

where $\tau$ is the complexified coupling, $c$ specifies the linear combination of characteristic classes used to weight the topological sectors, $\gamma\in H^2(M)$ is a source for the first Chern class, and
    \begin{equation}
        \mathcal{V}=-\text{Tr}\big[\ii \chi^{(0,2)}\wedge F^{(2,0)}+\ii \chi (\omega\wedge F - \lambda \, \omega \wedge \omega \, \mathbf{1})  +\Psi  \wedge\star({\cal Q}\Psi)^\dagger \,\big].
    \end{equation}
    \par Following Section~2.1 of \cite{Bershtein:2015xfa}, we write the off-shell representative of the equivariant universal curvature and the equivariant differential as
    \begin{equation}\label{eqn:equivariant-Bianchi}
        \mathbb{F}_{\mathrm{eq}}=F+\Psi+\Phi,
        \qquad (-\mathcal{Q}+\mathcal{D}+\ii\iota_V)\mathbb{F}_{\mathrm{eq}}=0,
        \qquad d_V=d+\ii\iota_V,
    \end{equation}
    where $\mathbb{F}_{\mathrm{eq}}$ is the curvature of the universal equivariant connection (see also (\ref{eqn:uni-curv-eq}).
    We choose an even, $T$-equivariantly closed background class $\Omega\in\Omega_T^{\mathrm{even}}(M)$ in the Cartan model. It is represented by an invariant inhomogeneous form $\Omega=\Omega^{(0)}+\Omega^{(2)}+\Omega^{(4)}$, with polynomial dependence on the equivariant parameters, satisfying $d_V\Omega=0$. Its components specify the equivariant extensions of point, surface and degree-zero insertions. For an invariant polynomial $P$, the descent equations and integrated observables are
    \begin{equation}\label{eqn:equivariant-descent}
        \mathcal{Q}P(\mathbb{F}_{\mathrm{eq}})=d_VP(\mathbb{F}_{\mathrm{eq}}),\qquad
        \mathcal{O}_{\Omega,P}=\int_M[\Omega\wedge P(\mathbb{F}_{\mathrm{eq}})]_{(4)},
        \qquad d_V\Omega=0.
    \end{equation}
    Here $[\cdot]_{(4)}$ selects ordinary form degree four. We limit ourselves to $P(x)=P_2(x)=\tfrac12\Tr x^2$; writing $P_2(\mathbb{F}_{\mathrm{eq}})=\sum_{k=0}^4W_k$ gives
    \begin{equation}\label{eqn:quadratic-descendants}
        \begin{aligned}
            W_0&=\tfrac12\Tr\Phi^2,&
            W_1&=\Tr(\Phi\Psi),&
            W_2&=\Tr(\Phi F+\tfrac12\Psi\wedge\Psi),\\
            W_3&=\Tr(\Psi\wedge F),&
            W_4&=\tfrac12\Tr(F\wedge F),&
            \mathcal{Q}W_k&=dW_{k-1}+\ii\iota_VW_{k+1},
        \end{aligned}
    \end{equation}
    with $W_{-1}=W_5=0$. The \(W_k\) are the descendants for the torus-deformed supercharge. They yield \(Q\)-closed integrated observables when combined with a \(T\)-equivariantly closed background class \(\Omega\), as in (2.5); individual descendants integrated over ordinary cycles need not be \(Q\)-closed.
    
    One can also consider a more general source in the partition function, given by a linear combination $\mathcal{O}=\sum_{n,a}t_{n,a}\mathcal{O}_{\Omega_a,P_n}$, with $P_n(x)=\tfrac1n\Tr x^n$.

    The object of interest is the partition function
    \begin{equation} \label{eqn:Z}
        \mathcal{Z}=\sum_{\mathcal{E}_{\rm top}: c_1(\mathcal{E}_{\rm top})=c_1}\int [\dd A] [\dd \Psi] [\dd \Phi] [\dd {\bar \Phi}] [\dd \eta] [\dd \chi^{+}] [\dd B^{+}] e^{-\int_M\mathcal{L}+\mathcal{O}}.
    \end{equation}

The sum runs over topological bundles with fixed first Chern class $c_1$, and $q=e^{2\pi\ii\tau}$ is the instanton-counting parameter. With $c_1(\mathcal{E}_{\mathrm{top}})=[\Tr F/(2\pi)]$, the topological term already supplies the weight $q^{k_c}$, where
\begin{equation}\label{eqn:topological-charge}
 k_c=-\frac{1}{8\pi^2}\int_M\left[\Tr(F\wedge F)-c\,\Tr F\wedge\Tr F\right]
 =c_2(\mathcal{E}_{\mathrm{top}})+\frac{c-1}{2}\int_Mc_1(\mathcal{E}_{\mathrm{top}})^2.
\end{equation}
The expansions in Section~\ref{sec:cp2-results} use $c=1$, hence powers $q^{c_2}$. We interpret $\mathcal{Z}$ as a formal power series in $q$.

The $\mathcal{Q}$-exact localising term allows us to evaluate the path integral by expanding around its saddle points. Supersymmetry cancels paired bosonic and fermionic fluctuations. After gauge fixing, the remaining integral is over the finite-dimensional moduli space of saddle points, with the measure induced by the unpaired fluctuations.

We first describe the saddle-point equations.

Variation with respect to $B^+$ imposes the Hermitian Yang--Mills (HYM) equations
    \begin{equation} \label{eqn:HYMcon}
        \begin{cases}
            F^{(0,2)}=0 \\
            F^{(1,1)}\wedge \omega =\lambda \, \omega \wedge \omega\,\mathbf{1}_N
        \end{cases}
    \end{equation}

Tracing and integrating the second HYM equation fixes
\begin{equation}\label{eqn:HYM-slope}
 \lambda=\frac{2\pi\int_Mc_1(\mathcal{E}_{\mathrm{top}})\wedge\omega}{N\int_M\omega\wedge\omega}.
\end{equation}

Klyachko's description of equivariant sheaves \cite{klyachko1990equivariant,kool2011fixed} provides an algebraic model for the localisation locus, analogous to the role of the ADHM construction on $\mathbb{C}^2$. We review its relation to gauge theory in Section~\ref{sec:sketch}.

The fermionic tangent equations are the linearisation of \eqref{eqn:HYMcon} (together with their conjugates on the unitary contour),
    \begin{equation} \label{eqn:HYMpsi}
        \begin{cases}
             (\mathcal{D}\Psi)^{(0,2)}=0 \\
            (\mathcal{D}\Psi)^{(1,1)}\wedge \omega = 0
        \end{cases}
    \end{equation}

while variation with respect to $\eta$ gives
    \begin{equation} \label{eqn:univ}
        \mathcal{D} \star \Psi =0 \, .
    \end{equation}

Variation with respect to the scalar fields gives
    \begin{equation} \label{eqn:saddlePhi1}
        \mathcal{D} \star (\ii \iota_V F + \mathcal{D} \Phi)+ \ii [\star \Psi, \Psi] =0
    \end{equation}
    \begin{equation} \label{eqn:saddlePhi2}
        \mathcal{D} \star (\ii \iota_V F + \mathcal{D} \overline{\Phi}) =0
    \end{equation}

    The central constant modes require separate fixing \cite[Section~2.2.1]{Bershtein:2015xfa}. We introduce a shift BRST operator $s_0$ with
    \begin{equation}\label{eqn:central-shift-BRST}
        \begin{gathered}
        s_0\Phi=\kappa_\Phi\mathbf{1},\quad
        s_0\bar\Phi=\kappa_{\bar\Phi}\mathbf{1},\quad
        s_0\eta=\kappa_\eta\mathbf{1},\quad
        s_0\chi^+=\kappa_\chi\omega\mathbf{1},\\
        s_0\kappa_I=0,\quad s_0A=s_0\Psi=s_0B^+=0,\quad
        \mathcal{Q}\kappa_{\bar\Phi}=-\kappa_\eta,\quad
        \mathcal{Q}\kappa_\Phi=\mathcal{Q}\kappa_\eta=\mathcal{Q}\kappa_\chi=0.
        \end{gathered}
    \end{equation}
    Thus $\{\mathcal{Q},s_0\}=0$. With $s_0\bar\kappa_I=\lambda_I$, $s_0\lambda_I=\mathcal{Q}\bar\kappa_I=\mathcal{Q}\lambda_I=0$, add $(\mathcal{Q}+s_0)\nu$, where
    \begin{equation}\label{eqn:central-gauge-fixing}
        \nu=\sum_{I\in\{\Phi,\bar\Phi,\eta,\chi^+\}}
        \bar\kappa_I\int_M[\Tr(I)e^\omega]_{(4)}.
    \end{equation}
    This removes the central scalar and fermion zero modes; the central $B^+$ mode remains a multiplier for the trace HYM constraint. The constant scalar components are fixed to zero. On the irreducible locus, $\ker\mathcal{D}$ on endomorphism-valued scalars consists precisely of constant multiples of $\mathbf{1}$. After identifying scalar-valued four-forms with scalars using the Hodge star, $\mathcal{G}=(\mathcal{D}\star\mathcal{D})^{-1}$ denotes the Green operator on the complement of these central modes, giving the unique gauge-fixed solution
    \begin{equation}
        \Phi=\Phi_0+\Phi_{\Psi}, \bar{\Phi}=\Phi_0.
    \end{equation}
    where
    \begin{equation}\label{eqn:Phi0PhiPsi}
        \Phi_0=  -\ii \mathcal{G} (\mathcal{D} \star \iota_V F),\ \Phi_{\Psi}=-\ii \mathcal{G}[\star \Psi, \Psi].
    \end{equation}

The fermionic correction $\Phi_\Psi$ modifies the scalar reality condition at the saddle point. Convergence is imposed through the integration contour for fluctuations around this saddle.

The remaining localisation equations impose compatibility with the torus action. On sections of $\mathcal{E}_{\mathrm{top}}$, we introduce the lift
\begin{equation}\label{eqn:LVE-Phi}
 L_V^E=\mathcal L_V+\Phi_0,
\end{equation}
where $\Phi_0$ acts by matrix multiplication and $\mathcal L_V=\mathcal D\iota_V+\iota_V\mathcal D$. On $\mathrm{End}(\mathcal E_{\mathrm{top}})$, the induced action is instead $\mathcal L_V+[\Phi_0,\cdot]$; in particular, its central part acts trivially. The lift extends the ordinary Lie derivative $L_V=d\iota_V+\iota_Vd$ to bundle-valued forms \cite{BerlineGetzlerVergne2004}. Its compatibility with the connection is expressed by
\begin{equation}\label{eqn:eq-comm}
 K_V=\mathcal D\Phi_0+\ii\iota_V F,\qquad
 [\mathcal D,L_V^E]=K_V\quad\text{on }\mathcal E_{\mathrm{top}},
\end{equation}
with the right-hand side acting as $[K_V,\cdot]$ on endomorphisms.

The correction $\Phi_\Psi$ in \eqref{eqn:Phi0PhiPsi} is quadratic in fermions. Substituting $\Phi=\Phi_0+\Phi_\Psi$ into the action therefore generates fermionic interactions through both its bosonic and fermionic terms. These interactions must be retained when integrating the zero modes. The equivariance conditions on the connection and its tangent directions are
\begin{equation}\label{eqn:A-eq}
 [\mathcal D,L_V^E]=0,
\end{equation}
\begin{equation}\label{eqn:psi-eq}
 L_V^E\Psi=0.
\end{equation}
Here $\Phi_0$ is determined by \eqref{eqn:Phi0PhiPsi}, rather than an independently prescribed lift.

On the smooth irreducible locus of the HYM moduli space $\mathcal M_{\mathrm{inst}}$, equations~\eqref{eqn:HYMpsi} and \eqref{eqn:univ} identify the fermions with tangent differentials \cite{Witten:1988ze,DonaldsonKronheimer1990}.  Equations~\eqref{eqn:A-eq}--\eqref{eqn:psi-eq} restrict the integral to the equivariant locus $\mathcal M\subset\mathcal M_{\mathrm{inst}}$.

The gauge field and these tangent differentials combine into the connection $\mathbb{A}$ on the universal bundle over $M\times\mathcal M_{\mathrm{inst}}$. Locally, it has a spacetime component $\mathcal{A}$ and a moduli-space component $A_{\mathcal M}$ determined by the gauge slice:
\begin{equation}\label{eqn:universal-connection}
 \mathbb{A}=\mathcal{A}+A_{\mathcal M},\qquad
 \mathbb{F}=d_{\rm tot}\mathbb{A}-\ii\mathbb{A}\wedge\mathbb{A},
 \qquad d_{\rm tot}=d_M+d_{\mathcal M}.
\end{equation}
Its mixed component is $\Psi$, and $\Phi_\Psi$ supplies the component with two moduli-space legs. Thus the universal curvature is (\cite{Witten:1988ze,Dorey:2002ik})

    \begin{equation}
        \label{eqn:uni-curv}\mathbb{F}=F+\Psi+\Phi_{\Psi}.
    \end{equation}

Here $\Psi$ solves \eqref{eqn:HYMpsi}--\eqref{eqn:univ}, with its coefficients interpreted as one-forms on $\mathcal{M}_{\mathrm{inst}}$. Thus $\mathbb{F}$ is a two-form on $M\times\mathcal{M}_{\mathrm{inst}}$. The natural equivariant structure on the universal bundle adds the scalar component $\Phi_0$ \cite{BerlineGetzlerVergne2004}, giving
    \begin{equation}
        \label{eqn:uni-curv-eq}\mathbb{F}_{\mathrm{eq}}=\mathbb{F}+\Phi_0=F+\Psi+\Phi_{\Psi}+\Phi_{0}.
    \end{equation}

This agrees with the off-shell expression in \eqref{eqn:equivariant-Bianchi} after substituting $\Phi=\Phi_0+\Phi_\Psi$. Restricting these expressions to solutions of \eqref{eqn:psi-eq} gives the ordinary and equivariant curvatures of the universal bundle over $M\times\mathcal{M}$.

Equivariant localisation on $\mathcal M_{\mathrm{inst}}$ gives the inverse Euler class of the normal bundle of the fixed locus:
\begin{equation}\label{eqn:detLVE}
 e_T(N_{\mathcal M/\mathcal M_{\rm inst}})^{-1}.
\end{equation}
This is the normal contribution in the localisation formula, with characteristic classes understood on $\mathcal M$. The normal bundle contains the non-equivariant HYM zero modes; the modes tangent to $\mathcal M$ remain to be integrated. Section~\ref{sec:sketch} evaluates that remaining integral using the filtration description.
\section{Sketch of the gauge theory computation} \label{sec:sketch}

The equivariant locus $\mathcal{M}$ need not consist of isolated points, unlike the familiar localisation calculations on $\mathbb{C}^2$ \cite{Nekrasov:2002qd}, $S^4$ \cite{Pestun:2007rz}, or rank-two instanton moduli spaces on $\mathbb{
P}^2$ \cite{gottsche2008instanton}. Instead, it can have positive-dimensional components. { We present the localisation argument at the level of the supersymmetric path integral. The analytic details of the reduction to filtration data will be developed in \cite{BonelliToAppear}. Here we specify the induced measure and residue prescription, and explain the steps entering the reduction. The geometric argument is restricted to the stable locus; the prescription for semistable sectors is discussed in Section~\ref{sec:math-comparison}.}

The equation $F^{(0,2)}=0$ defines a holomorphic structure on $\mathcal{E}_{\mathrm{top}}$, yielding a holomorphic vector bundle $\mathcal{E}$ \cite{DonaldsonKronheimer1990}.  The remaining HYM equation determines a compatible Hermitian connection. The existence and uniqueness of its solutions are determined by the slope-stability condition. Let us recall what it is.

For a torsion-free coherent sheaf $\mathcal F$, its slope is defined by
\begin{equation}\label{eqn:slope-stability}
 \mu_\omega(\mathcal F)=\frac{\int_Mc_1(\mathcal F)\wedge\omega}{\operatorname{rk}\mathcal F},
\end{equation}
We say that $\mathcal{E}$ is slope-stable (respectively, slope-semistable) if for any torsion-free subsheaf $\mathcal{F}\subset \mathcal{E}$ with $ 0<\operatorname{rk}\mathcal F<N$ one has $\mu_\omega(\mathcal F)<\mu_\omega(\mathcal E)$ (respectively, $\mu_\omega(\mathcal F)\leq\mu_\omega(\mathcal E)$). In what follows we drop the word `slope', because we do not consider any other type of stability. We say that a sheaf is strictly semistable if it is semistable but not stable. 

The second HYM equation has a solution if and only if $\mathcal{E}$ is semistable, and it is unique (up to a unitary gauge transformation) whenever $\mathcal{E}$ is stable \cite{Donaldson1985}. The presence of strictly semistable sheaves makes the analysis more ambiguous. In this case, not only is there no one-to-one correspondence between the locally-free sheaves and gauge-equivalence classes of solutions of the HYM equations, but also the moduli space of instantons is singular, the Donaldson invariants are ill-defined and the Donaldson-Witten theory is anomalous. On the algebraic-geometric side, however, a generalisation of the Donaldson invariants can be defined; see e.g. \cite{gottsche2008instanton}. 

We assume in our physical analysis that there are no strictly semi-stable sheaves. However, we expect the result to be valid also when they are present. From \cite{Bonelli:2020xps}, we know that this approach works for $N=2$. For higher $N$, we can see that the semi-stable sheaves produce non-trivial contributions that receive fractional weights, and we can verify finiteness of the non-equivariant limit as a sanity check.

The condition $[\mathcal{D}^{(0,1)},L_V^E]=0$ expresses compatibility of the holomorphic and equivariant structures. The moduli space $\mathcal{M}$ is consequently identified with that of stable equivariant holomorphic bundles. The underlying smooth bundle remains fixed while its compatible holomorphic structure varies. Klyachko's classification \cite{klyachko1990equivariant} provides the description used below.

    \begin{figure}
        \centering
        \begin{tikzcd}
                \mathcal{C}_{\mathrm{hol}}^{\mathrm{eq}}               & {{\mathcal{C}}_{\mathrm{pHYM}}} \arrow[l, hook,blue, "\mu_{\hat{g}}=0"]
                & {{\mathcal{C}}_{\mathrm{pHYM}}^{\mathrm{pgf}}} \arrow[l,  hook,blue]{}{\mathrm{p.g.f.}} \arrow[rr,Rightarrow, no head, loosely dashed,blue]{}{\mathrm{Near}\, \mathcal{C}_{\mathrm{HYM}}^{\mathrm{pgf}}\cong \mathcal{K}_{\mu=0}} &
                &
                \mathcal{K}     \\
                {\mathcal{C}_{\mathrm{HYM}}}  \arrow[u, hook, red,"\mu_{\mathfrak{G}=0}"]
                \arrow[d,->>,red,"\mathfrak{G}"']{}{}       &  & \mathcal{C}_{\mathrm{HYM}}^{\mathrm{pgf}}\arrow[ll,  hook]{}{\mathrm{p.g.f.}} \arrow[d,->>,"SU(N)"']{}{} \arrow[u, hook] {}{\mu_{\tau}=0} \arrow[rr,Rightarrow, no head]&  & \mathcal{K}_{\mu_K=0} \arrow[d,->>,red,"SU(N)"']{}{} \arrow[u, hook,red] {}{\mu_{\mathcal{K}}=0}\\
                \mathcal{M} \arrow[rr, Rightarrow, no head,red] &                                                          & \mathcal{M} \arrow[r,Rightarrow, no head,red]                                                               & \mathcal{K}_s/SL(N) \arrow[r,Rightarrow, no head,red] & \mathcal{K}_{\mu_K=0}^{\rm st}/SU(N)
        \end{tikzcd}

\caption{Configuration spaces of holomorphic connections and their linear-algebraic counterparts. Labels on inclusion arrows specify the imposed conditions. Arrows labelled by a group denote quotient maps; the dashed double line denotes a local isomorphism. The abbreviation `p.g.f.' means partial gauge fixing.}
        \label{fig:allTheSpaces}
    \end{figure}
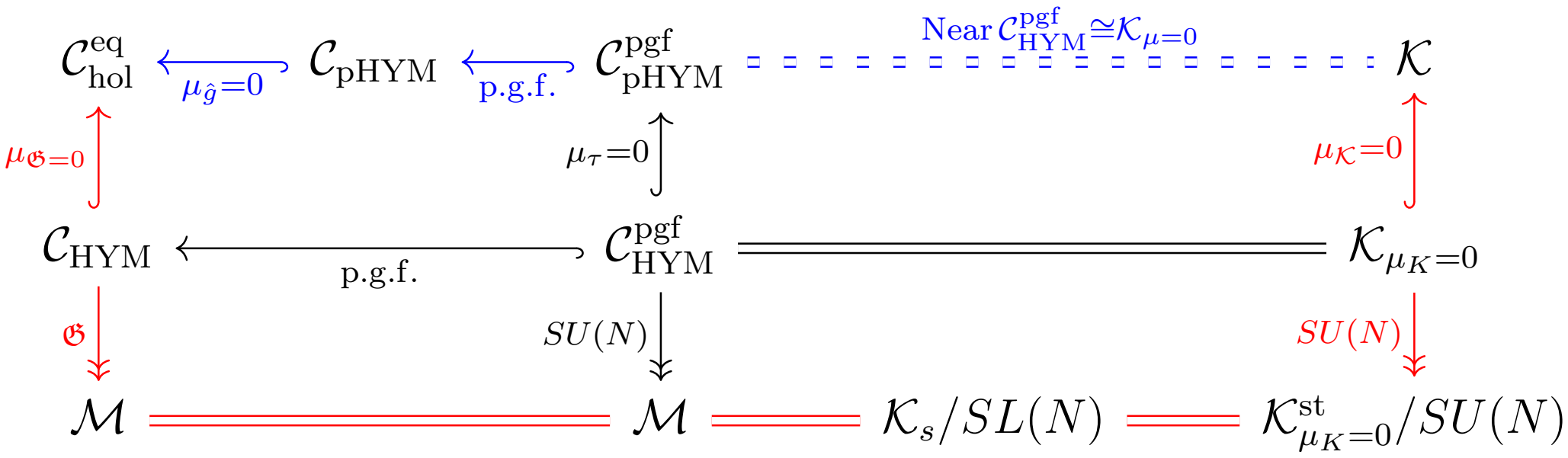

   \subsection{Klyachko's classification of equivariant holomorphic bundles}\label{ss:Klyachko}
We use the divisor and patch conventions of Appendix~\ref{app:toric}.

Klyachko's classification is developed in \cite{Klyachko2002spectral,klyachko1991vector,klyachko1996stable,Klyachko1991moduli,klyachko1990equivariant}; a review for physicists is given in \cite{Knutson:1997yt}. We recall its main ideas in the differential-geometric language of connections.

In a holomorphic trivialisation, $\mathcal{D}^{(0,1)}=\bar\partial$ and
\begin{equation}
    \mathcal{D}^{(1,0)}=\partial_A=\partial-\ii A^{(1,0)},
\end{equation}
where $ A^{(1,0)}$ is a matrix-valued $(1,0)$-form given by
\begin{equation}\label{eqn:H-herm}
     A^{(1,0)}=\ii H^{-1}\partial H,
\end{equation}

Here $H$ is the matrix of the Hermitian metric in this trivialisation. On the dense torus $U_c$, we may also trivialise the equivariant structure\footnote{{ This equivariant trivialisation is a symmetric reformulation of Klyachko's construction \cite{klyachko1990equivariant}; it will be presented in \cite{BonelliToAppear}.}}, so that $L_V^E=L_V$. This trivialisation is generally singular along the invariant divisors. To describe its behaviour near $D_{\divl{\ell}}$, we set $z^{\divl{\ell}}=z_1^{\patl{\ell}}$, vanishing on $D_{\divl{\ell}}$ \footnote{See Appendix \ref{app:toric}. Equivalently, one may use $z^{\divl{\ell}}=z_2^{\patl{\ell-1}}$.}. For each divisor, we choose a basis $e_1^{\divl{\ell}},\ldots,e_N^{\divl{\ell}}$ and integers

 \begin{equation}\label{eqn:kchain}
     k_1^{\divl{\ell}}\geq k_2^{\divl{\ell}}\geq\cdots\geq k_N^{\divl{\ell}}
 \end{equation}
\noindent { such that}
 \begin{equation}\label{eqn:Hbc}
    {e_u^{\divl{\ell}}}^{\dagger}He_v^{\divl{\ell}}=\left(\overline{z^{\divl{\ell}}}\right)^{k_u^{\divl{\ell}}}
    \left(z^{\divl{\ell}}\right)^{k_v^{\divl{\ell}}}h_{uv},
 \end{equation}
\noindent { where $h$ extends smoothly} across $D_{\divl{\ell}}$ with positive-definite values, so that $h^{-1}$ is regular there as well. Although the basis is not unique, it determines the invariant subspaces
 \begin{equation}\label{eqn:E-filt}
     E_{k}^{\divl{\ell}}={\rm span} \{e_u^{\divl{\ell}}| k_u^{\divl{\ell}}\geq k\}.
 \end{equation}

These subspaces form a non-increasing filtration: $E_{k+1}^{\divl{\ell}}\subseteq E_k^{\divl{\ell}}$, with $E_k^{\divl{\ell}}=0$ for sufficiently large $k$ and $E_k^{\divl{\ell}}=\mathbb{C}^N$ for sufficiently small $k$. Equations~\eqref{eqn:Hbc} and \eqref{eqn:E-filt} imply
\begin{equation}\label{eqn:filt-gen}
    \left(z^{\divl{\ell}}\right)^{-k} e\ {\rm is \ regular\ on\ } D_{\divl{\ell}} \Leftrightarrow e \in E_{k}^{\divl{\ell}}.
\end{equation}
\noindent { This is Klyachko's filtration} \cite{klyachko1990equivariant}.

The integers $k_u^{\divl{\ell}}$ specify the jumps in the filtration. Together with the subspaces $E_{k_u^{\divl{\ell}}}^{\divl{\ell}}$, they determine the filtration. When all inequalities in \eqref{eqn:kchain} are strict, the subspaces form a complete flag,
 \begin{equation}
     0\subset E^{\divl{\ell}}_{k_{1}^{\divl{\ell}}}\subset E^{\divl{\ell}}_{k_{2}^{\divl{\ell}}}\subset \cdots \subset E^{\divl{\ell}}_{k_{N}^{\divl{\ell}}}=E.
 \end{equation}

For a subspace $0\neq W\subsetneq E\cong\mathbb C^N$, the induced filtration is $W_k^{\divl{\ell}}=W\cap E_k^{\divl{\ell}}$. With $A_\ell=\int_{D_{\divl{\ell}}}\omega$, the equivariant slope-stability condition is
\begin{equation}\label{eqn:filtration-stability}
 \frac{1}{\dim W}\sum_{\ell,k}A_\ell k\,
 \dim\frac{W_k^{\divl{\ell}}}{W_{k+1}^{\divl{\ell}}}
 <\frac{1}{N}\sum_{\ell,u}A_\ell k_u^{\divl{\ell}}
 \qquad(0<\dim W<N).
\end{equation}
This is the filtration form of \eqref{eqn:slope-stability}; the sums over $k$ are finite because only graded pieces at jumps contribute \cite{Klyachko2002spectral,klyachko1996stable}.

Combining \eqref{eqn:H-herm} and \eqref{eqn:Hbc} gives the singular part of the connection:
 \begin{equation}\label{eqbd}
 A^{(1,0)}=\ii D_{\ell}^{-1}h^{-1}(\partial h)D_{\ell}
       +\ii\,\operatorname{diag}(k_u^{\divl{\ell}})\frac{dz^{\divl{\ell}}}{z^{\divl{\ell}}},
 \qquad D_{\ell}=\operatorname{diag}\bigl((z^{\divl{\ell}})^{k_u^{\divl{\ell}}}\bigr).
\end{equation}

These are matrix components in the adapted frame, rather than Hermitian pairings with its generally non-orthonormal basis vectors. Equation~\eqref{eqbd} follows directly from $H=\bar D_\ell hD_\ell$. Suppressing the divisor label and writing $z=z^{\divl{\ell}}$, its matrix elements in the basis $e_u^{\divl{\ell}}$ are
\begin{equation}\label{eqn:triangular-singularity}
 A^{(1,0)}_{uv}=\ii z^{k_v-k_u}(h^{-1}\partial h)_{uv}
 +\ii\delta_{uv}k_u\frac{dz}{z}.
\end{equation}
Since $h^{-1}\partial h$ is regular and $k_1\geq\cdots\geq k_N$, the first term is regular whenever $v\leq u$. All its poles therefore lie strictly above the diagonal.
Equivalently, the singular part has the matrix form
\begin{equation}\label{eqn:divisor-matrix}
 \left(A^{(1,0)}\right)_{\rm sing}=
 \begin{pmatrix}
  \ii k_1\,dz/z & * & \cdots & *\\
  0 & \ii k_2\,dz/z & \cdots & *\\
  \vdots & \ddots & \ddots & \vdots\\
  0 & \cdots & 0 & \ii k_N\,dz/z
 \end{pmatrix}.
\end{equation}
Here $*$ denotes a possibly higher-order singular $(1,0)$-form, and the singular part is understood modulo forms regular along the divisor. Thus the singular part of the connection is upper triangular, with diagonal entries $\ii k_u\,dz/z$; these are its eigenvalues, independently of the regular metric $h$.

The same leading eigenvalue data can be read from the full transverse connection matrix. With $K=\operatorname{diag}(k_u)$ and $A_z$ the coefficient of $dz$ in $A^{(1,0)}$, equation~\eqref{eqbd} gives
\begin{equation}\label{eqn:connection-eigenvalues}
 zD_\ell A_zD_\ell^{-1}=\ii K+\ii z h^{-1}\partial_z h
 \ \longrightarrow\ \ii K\qquad(z\to0).
\end{equation}
For $z\neq0$, the matrix on the left is similar to $zA_z$. Its limiting spectrum is consequently $\{\ii k_u\}_{u=1}^N$, even when the upper-triangular entries have higher-order poles. In particular, the divisor degrees are recovered without assuming $h=\mathbf1$:
\begin{equation}\label{eqn:divisor-flux}
 k_u=-\frac{1}{2\pi}\lim_{\rho\to0}\oint_{|z|=\rho}A_{uu}.
\end{equation}
The contour is positively oriented. This residue interpretation uses the singular holomorphic frame; compare \cite{Bonelli:2020xps}. The adapted bases are chosen separately along the divisors and do not give the upper-triangular form of the connection simultaneously.

Equations~\eqref{eqbd} and \eqref{eqn:Hbc} translate the filtration data into boundary conditions for the gauge field on $U_c\cong(\mathbb{C}^*)^2$. The geometry of $M$ and $\mathcal{E}$ is encoded in these conditions, while the fixed-point equations are solved on the dense torus.

 In the equivariant setting, the stability conditions ((\ref{eqn:slope-stability})) can be expressed directly in terms of the filtrations as reviewed in \cite{Klyachko2002spectral,klyachko1996stable}; see also \cite{Bonelli:2020xps}. In the light of our interpretation of the filtrations, they can be understood as compatibility of the boundary conditions.

To reconstruct the bundle, we choose a basis adapted to each pair of adjacent filtrations,
\begin{equation}\label{eqn:pat-bas}
 e_u^{\patl{\ell}}\in E_{k_u^{\divl{\ell}}}^{\divl{\ell}}
 \cap E_{k_{\rho^{\patl{\ell}}(u)}^{\divl{\ell+1}}}^{\divl{\ell+1}}.
\end{equation}

Here $\rho^{\patl{\ell}}\in S_N$ records the relative position of the two filtrations. For filtrations in general position, $\rho^{\patl{\ell}}=\rho^{\rm general}$, where 

\begin{equation}\label{eqn:rho-general}
    \rho^{\rm general}(u)=N-u+1.
\end{equation}
More generally, the tuple of permutations labels the relative-position cells, described by the corresponding Schubert cells.

We define the local sections
\begin{equation}
    \label{eqn:e-pat-reg}\hat{e}_u^{\patl{\ell}}=e_{u}^{\patl{\ell}} \left(z_1^{\patl{\ell}}\right)^{-k_{u}^{\divl{\ell}}}\left(z_2^{\patl{\ell}}\right)^{-k_{\rho^{\patl{\ell}}(u)}^{\divl{\ell+1}}}.
\end{equation}

By \eqref{eqn:Hbc}, these sections are regular and linearly independent on $U_{\patl{\ell}}$. They therefore define a local frame. The transition functions obtained from \eqref{eqn:e-pat-reg} reconstruct the holomorphic bundle $\mathcal{E}$.

In these local frames the equivariant Lie derivative takes the form
\begin{equation}
    L_V^E=L_V+\Phi_{\divl{\ell}},
\end{equation}
where
\begin{equation}\label{eqn:Phi-eq}
\left(\Phi_{\divl{\ell}}\right)_{uv}=\left(\begin{matrix}
        k_{1}^{\divl{\ell}} \epsilon_1^{\patl{\ell}}+ k_{\rho^{\patl{\ell}}(1)}^{\divl{\ell+1}} \epsilon_2^{\patl{\ell}} && 0 && \ldots && 0 \\
        0  && k_{2}^{\divl{\ell}} \epsilon_1^{\patl{\ell}}+ k_{\rho^{\patl{\ell}}(2)}^{\divl{\ell+1}} \epsilon_2^{\patl{\ell}} && \ldots && 0 \\
        \vdots && \ddots && \ddots && \vdots \\
        0 && \ldots && 0 &&k_{N}^{\divl{\ell}} \epsilon_1^{\patl{\ell}}+ k_{\rho^{\patl{\ell}}(N)}^{\divl{\ell+1}} \epsilon_2^{\patl{\ell}}
    \end{matrix}\right).
\end{equation}

Using \eqref{eqn:LVE-Phi} and the fact that $\mathcal{L}_V-L_V=-\ii\operatorname{ad}_{\iota_VA}$ vanishes at a torus fixed point gives
\begin{equation}
 \Phi_{0}\big|_{p_{\patl{\ell}}}=\left(\Phi_{\divl{\ell}}\right)_{uv}.
\end{equation}

This resembles the local scalar values in \cite{Bonelli:2020xps}, but retains the permutation $\rho$ and the patch-dependent basis. Both reflect the non-abelian geometry of the bundle.

Equivariant Chern--Weil theory applied to $F+\Phi_0$ computes characteristic classes, including $c_2$, from the jump positions and the relative-position cell. This gives
      \begin{equation}\label{eqn:c1}
       \int_{D_{\divl{\ell}}}c_1 =\sum_{l'}k^{\divl{\ell}}C_{\divl{\ell}\divl{\ell'}},\qquad   c_1^2=\sum_{\ell,\ell'}k^{\divl{\ell}}k^{\divl{\ell'}}C_{\divl{\ell}\divl{\ell'}},
    \end{equation}
     \begin{equation}\label{eqn:c2-Delta}
        c_2=\frac{N-1}{2N}c_1^2-\Delta,
    \end{equation}
    where
    \begin{equation}\label{eqn:Delta}
        \Delta=\frac{1}{2N}\sum_{\ell=1}^N\sum_{uv}(k_{\rho_{\divl{\ell}\divl{\ell'}}(u)}^{\divl{\ell}}-k_{\rho_{\divl{\ell}\divl{\ell'}}(u)}^{\divl{\ell}})(k_u^{\divl{\ell'}}-k_v^{\divl{\ell'}})C_{\divl{\ell}\divl{\ell'}} 
    \end{equation}
    \begin{equation}
        k^{\divl{\ell}}=\sum_{u=1}^N k_{u}^{\divl{\ell}},
    \end{equation}
    \begin{equation}
        \rho_{\divl{\ell}\divl{\ell+1}}=\rho_{\patl{\ell}},\ \rho_{\divl{\ell-1}\divl{\ell}}=\rho_{\patl{\ell}}^{-1},\ \rho_{\divl{\ell}\divl{\ell}}={\rm id}_{S_N},
    \end{equation}
\noindent { in agreement with \cite{klyachko1990equivariant,Knutson:1997yt}.} The intersection form $C$ is defined in Appendix \ref{app:toric}.

We next separate fluctuations that preserve equivariance from those that do not. Let $D$ be an equivariant HYM connection and write
    \begin{equation}
        \mathcal{D}=D-\ii  \delta A
    \end{equation}

where $\delta A$ is an infinitesimal deformation preserving the HYM equations. Since $D$ is equivariant,
    \begin{equation}
        [L_V^E,\mathcal{D}]=-\ii L_V^E \ \delta A,
    \end{equation}

Thus the deformation preserves equivariance precisely when $L_V^E\delta A=0$. On $U_c$, where $L_V^E=L_V$, expand
    \begin{equation}
         \delta A=\sum_{m,n} \delta A_{m,n},
    \end{equation}
    where $m,n\in\mathbb{Z}$ and
    \begin{equation}
       \ii L_V^E  \delta A_{m,n}=(m\epsilon_1+n\epsilon_2)\delta A_{m,n}.
    \end{equation}

For rationally independent $\epsilon_1$ and $\epsilon_2$, the zero-weight component is $\delta A_{0,0}$. The remaining Fourier modes form the non-equivariant fluctuation
    \begin{equation}
        \delta A'=\sum_{(m,n)\neq (0,0)} \delta A_{m,n}.
    \end{equation}

The zero-weight component is tangent to $\mathcal{M}$ and must be integrated explicitly. The non-zero-weight modes are suppressed by the localising action and contribute fluctuation determinants. Schematically, \eqref{eqn:detLVE} suggests the product
    \begin{equation}\label{eqn:detLVE-mn}
        \frac{1}{\det{}^{\prime} (\ii L_V^E)}=\prod_{(m,n)\ne(0,0)}\frac{1}{(m\epsilon_1+n\epsilon_2)^{c_{m,n}}},
    \end{equation}
where $c_{m,n}$ denotes the corresponding signed weight multiplicity in the deformation complex and zero modes are omitted. This product describes the weights of $L_V^E$, but the full fluctuation operator is $\mathcal{L}_V+\Phi$, rather than $\mathcal{L}_V+\Phi_0$. The fermionic term $\Phi_\Psi$ cannot be discarded before integrating the zero modes of $\Psi$.
\subsection{Point-like instantons and Klyachko's bifiltrations}

The moduli space of smooth HYM connections is generally non-compact. To apply localisation, we use its compactification by torsion-free sheaves, with holomorphic bundles identified with locally free sheaves \cite{Li1993Donaldson,Morgan1993comparison}.

The torus-fixed objects are then equivariant torsion-free sheaves. Their local data are described by $\chi$ bifiltrations, non-increasing in both indices and satisfying the compatibility conditions \cite{klyachko1991vector,Knutson:1997yt}
\begin{equation}
    E_{k,-\infty}^{\patl{\ell}}=E_{-\infty,k}^{\patl{\ell-1}}=E_{k}^{\divl{\ell}},
\end{equation}

Here $-\infty$ means a sufficiently small index for which the filtration has stabilised. The analogue of \eqref{eqn:filt-gen} is
\begin{equation}
        \left(z_1^{\patl{\ell}}\right)^{-k} \left(z_2^{\patl{\ell}}\right)^{-k'} e\ {\rm is \ regular\ at\ } p_{\patl{\ell}} \Leftrightarrow e \in E_{k,k'}^{\patl{\ell}}.
\end{equation}

The reflexive hull $\mathcal{E}^{\vee\vee}$ is described by the bifiltrations 
\begin{equation}\label{eqn:side-filt}
E^{\vee\vee\patl{\ell}}_{k,k'}=E_k^{\divl{\ell}}\cap E_{k\prime}^{\divl{\ell+1}}
\end{equation}
(see \cite{Knutson:1997yt}). On a smooth surface the reflexive hull is locally free.

For a general equivariant torsion-free sheaf, the bifiltration spaces are subspaces of those of  $\mathcal{E}^{\vee\vee}$. This difference describes point-like instantons. In the connection description it appears as an additional singularity in the Hermitian metric. Away from these points, the preceding analysis applies, as in the usual treatment of point-like instantons in localisation \cite{Pestun:2007rz}.
\par
The characteristic classes of the general torsion-free sheaves can be computed from 
\begin{equation}\label{eqn:ch-plike}
{\rm ch}(\mathcal{E})={\rm ch}(\mathcal{E}^{\vee\vee})-{\rm ch}(\mathcal{E}^{\vee\vee}/\mathcal{E}).    
\end{equation}
 Here, $\mathcal{E}^{\vee\vee}/\mathcal{E}$
 is a skyscraper sheaf supported at the fixed points, so
 \begin{equation}
     {\rm ch}(\mathcal{E}^{\vee\vee}/\mathcal{E})=\sum_{\ell}n^{\patl{\ell}}[p_{\patl{\ell}}],
 \end{equation}
 where $[p_{\patl{\ell}}]$ is the Poincar\'e dual of $p_{\patl{\ell}}$ considered as a homology class. In ordinary cohomology all $[p_{\patl{\ell}}]$ coincide, but the formula above is valid also for the equivariant extensions which we use to compute the observables.
  In particular, $c_1(\mathcal E)=c_1(\mathcal E^{\vee\vee})$. A subsheaf of $\mathcal E$ is also a subsheaf of $\mathcal E^{\vee\vee}$; conversely, intersecting any subsheaf of $\mathcal E^{\vee\vee}$ with $\mathcal E$ changes it only at finitely many points and preserves its rank and first Chern class. Thus $\mathcal E$ and $\mathcal E^{\vee\vee}$ have the same slope-(semi)stability conditions. Equivariantly, these conditions depend on the side filtrations and their induced filtrations on subspaces, rather than the point-like bifiltration data \cite{klyachko1991vector}. This allows us to describe stability using smooth connections on the reflexive hull in the next subsection, while retaining the point-like contributions in the local partition functions.
\par
The higher Chern classes and the observables are affected by the point-like instantons. Using (\ref{eqn:ch-plike}), one obtains the same additional terms as in \cite{Bonelli:2020xps}.    
 \subsection{Gauge-theory integral over Klyachko's bifiltrations}\label{ssec:int-over-klya}

Let $\mathcal{K}$ denote the space of Klyachko bifiltration data for sheaves with fixed Chern classes. { Its discrete data are the dimensions of the bifiltration subspaces; its continuous parameters specify their relative positions in $\mathbb{C}^N$. Simultaneous changes of basis define an $SL(N)$ action on $\mathcal{K}$. We denote by $\mathcal{K}_s\subset\mathcal{K}$ the locus of slope-stable bifiltrations, with stability understood as in the preceding discussion. The moduli space of equivariant HYM configurations then has the quotient description}
    \begin{equation} \label{eqn:Masquotient}
            \mathcal{M}\cong \mathcal{K}_{s}/SL(N) .
    \end{equation}

This linear-algebraic model is more explicit than the differential-equation description of $\mathcal{M}$. For Jeffrey--Kirwan localisation, we express it as a symplectic reduction:
    \begin{equation}\label{eqn:QuotientIsSymplectic}
        \mathcal{M}=\mathcal{K}_s/SL(N)=\mathcal{K}_{\mu_K=0}^{\rm st}/SU(N), \qquad  \mathcal{K}_{\mu_K=0}=\{p\in \mathcal{K}| \mu_K(p)=0\}{.}
    \end{equation}

Here $\mu_K:\mathcal{K}\to\mathfrak{su}(N)^*$ is a moment map for the $SU(N)$ action. Jeffrey--Kirwan--Witten localisation expresses integration over the symplectic quotient in terms of an equivariantly closed form on $\mathcal{K}$, followed by a residue in the equivariant parameters \cite{JeffreyKirwan1995,Vergne1996,BeasleyWitten2005,Witten1992}. The integral on $\mathcal{K}$ can then be evaluated by equivariant localisation.

The original gauge-theory quotient also has a symplectic interpretation. The local gauge group $\mathfrak{G}$ acts on the space of connections, with moment map
    \begin{equation}\label{muAtiyahBott}
        (\mu_{\mathcal{G}}(p),b)=\int_M\Tr\!\left[b(x)\left(F_p\wedge\omega-\lambda\omega\wedge\omega\,\mathbf{1}_N\right)\right],
    \end{equation}

Here $F_p$ is the curvature at a configuration $p$ and $b$ is a Lie-algebra-valued gauge parameter. The vanishing of this moment map imposes the real HYM equation. The scalar fluctuations supply the equivariant parameters for the infinite-dimensional quotient.
    The red path in Figure~\ref{fig:allTheSpaces} first performs the infinite-dimensional gauge quotient and then identifies it with the finite-dimensional quotient of filtration data. We instead follow the blue path: partial gauge fixing isolates a finite-dimensional sector directly in the field theory. The central column realises the finite-dimensional moment-map construction in terms of gauge fields, while its upper space is locally modelled on $\mathcal{K}$ near the HYM locus. This avoids constructing the quotient moduli space explicitly.

For clarity, we first consider smooth instantons, whose data are filtrations; the preceding argument ensures that they carry the same slope-stability conditions as their point-like modifications. The essential step is to identify the finite-dimensional moment map $\mu_K$ within the gauge-theory moment map $\mu_{\mathcal{G}}$. The candidate furnished by Klyachko's construction is
    \begin{equation}
        \mu_K=\sum_\ell\beta_{\divl{\ell}}\left(\mu_K^{\divl{\ell}}-\frac{\Tr \mu_K^{\divl{\ell}}}{N}\mathbf{1}_N\right),
 \qquad \mu_K^{\divl{\ell}}=\sum_u k_u^{\divl{\ell}}\Pi_u^{\divl{\ell}},
    \end{equation}
    where
    \begin{equation}
        \beta_{\divl{\ell}}=\frac{1}{2\pi}\int_{D_{{\divl{\ell}}}}\omega,
    \end{equation}

Here $\Pi_u^{\divl{\ell}}$ are projectors onto the orthogonal graded pieces of the flag, counted with multiplicity. Equivalently, if $P_j^{\divl{\ell}}$ projects onto the span of its first $j$ adapted basis vectors, then
\begin{equation}
\mu_K^{\divl{\ell}}=k_N^{\divl{\ell}}\mathbf{1}_N+
 \sum_{j=1}^{N-1}(k_j^{\divl{\ell}}-k_{j+1}^{\divl{\ell}})P_j^{\divl{\ell}}.
\end{equation}
We identify $\mathfrak{su}(N)^*$ with traceless Hermitian matrices using the trace pairing. 
These projectors depend on the Hermitian metric on $\mathbb{C}^N$, leaving $SU(N)$ as the compact symmetry group.

The quotient identification $\mathcal{K}_{\mu_K=0}^{\rm st}/SU(N)=\mathcal{K}_s/SL(N)$ follows from \cite{Klyachko2002spectral}. { For each divisor, the flag symplectic form is weighted by the filtration levels: the standard forms associated with $P_j^{\divl{\ell}}$ carry coefficients $k_j^{\divl{\ell}}-k_{j+1}^{\divl{\ell}}$, as in the expression above for $\mu_K^{\divl{\ell}}$. Coincident levels give zero coefficients and describe the corresponding partial flag. Summing these forms with weights $\beta_{\divl{\ell}}$ gives the symplectic form whose $SU(N)$ moment map is $\mu_K$.}

To construct the intermediate configuration spaces we interpret $SL(N)$ as a complexified gauge group. A stable family of filtrations is obtained from a family in $\mu_K^{-1}(0)$ by a complex gauge transformation. At the linearised level, such a deformation is parametrised by $g\in \mathfrak{sl}(N)$, i.e. by a traceless matrix. On the field theory side, for an equivariant HYM connection  $D$ we introduce a deformation by means of an infinitesimal gauge transformation
    \begin{equation}
        \mathcal{D}= D+ \varepsilon \delta A^D_g+O(\varepsilon^2),\ \delta A^D_g=\bar\partial_{\mathcal D}\gamma_g^D-\varepsilon(\bar\partial_{\mathcal D}\gamma^D_g)^\dagger
    \end{equation}
where $\varepsilon$ is a formal infinitesimal parameter, $\dagger$ denotes Hermitian conjugation and $\gamma_g^D$ is a traceless $\mathrm{End}(\mathcal{E})$-valued function, depending on $g$ as a parameter. We note that $\gamma_g^D$ also depends on the chosen reference connection $D$.
Then we have
\begin{equation}\label{eqn:pHYM}
 \mathcal{F}\wedge\omega=\lambda\omega\wedge\omega\,\mathbf{1}_N+
\varepsilon (\mathcal D\delta A^D_g)\wedge\omega+O(\varepsilon^2).
\end{equation}



Assuming that the reference connection, besides the HYM condition, satisfies the gauge-fixing condition $D\star A=0$, we also have
\begin{equation}\label{eqn:pgf}
 \mathcal D\star(\mathcal{A})
 =\varepsilon\mathcal D\star(\delta\mathcal{A}^D_g)+O(\varepsilon^2).
\end{equation}
Now, we change our point of view a little bit. We say that the connection $\mathcal{D}$, containing the infinitesimal parameter, satisfies the partial HYM (pHYM) conditions, if there are an equivariant HYM connection $D$ and $g\in \mathfrak{sl}(N)$ such that $\mathcal{D}=D+O(\varepsilon^2)$ and (\ref{eqn:pHYM}) holds. If, in addition to that, for the same $D$ and $g$, (\ref{eqn:pgf}) holds, we say that $\mathcal{D}$ satisfies the partial gauge-fixing condition.

We choose the function $\gamma_g$ so that the extra terms in \eqref{eqn:pHYM} and \eqref{eqn:pgf} vanish away from small neighbourhoods of the invariant divisors. The HYM and gauge-fixing conditions then hold in the interior of $U_c$, while the boundary behaviour allows the filtrations to vary.

{ Using the near-divisor behaviour in \eqref{eqbd}, we choose $\gamma_g$ to identify the linearised constraint $\delta\mu_{\mathcal G}=0$ with $\delta\mu_K=0$ on the filtration fluctuations, where $\delta$ denotes linearisation. The fermionic modes are identified analogously with differentials of Klyachko's filtration data, so all Jacobians of these changes of variables cancel between the bosonic and fermionic sectors. This is a local construction near the stable HYM locus; its details will be presented in \cite{BonelliToAppear}.}

The resulting spaces form the central column of Figure~\ref{fig:allTheSpaces}: $\mathcal{C}_{\mathrm{pHYM}}$ consists of partial HYM connections, $\mathcal{C}_{\mathrm{pHYM}}^{\mathrm{pgf}}$ imposes partial gauge fixing, and $\mathcal{C}_{\mathrm{HYM}}^{\mathrm{pgf}}$ imposes the full HYM condition. Since the space $\mathcal{C}_{\mathrm{HYM}}^{\mathrm{pgf}}$ is defined in terms of infinitesimal fluctuations, it actually corresponds not to the space $\mathcal{K}$ itself, but to the normal bundle of $\mathcal{K}_{\mu_K=0}$. For this reason the equality of these spaces is denoted by a dashed line. This is enough for our purposes, because on both sides the integral is restricted by a delta-function of the moment map. It is important, however, to have an identification at the linear level to get the right determinants. 

In the path integral, integrating the components of $b$ orthogonal to the finite-dimensional variations enforces the partial HYM equation. The remaining components of $b$, together with the corresponding scalar and fermion modes, form a finite-dimensional sector. Supersymmetry cancels the paired infinite-dimensional fluctuations. Point-like singularities affect only neighbourhoods of the torus fixed points and are included through the local sheaf data.

   { After this identification and the supersymmetric cancellation of paired fluctuations, the remaining normal-mode contribution defines $\Omega_{\rm non-equivariant}$, while the filtration collective coordinates and their fermionic partners remain to be integrated. The resulting finite-dimensional integral is}
   \begin{equation}\label{eqn:Z-fin-dim}
       \mathcal{Z}=\int_{\mathfrak{a}\in \mathfrak{sl}(N),\mathfrak b\in \mathfrak{su}(N)} d \mathfrak{a} d \mathfrak{a}^{\dagger} d \mathfrak{b} \int_{\mathcal{K}} \Omega_{\rm non-equivariant}(\bm{E}, \dd \bm{E}, \mathfrak{a})e^{\ii \mu_{K}(\mathfrak{b})-2K(\mathfrak{a}-\mathfrak{a}_{0}(\bm{E},\dd \bm{E}),\mathfrak{a}^{\dagger})}\Delta_{\rm fermionic}(\bm{E}, \dd \bm{E}).
   \end{equation}

Here $\Omega_{\rm non-equivariant}$ is the differential form produced by the non-equivariant modes; it is the induced integrand on the filtration space, distinct from the background observable class $\Omega$ in \eqref{eqn:equivariant-descent}. The matrices $\mathfrak{b}$, $\mathfrak{a}$ and $\mathfrak{a}^\dagger$ are the finite-dimensional components of $b$, $\Phi$ and $\Phi^\dagger$, respectively, and $K$ is a quadratic form. The collective coordinates $\bm{E}$ describe a point of $\mathcal{K}$, and their fermionic partners $\dd\bm{E}$ are interpreted as differentials.

The factor $\Delta_{\rm fermionic}$ comes from the fermionic partners of $\mathfrak{a}^\dagger$ and $b$ and cancels the corresponding bosonic determinants. We keep it separate from $\Omega_{\rm non-equivariant}$ to distinguish these two contributions. We include the topological factor $q^{k_c}$ and the observable contribution $e^{\mathcal{O}}$ in $\Omega_{\rm non-equivariant}$. The symbol $\mathfrak{a}_{0}(\bm{E},\dd \bm{E})$ stands for a differential form of degree two, which is a finite-dimensional part of $\Phi_{\Psi}$ evaluated on the zero-modes.

{ The integral in \eqref{eqn:Z-fin-dim} is distributional. A suitable $\mathcal Q$-exact deformation, analogous to that of \cite{Bershtein:2015xfa}, removes the delta-function constraints and gives an equivariantly closed measure. Interpreting its factors as equivariant characteristic classes of tautological bundles extends the integrand over the whole space $\mathcal K$, with $\mathfrak a$ the $SU(N)$ equivariant parameter. Finite-dimensional localisation then reduces the integral to the fixed points described below. Their tangent weights give $\Delta^e$; diagonalising the gauge parameter supplies the Vandermonde factor $\Delta^V{}^2$, so the remaining denominator is $\Delta=\Delta^e/\Delta^V{}^2$ as in \eqref{eqn:Delta-full}. The auxiliary bosonic and fermionic determinants cancel as described above.}

It is important that the integration here necessarily runs over families of bifiltrations, even if we are interested only in the lowest orders of $q$, where one would not expect contributions of the point-like instantons, increasing the second Chern class by (\ref{eqn:ch-plike}). This is because the right compactification of the space of stable families of filtrations also contains families of bifiltrations. In particular, the contributing $SU(N)$-fixed points never correspond to smooth bundles.
    \subsection{Abelian (framed) fixed points}\label{ss:abelian}

We denote the diagonal maximal torus of $SU(N)$ by $T_{\rm gauge}=U(1)^{N-1}$. Its equivariant parameter is
    \begin{equation}
        \mathfrak{a}=        {\rm Diag}(\alpha)=\left(\begin{matrix}
            \alpha_1 & 0  & \ldots & 0 \\
            0 & \alpha_2 & \ldots & 0 \\
            \vdots & 0 & \ddots & \vdots \\
            0 & 0 & \ldots & \alpha_N
        \end{matrix}\right).
    \end{equation}

We impose $\sum_u\alpha_u=0$. From now on, we adopt the notation $\alpha_{uv}:=\alpha_u-\alpha_v$, $k^{{\ell}}_{uv}:=k^{{\ell}}_{u}-k^{{\ell}}_{v}$ and so on for any quantity with a gauge group index.

For generic $\alpha$, with $\alpha_{uv}\neq0$ for $u\neq v$, a bifiltration is fixed by this torus precisely when each of its subspaces is spanned by standard basis vectors. In particular, the side filtrations in \eqref{eqn:side-filt} have the form
    \begin{equation}
        E_{k}^{\divl{\ell}}={\rm span}\{e_u | k_{\sigma^{\divl{\ell}}(u)}^{\divl{\ell}}\geq k  \},
    \end{equation}
    where $\sigma^{\divl{\ell}}\in S_N$ is a permutation.

For fixed side filtrations, a torus-fixed bifiltration is parametrised by $N$ Young diagrams \cite{Sysoeva:2022syp}. A fixed point is therefore specified by the jumps $\bm{k}$, permutations $\bm{\sigma}=(\sigma^{\divl{\ell}})_{\ell=1}^{\chi}$, and $N\chi$ Young diagrams $\bm{Y}=(Y_u^{\patl{\ell}})_{u=1,\ldots,N;\ell=1,\ldots,\chi}$. We denote it by $\hat{\bm{E}}_{\bm{k},\bm{\sigma},\bm{Y}}$.

    \par

The fixed-point data depend on $\bm{k}$ and $\bm{\sigma}$ only through
    \begin{equation}
        \hat{k}^{\divl{\ell}}_u=k_{\sigma^{\divl{\ell}}(u)}^{\divl{\ell}}.
    \end{equation}
Thus $\bm{\sigma}$ is counted modulo the stabiliser $G(\bm{k})\subset S_N^\chi$, defined by
    \begin{equation}\label{eqn:group-stab}
 G(\bm k)=\left\{(\sigma^{\divl{1}},\ldots,\sigma^{\divl{\chi}})\in S_N^\chi:
 k_{\sigma^{\divl{\ell}}(u)}^{\divl{\ell}}=k_u^{\divl{\ell}}\ \text{for all }u,\ell\right\}.
\end{equation}

Each class in $S_N^\chi/G(\bm{k})$ is counted once.

At such a fixed point, Klyachko's moment map is
    \begin{equation}
        \mu_K(\mathfrak{b})=\sum_{\ell,u}\beta_{\divl{\ell}}\mathfrak{b}_{uu}k_{\sigma^{\divl{\ell}}(u)}^{\divl{\ell}}.
    \end{equation}

The equivariant Euler class of $T\mathcal{K}$ at the fixed point is
    \begin{equation}\label{eqn:Delta-equiv}
        \Delta^e_{\bm{k},\bm{\sigma},\bm{Y}}(\alpha)=\prod_{\nu}w_\nu(\alpha)=(-1)^{n_-}\prod_{u<v}\alpha_{uv}^{d_{uv}(\bm{k},\bm{\sigma},\bm{Y})}.
    \end{equation}

Here $w_\nu$ are the tangent weights, $n_-$ counts weights negative relative to the chosen positive roots, and $d_{uv}$ counts their multiplicities. The sign $n_{-}$ depends on $\bm{\sigma}$.

    \par

The corresponding equivariant torsion-free sheaf splits into rank-one summands:
    \begin{equation}
        \hat{\mathcal{E}}(\hat{\bm{k}}, \bm{Y})=\bigoplus_{u=1}^N\hat{\mathcal{E}}(\hat{k}_{u}^{\divl{\bullet}},{Y}^{\patl{\bullet}}_u).
    \end{equation}
Here $\hat{k}_{u}^{\divl{\bullet}}=(\hat{k}_{u}^{\divl{1}},\ldots,\hat{k}_{u}^{\divl{\chi}})$ and ${Y}^{\bullet}_u=(Y^{\patl{1}}_u,\ldots,Y^{\patl{\chi}}_u)$.
No permutation label is needed for a rank-one summand, since $S_1$ is trivial.

This splitting permits the abelianised description used in \cite{Bonelli:2012ny,Bershtein:2015xfa,Bonelli:2020xps}. In the present construction, however, these fixed points arise only after localisation of the finite-dimensional integral \eqref{eqn:Z-fin-dim}. They need not be stable HYM configurations of the original gauge theory. Including such auxiliary fixed points is characteristic of Jeffrey--Kirwan reduction \cite{Kirwan1998}; the moment-map prescription selects the contribution of the stable quotient.   

We call these abelian or framed fixed points, reflecting their description in terms of framed instanton data.

The characteristic classes of the framed fixed points can be found using the general formulas (\ref{eqn:c1}-\ref{eqn:c2-Delta}) and taking into account (\ref{eqn:ch-plike}). The permutations $\bm{\rho}$ are given by $\rho^{\patl{\ell}}=\sigma^{\divl{\ell+1}}\circ \sigma^{\divl{\ell}}$. For the first Chern class this gives precisely (\ref{eqn:c1}), where one can also put $\hat{\bm{k}}$ instead of $\bm{k}$. For the second Chern class, 
\begin{equation}\label{eqn:c2-framed}
    c_2\left(  \hat{\mathcal{E}}(\bm{k}, \bm{\sigma}, \bm{Y})\right)=\hat{c}_2(\hat{\bm{k}})+|\bm{Y}|,
\end{equation}
where  
\begin{equation}\label{eqn:c2-framed-locfree}
        \hat{c}_2(\hat{k}):=c_2( \hat{\mathcal{E}}(\bm{k}, \bm{\sigma}, \bm{Y})^{\vee\vee})=c_2( \hat{\mathcal{E}}(\bm{k}, \bm{\sigma}, \varnothing))=\frac{N-1}{2N}c_1^2-\sum_{u<v}\frac{C_{\divl{\ell}\divl{\ell'}}\hat{k}_{uv}^{\divl{\ell}}\hat{k}_{uv}^{\divl{\ell+1}}}{2N}
    \end{equation}
    is the second Chern class of the reflexive hull, and $|\bm{Y}|$ is the total number of the cells in all the Young diagrams of $\bm{Y}$. We can also evaluate the observable forms at the framed fixed points as
\begin{equation}\label{eqn:Delta-Omega}
    \mathcal{O}( \hat{\mathcal{E}}(\bm{k}, \bm{\sigma}, \bm{Y}))=\Delta^{\Omega}:=\sum_{\ell}\sum_{u<v}\frac{(\alpha_{uv}+\hat{k}_{uv}^{\divl{\ell}}\epsilon_1^{\patl{\ell}}+\hat{k}_{uv}^{\divl{\ell+1}}\epsilon_2^{\patl{\ell}})^2\Omega_{\divl{\ell}}}{2N}+\sum_{\ell}\hat{n}^{\patl{\ell}}\Omega_{\patl{\ell}},
\end{equation}
where $\Omega_{\patl{\ell}}=\iota_{p_{\patl{\ell}}}\Omega$, $\Omega$ is the form parametrising the observables in (\ref{eqn:equivariant-descent}), and
\begin{equation}
    \hat{n}_{\patl{\ell}}=|Y^{\patl{\ell}}_{\bullet}|=\sum_u|Y_u^{\patl{\ell}}|. 
\end{equation}

Since the framed fixed point sheaves do not have to be stable, the second Chern class $\hat{c}_2$ is not bounded from below\footnote{For the stable ones, it is bounded from below for fixed $c_1$ due to the existence of HYM connections, see e.g. \cite{DonaldsonKronheimer1990}.}. In practice framed fixed points with arbitrarily large negative $\hat{c}_2$ give non-trivial contributions. The total sum (\ref{eqn:c2-framed}), however, is bounded for the relevant framed fixed points. This may seem to contradict our conclusion that the stability is not affected by the point-like instantons. This happens because the framed fixed points in general have more point-like instantons than the original stable unframed sheaves, so that the total Chern class (\ref{eqn:c2-framed}) is preserved.{  The fixed-point data are therefore auxiliary data of the localisation calculation, rather than a termwise identification of framed and unframed configurations.}  
\subsection{Jeffrey-Kirwan residue from the gauge theory}

{ At fixed instanton and observable order, the Cartan contour is displaced to $a-\ii\bm\varepsilon$, with $\bm\varepsilon$ in a chosen cone $\mathcal C$. We take $\bm\varepsilon\to0_{\mathcal C}$ before $t\to0^+$, as in \eqref{eqn:answer2}. By \cite{Vergne2006}, this contour prescription gives the Jeffrey--Kirwan residue, whose computation is described in Section~\ref{sec:residues}. The $t\to0$ limit is displayed below\footnote
{
More details on the finite $t$ expression and the derivation of this limit will be presented in \cite{BonelliToAppear}.}: keeping the cone sum and Weyl normalisation explicit, we obtain}
    \begin{equation}\label{eqn:Z-loc}
        \mathcal{Z}=\frac{1}{N!}\sum_{\mathcal{C}}\lim_{t\to 0}\jk_{\alpha=0}\sum_{\bm{k}, \bm{\sigma}, \bm{Y}} \frac{\Omega_{\rm non-equivariant}(\hat{\bm{E}}_{\bm{k}, \bm{\sigma}, \bm{Y}},0,{\rm Diag}(\alpha))}{\Delta_{\bm{k},\bm{\sigma},\bm{Y}}(\alpha)}e^{\ii t \sum_{\ell}\beta_{\divl{\ell}}\sum_u \alpha_{u}k_{\sigma^{\divl{\ell}}(u)}^{\divl{\ell}}}.
    \end{equation}

Here $\jk$ is the Jeffrey--Kirwan residue \cite{Vergne2006}, represented by a cycle near $\alpha=0$ in the hyperplane $\sum_{u=1}^N\alpha_u=0$, 
\begin{equation}\label{eqn:Delta-full}
    \Delta_{\bm{k},\bm{\sigma},\bm{Y}}(\alpha)=\frac{\Delta^e_{\bm{k},\bm{\sigma},\bm{Y}}(\alpha)}{\Delta^V(\alpha)^2},
\end{equation}
and
\begin{equation}
    \Delta^V(\alpha)=\prod_{u<v}\alpha_{uv}
\end{equation}
is the Vandermonde determinant, that, as usual, appears when we replace integration over $\alpha$ by integration over its eigenvalues.
\par
The residue prescription depends on a cone $\mathcal{C}\subset\mathbb{R}^{N-1}$, specified by an ordering of $\varepsilon_1,\ldots,\varepsilon_N$ with $\sum_u\varepsilon_u=0$. For example:
    \begin{exampletwo*}
        There are $2!=2$ cones, namely $\varepsilon_{12}>0$ and $\varepsilon_{12}<0$.
    \end{exampletwo*}
    \begin{examplethree*}
    There are $3!=6$ cones, namely
    \begin{itemize}
        \item $\varepsilon_{12}>0$, $\varepsilon_{13}>0$, $\varepsilon_{23}>0$
        \item $\varepsilon_{12}<0$, $\varepsilon_{13}>0$, $\varepsilon_{23}>0$
        \item $\varepsilon_{12}<0$, $\varepsilon_{13}<0$, $\varepsilon_{23}<0$
        \item $\varepsilon_{12}>0$, $\varepsilon_{13}>0$, $\varepsilon_{23}<0$
        \item $\varepsilon_{12}<0$, $\varepsilon_{13}<0$, $\varepsilon_{23}>0$
        \item $\varepsilon_{12}>0$, $\varepsilon_{13}<0$, $\varepsilon_{23}<0$
    \end{itemize}
    \end{examplethree*}
    In general, there are $N!$ cones.

The possibility of a Jeffrey--Kirwan prescription was also discussed in \cite{Kim:2025fpz}. Our derivation retains the exponential factor $e^{\ii t\sum_\ell\beta_{\divl{\ell}}\sum_u\alpha_u k_{\sigma^{\divl{\ell}}(u)}^{\divl{\ell}}}$ inherited from the moment map. This factor fixes the integration cycle and is essential when comparing the residue prescription with \cite{Bonelli:2020xps}.

\subsection{Contribution of non-equivariant fluctuations}\label{ssec:non-equiv}

The form $\Omega_{\rm non-equivariant}$ contains the fermionic scalar correction $\Phi_\Psi$. At an isolated fixed point, $\dd\bm{E}=0$ and hence $\Phi_\Psi=0$. The finite-dimensional scalar parameter $a$ remains unintegrated, however, and must be retained in the fluctuation operator. Its fixed-point contribution is
\begin{equation}
    \Omega_{\rm non-equivariant}(\hat{\bm{E}}_{\bm{k}, \bm{\sigma}, \bm{Y}},0,{\rm Diag}(\alpha))=\left.e_{T\times T_{\rm gauge}}(N_{\mathcal M/\mathcal M_{\rm inst}})^{-1}\right|_{\bm E_{\bm k,\bm\sigma,\bm Y}}q^{k_c(\bm{k},\bm{\sigma},\bm{Y})}e^{\mathcal{O}(\bm{k},\bm{\sigma},\bm{Y})},
\end{equation}

Here $N_{\mathcal M/\mathcal M_{\rm inst}}$ is the normal bundle of equivariant instantons inside the full instanton moduli space. The right-hand side denotes the equivariant extension of its inverse Euler class to the auxiliary filtration space, evaluated at the framed fixed point of Section~\ref{ss:abelian}. Its fibres include the non-equivariant zero modes of the HYM equations; tangent modes along $\mathcal M$ belong to the remaining finite-dimensional integral. The equivariant Euler class combines the actions of the geometric torus $T=U(1)^2$ and the gauge torus $T_{\rm gauge}=U(1)^{N-1}$, with parameters $\epsilon_1,\epsilon_2$ and $\alpha$, respectively. On a singular compactification, the same expression is interpreted through the virtual normal complex. Computation of $k_c$ and $\mathcal{O}_c$ proceeds along the same lines as in \cite{Bonelli:2020xps}, and will not be considered in detail. Evaluation of the Euler class requires the corresponding weight decomposition.

This decomposition can be obtained directly from gauge theory or from Klyachko's sheaf description \cite{klyachko1991vector}\footnote{The gauge-torus action can be recovered using the construction in \cite{Sysoeva:2022syp}.}. It gives
\begin{equation}\label{eqn:Omemga-nonew}
    \Omega_{\rm non-equivariant}(\hat{\bm{E}}_{\bm{k}, \bm{\sigma}, \bm{Y}},0,{\rm Diag}(\alpha))=\left(\prod_{\ell=1}^{\chi}Z^{Y^{\divl{\ell}}_{\bullet}}_{\mathbb{C}^2}(\hat{k}_{\bullet}^{\divl{\ell}}\epsilon^{\patl{\ell}}_1+\hat{k}_{\bullet}^{\divl{\ell+1}}\epsilon^{\patl{\ell}}_2+\alpha,\epsilon_1^{\patl{\ell}},\epsilon_2^{\patl{\ell}},q_{\divl{\ell}})\right)'q^{\frac{N-1}{2N}c_1^2}.
\end{equation}
Here $Z_{\mathbb{C}^2}^Y$ is the fixed-Young-diagram contribution to the Nekrasov partition function and $q_{\divl{\ell}}$ includes the observable-dependent shift \cite{Bonelli:2020xps}. The bullet notation is used to fix one of the indices of the tuple, i.e. $Y^{\divl{\ell}}_{\bullet}=(Y^{\divl{\ell}}_{1},\ldots,Y^{\divl{\ell}}_{N})$ is an $N$-tuple of Young diagrams, and $\hat{k}_{\bullet}^{\divl{\ell+1}}=(\hat{k}_{1}^{\divl{\ell+1}},\ldots,\hat{k}_{N}^{\divl{\ell+1}})$. The prime omits factors that vanish at $\alpha=0$, since they belong to the equivariant sector. Restoring these factors supplies precisely the Euler class $\Delta_{\bm{k},\bm{\sigma},\bm{Y}}(\alpha)$. Combining both sectors yields
\begin{equation}\label{eqn:Z-jk-Zhat}
    \mathcal{Z}=\frac{1}{N!}\sum_{\mathcal{C}}\lim_{t\to 0}\jk_{\alpha=0}\sum_{\bm{k},\bm{\sigma}} \hat{Z}_{\bm{k},\bm{\sigma}}(\alpha)e^{\ii t \sum_{\ell}\beta_{\divl{\ell}}\sum_u \alpha_{u}k_{\sigma^{\divl{\ell}}(u)}^{\divl{\ell}}},
\end{equation}
where
\begin{equation}\label{eqn:Zhat}
    \hat{Z}_{\bm{k},\bm{\sigma}}(\alpha)=\hat{Z}_{\hat{\bm{k}}}(\alpha)=\prod_{\ell=1}^{\chi}Z_{\mathbb{C}^2}(\hat{k}_{\bullet}^{\divl{\ell}}\epsilon^{\patl{\ell}}_1+\hat{k}_{\bullet}^{\divl{\ell+1}}\epsilon^{\patl{\ell}}_2+\alpha,\epsilon_1^{\patl{\ell}},\epsilon_2^{\patl{\ell}},q_{\divl{\ell}})q^{\frac{N-1}{2N}c_1^2}.
\end{equation}
The sum over Young diagrams in each patch produces the full Nekrasov partition function. Thus \eqref{eqn:Z-jk-Zhat} and \eqref{eqn:Zhat} express the unframed answer through products of framed partition functions, extending the relation observed in \cite{Bershtein:2015xfa}. The residue integrates the remaining non-abelian data. In particular, the Nekrasov factors combine the normal-fluctuation contribution with the Euler denominator, relating their pole structure to the dimensions of the equivariant loci. The corresponding weight decomposition is already encoded in Klyachko's sheaf-theoretic construction. 
\subsection{Re-summation of the contributions}
The polarisation-dependent coefficients are
\begin{equation}\label{eqn:kappa}
\kappa_u=\sum_\ell\beta_{\divl{\ell}}\hat{k}_u^{\divl{\ell}},\qquad \hat{k}_u^{\divl{\ell}}=k_{\sigma^{\divl{\ell}}(u)}^{\divl{\ell}}.
\end{equation}

Many terms in \eqref{eqn:Z-jk-Zhat} are residues of the same function at different poles. To group them, we introduce
\begin{equation}\label{eqn:r-def}
 r_{\divl{\ell}}^u=\int_{D_{\divl{\ell}}}\sum_{\ell'}\hat k_u^{\divl{\ell'}}\omega_{\divl{\ell'}}
 =\sum_{\ell'}C_{\divl{\ell},\divl{\ell'}}\hat k_u^{\divl{\ell'}}.
\end{equation}

Here $\omega_\ell$ is Poincar\'e dual to $D_{\divl{\ell}}$ and $C_{\divl{\ell},\divl{\ell'}}$ is the intersection matrix. The Chern-class relation is
\begin{equation}
    \int_{D_{\divl{\ell}}}c_1=\sum_u r_{\divl{\ell}}^{u}.
\end{equation}

The numbers $r_{\divl{\ell}}^u$ are the gauge fluxes of the rank-one summands of the framed sheaf; we collect them in $\bm r$.

Let $L(c_1)$ be the lattice of fluxes compatible with the fixed first Chern class. For each $\bm r\in L(c_1)$, we choose a representative $\hat{\bm k}$ and define
\begin{equation}
    \hat{Z}(\alpha,\bm{r})=\hat{Z}_{\hat{\bm{k}}}(\bm{\alpha}),
\end{equation}

where $\hat{\bm k}$ solves \eqref{eqn:r-def}. Equation~\eqref{eqn:Z-jk-Zhat} becomes
\begin{equation}\label{eqn:answer1}
 \mathcal Z=\frac1{N!}\sum_{\mathcal C}\sum_{\bm r\in L(c_1)}
 \sum_{P\in\mathcal P(\bm r)}\lim_{t\rightarrow0}
 \jk_{a=P}\left[e^{\ii t\langle a,\kappa(\bm r)\rangle}\hat Z(a,\bm r)\right].
\end{equation}

The sum over $P$ runs over the poles of the framed partition function. Equivalently, using \cite{Vergne2006},
\begin{equation}\label{eqn:answer2}
 \mathcal Z=\frac1{N!}\sum_{\mathcal C}\sum_{\bm r\in L(c_1)}
 \lim_{t\rightarrow0}\lim_{\bm\varepsilon\to0_{\mathcal C}}
 \frac1{(2\pi\ii)^{N-1}}\int_{\mathbb R^{N-1}}d\mu(a)\,
 e^{\ii t\langle a,\kappa(\bm r)\rangle}\hat Z(a-\ii\bm\varepsilon,\bm r).
\end{equation}

Here $\mathcal P(\bm r)$ is the set of all poles of the integrand, and
\begin{equation}
    \dd \mu(a)=\prod_{u=1}^{N-1}da_{uN},
\end{equation}
with integration over the traceless hyperplane $\sum_u a_u=0$. It is easy to see that the integral converges\footnote{We refer to \cite{Bonelli:2020xps}, where more explicit expressions for $\hat{Z}$ are presented. It is easy to see that $\hat{Z}$ decays at large $a$.}, as long as we treat $\hat{Z}$ as a formal power series in $q$. The sum over $\bm{r}$ has the same problem as (\ref{eqn:answer1}), which will be discussed in Subsections \ref{sec:finitenumber} and \ref{sec:cancellationnonstab}.
The notation $\varepsilon\to0_{\mathcal{C}}$ means that $\varepsilon$ approaches zero within $\mathcal{C}$. 

\section{Computation of the Jeffrey-Kirwan residue}\label{sec:residues}

For the examples below, $\mathcal I_{\mathcal C}[Z]$ denotes the contribution of the chosen local pole to the normalised, shifted Fourier integral in \eqref{eqn:answer2}, with the $t\rightarrow0$ limit taken last. Equivalently, it is the corresponding local Jeffrey--Kirwan residue.

We now give an explicit procedure for evaluating the residues in \eqref{eqn:Z-jk-Zhat}.
        \par By Theorem 18 of \cite{Vergne2006}, the Jeffrey-Kirwan residue in (\ref{eqn:answer1}) can be written as
        \begin{equation} \label{eqn:itstori}
            \lim_{t \to 0}\underset{\bm a = \bm P}{\jk}   \ee^{\ii t \, { \bm a}\cdot {\bm \kappa}} \hat{Z}(\bm a , \bm r, X) = \frac{1}{(2\pi\ii)^{N-1}}\int_{T(\mathcal{C},\omega)} \dd \bm \alpha \,  \hat{Z}({\bm \alpha}+\bm P, \bm r, X).
        \end{equation}

Here $T(\mathcal{C},\omega)$ is a compact oriented real cycle of dimension $N-1$ in $\mathbb{C}^{N-1}$. It can be represented by a union of tori near $P$, with orientations determined by the cone and polarisation chamber. Integration over these tori reduces to a sum of iterated residues.

We use the flag construction of \cite{SzenesVergne2004}, recalling the algorithm without reproducing its proof.

\par All subsequent constructions are local near a chosen pole $P$. Introduce

        \begin{equation}
            \bm \alpha=\bm a -\bm P \in V,
        \end{equation}
where $V$ is a real vector space of dimension $N-1$, with complexified coordinates understood in the contour integrals.

Let $V^*$ be the dual space of linear forms, such as $\alpha_{uv}$, and let $\phi(\bm\alpha)$ have local singular behaviour
        \begin{equation}\label{eqn:phi}
 \phi(\bm\alpha)=\frac{f(\bm\alpha)}{\prod_{\delta\in\Delta}\delta(\bm\alpha)^{m_\delta}},
 \qquad m_\delta\in\mathbb Z_{>0},
\end{equation}

Here $f$ is holomorphic near the pole. For residue purposes the integrand in \eqref{eqn:itstori} has this form. At fixed instanton order, the one-loop and instanton factors are rational, while the classical exponential can be expanded in the observable sources. At each fixed source order, the relevant residue is therefore determined by a rational expression with denominator built from the forms $\alpha_{uv}$.
        Let $\Delta\subset V^*$ be the finite set of denominator forms, with proportional forms identified, and assume that it spans $V^*$. We write $\delta\in\Delta$ and choose a basis $\sigma^*=(\xi_1^*,\ldots,\xi_{N-1}^*)$ from these forms. Adapted residue coordinates may subsequently be rescaled to have unit Jacobian. Let $\mathcal{FL}(\Delta)$ denote the set of flags
        \begin{equation}\label{eqn:res-flag}
        F=[F^{(0)}=\{0\} \subset F^{(1)} \subset \ldots \subset F^{(N-1)} =V^*], \quad \dim F^{(j)}=j,
        \end{equation}
        such that $\Delta$ contains a basis of $F^{(j)}$ for each $j$.

For each flag, we choose an ordered basis $\sigma^{*F}=(\xi_1^{*F},\ldots,\xi_{N-1}^{*F})$ adapted to its subspaces and normalised by $\dd\xi_1^{*F}\wedge\cdots\wedge\dd\xi_{N-1}^{*F}=\dd\mu$. The corresponding coordinates are $u_j=\xi_j^{*F}(\bm u)$.

The iterated residue associated with $F$ is
        \begin{equation}
            \underset{F}{\res} \phi ({\bm u})= \underset{u_{N-1}=0}{\res} \ldots \underset{u_{1}=0}{\res} \phi(u_1,\ldots, u_{N-1}),
        \end{equation}

At each step, the higher-index variables are held fixed and non-zero. Equivalently,
        \begin{equation}
            \underset{F}{\res} \phi = \frac{1}{(2 \pi \ii)^{N-1}} \int_{T_F} \phi \, \dd \mu,
        \end{equation}
where
        \begin{equation}
            T_F=\{u\in V_{\mathbb{C}}:\ |u_j|=\epsilon_j,\ j=1,\ldots,N-1\},
        \end{equation}

with orientation $\dd\arg u_1\wedge\cdots\wedge\dd\arg u_{N-1}$ and radii $0<\epsilon_1\ll\cdots\ll\epsilon_{N-1}$. Here $V_\mathbb{C}$ denotes the complexification of $V$.

The cone $\mathcal{C}$ and polarisation $\omega$ determine which flags contribute and with which signs.

We choose the sign of each denominator form so that the resulting set $\Delta_\mathcal{C}$ satisfies $\delta_\mathcal{C}(\bm\varepsilon)>0$ for $\bm\varepsilon\in\mathcal{C}$.

For each flag, we define
        \begin{equation}
            \ell_j^{\mathcal C,F}=\sum_{\delta\in\Delta_{\mathcal C}\cap F^{(j)}}\delta.
        \end{equation}

These covectors depend on $\mathcal{C}$. The last, $\ell_{N-1}^{\mathcal{C},F}$, sums all elements of $\Delta_\mathcal{C}$ and is independent of the flag.

A flag is proper when $\ell_1^{\mathcal{C},F},\ldots,\ell_{N-1}^{\mathcal{C},F}$ are linearly independent.

The orientation weight $\nu_\mathcal{C}(F)\in\{0,\pm1\}$ is defined by
        \begin{itemize}
            \item $\nu_{\mathcal{C}}(F)=0$ if $F$ is not proper;
            \item  $\nu_{\mathcal{C}}(F)=1$ if $F$ is proper and $(\ell_1^{\mathcal{C},F},\ldots,\ell_{N-1}^{\mathcal{C},F})$ is a positively oriented basis;
            \item  $\nu_{\mathcal{C}}(F)=-1$ if $F$ is proper and $(\ell_1^{\mathcal{C},F},\ldots,\ell_{N-1}^{\mathcal{C},F})$ is a negatively oriented basis;
        \end{itemize}

        The exponential $e^{\ii t\bm\alpha\cdot\bm\kappa}$ retains the polarisation dependence. In a basis $\sigma$ dual to $\sigma^*$, we write $\bm\alpha\cdot\bm\kappa=\sum_i\xi_i^*(\bm\alpha)\bm\kappa(\xi_i)$. We call $\kappa$ regular if $\bm\kappa(\xi_i)\neq0$ for every denominator basis and every $i$. The excluded hyperplanes are walls between polarisation chambers; restricting to regular parameters avoids the strictly semistable walls.

For a proper flag, define the closed simplicial cone
        \begin{equation}
            s^+(F,\mathcal{C})=\sum_{j=1}^{N-1}\mathbb{R}^{\geq 0} \ell_j^{\mathcal{C},F}.
        \end{equation}

Let $\mathcal{FL}^+(\Delta_\mathcal C,\kappa)$ be the set of proper flags whose cones contain $\kappa$.
        The Jeffrey--Kirwan residue is then
        \begin{equation} \label{eqn:jkasasum}
            \jk \phi=\sum_{F \in \mathcal{FL}^+(\Delta_\mathcal C,\kappa)} \nu_{\mathcal{C}}(F) \underset{F}{\res} \phi.
        \end{equation}

Once the exponential has selected the contributing flags, it can be removed in the $t\to0$ limit:
        \begin{equation}
            \lim_{t \to 0}  \jk \phi=\sum_{F \in \mathcal{FL}^+(\Delta_\mathcal C,\kappa)} \nu_{\mathcal{C}}(F) \underset{F}{\res} \lim_{t \to 0} \phi
        \end{equation}

        \begin{exampletwo*}
             The only denominator form in $\hat{Z}(\bm \alpha + \bm P, \bm r, X)$ is
            \begin{equation}
                \Delta=\{\alpha_{12}\}.
            \end{equation}
        \par We choose the volume form
        \begin{equation}
            \dd \mu = \dd \alpha_{12}.
        \end{equation}
        \par There is only one flag
        \begin{equation}
            F=[0 \subset Span(\alpha_{12})= V^*].
        \end{equation}
        \par A positively oriented basis is
        \begin{eqnarray*}
            \sigma^{*F}=(\alpha_{12}).
        \end{eqnarray*}
        \par The flag residue is the ordinary one-variable residue
        \begin{equation}
            \underset{F}{\res} \hat{Z}(\bm \alpha + \bm P, \bm r, X)=\underset{\alpha_{12}=0}{\res}\hat{Z}(\bm \alpha + \bm P, \bm r, X) .
        \end{equation}

The cones $\mathcal{C}_1$ and $\mathcal{C}_2$ are defined by $\varepsilon_{12}>0$ and $\varepsilon_{12}<0$, respectively, giving $\Delta_{\mathcal{C}_1}=\{\alpha_{12}\}$ and $\Delta_{\mathcal{C}_2}=\{-\alpha_{12}\}$.
        \par The corresponding vectors $\ell^{\mathcal{C},F}$ are simply
        \begin{eqnarray}
            \ell^{\mathcal{C}_1,F}=(\alpha_{12}), \\
            \ell^{\mathcal{C}_2,F}=(-\alpha_{12}).
        \end{eqnarray}

The orientation weights are
        \begin{eqnarray*}
            &&\dd \alpha_{12}=\dd \mu \Rightarrow \nu_{\mathcal{C}_1}(F)=1 ,\\
            &&-\dd \alpha_{12}  = - \dd \mu \Rightarrow \nu_{\mathcal{C}_2}(F)=-1 .
        \end{eqnarray*}

The polarisation selects the flag according to the position of $\kappa$ in $s^+(F,\mathcal{C})$. Using
        \begin{eqnarray*}
            {\bm \alpha} \cdot {\bm \kappa}= \frac{1}{2} \kappa_{12} \alpha_{12},
        \end{eqnarray*}
        hence $\bm \kappa \in s^+(F, \mathcal{C}_1)$ if $\kappa_{12} >0$ and $\bm \kappa \in s^+(F, \mathcal{C}_2)$ if $\kappa_{12} <0$.
        \par Hence
        \begin{eqnarray}
            &&\mathcal I_{\mathcal C_1}[\hat{Z}]=  \\ &&\frac{1}{2}(1+\sign \kappa_{12})\underset{F}{\res}\hat{Z}({\bm \alpha} +\bm P,\bm r,X) = \nonumber \\ &&\frac{1}{2}(1+\sign \kappa_{12} )\underset{\alpha_{12}=0}{\res}  \hat{Z}({\bm \alpha} +\bm P,\bm r,X)\nonumber
        \end{eqnarray}
        and
        \begin{eqnarray}
            &&\mathcal I_{\mathcal C_2}[\hat{Z}]=  \\ &&\frac{1}{2}(1-\sign \kappa_{12})(-1)\underset{F}{\res}\hat{Z}({\bm \alpha} +\bm P,\bm r,X) = \nonumber \\ &&\frac{1}{2}(-1+\sign \kappa_{12} )\underset{\alpha_{12}=0}{\res} \hat{Z}({\bm \alpha} +\bm P,\bm r,X). \nonumber
        \end{eqnarray}

        \end{exampletwo*}

        \begin{examplethree*} The linear forms appearing in the denominator of $Z(\bm \alpha + \bm P, \bm r, X)$ are
        \begin{equation}
            \Delta=\{\alpha_{12},\alpha_{23},\alpha_{13} \}.
        \end{equation}
        \par We choose the volume form
        \begin{equation}
            \dd \mu = \dd \alpha_{12} \wedge \dd \alpha_{23}.
        \end{equation}
        \par There are three flags in  $\mathcal{FL}(\Delta)$
            \begin{eqnarray*}
                F_1=[0 \subset Span(\alpha_{12})\subset V^*] \\
                F_2=[0 \subset Span(\alpha_{23})\subset V^*] \\
                F_3=[0 \subset Span(\alpha_{13})\subset V^*]
            \end{eqnarray*}

We choose positively oriented ordered bases adapted to the flags:
        \begin{eqnarray*}
            \sigma^{*F_1}=(\alpha_{12}, \,\,\,\alpha_{23}), \\
            \sigma^{*F_2}=(\alpha_{23},-\alpha_{12}), \\
            \sigma^{*F_3}=(\alpha_{13}, \,\,\, \alpha_{23}).
        \end{eqnarray*}
        \par The associated iterated residues are
        \begin{eqnarray*}
            &&\underset{F_1}{\res} \hat{Z}({\bm \alpha} +\bm P,\bm r,X)=  \underset{\alpha_{23}=0}{\res} \, \underset{{\alpha_{12}=0}}{\res}\hat{Z}({\bm \alpha} +\bm P,\bm r,X) =-B_3\\
            &&\underset{F_2}{\res} \hat{Z}({\bm \alpha} +\bm P,\bm r,X)= -\underset{\alpha_{12}=0}{\res} \, \underset{{\alpha_{23}=0}}{\res}\hat{Z}({\bm \alpha} +\bm P,\bm r,X) = -B_1\\
            &&\underset{F_3}{\res} \hat{Z}({\bm \alpha} +\bm P,\bm r,X)= \underset{\alpha_{23}=0}{\res} \, \underset{{\alpha_{13}=0}}{\res}\hat{Z}({\bm \alpha} +\bm P,\bm r,X) =-B_2
        \end{eqnarray*}

For $\mathcal{C}_1$, defined by $\varepsilon_{12},\varepsilon_{23},\varepsilon_{13}>0$, we have $\Delta_{\mathcal{C}_1}=\{\alpha_{12},\alpha_{23},\alpha_{13}\}$.
        \par The flag covectors are obtained from
        \begin{equation}
            \ell^{\mathcal{C}_1,F_1}_1=\sum \{\delta_{\mathcal{C}_1}^{(i)}, i=1, \ldots, 3, \, \delta_{\mathcal{C}_1}^{(i)} \in F_1^{(1)}\}=\alpha_{12},
        \end{equation}
        \begin{equation}
            \ell^{\mathcal{C}_1,F_1}_2=\sum \{\delta_{\mathcal{C}_1}^{(i)}, i=1, \ldots, 3, \, \delta_{\mathcal{C}_1}^{(i)} \in F_1^{(2)}\}=\alpha_{12}+\alpha_{23}+\alpha_{13}=2\alpha_{13},
        \end{equation}
        so
        \begin{equation}
            \ell^{\mathcal{C}_1,F_1}=(\alpha_{12},2\alpha_{13}).
        \end{equation}
        Similarly,
        \begin{eqnarray*}
            \ell^{\mathcal{C}_1,F_2}=(\alpha_{23},2\alpha_{13}), \\
            \ell^{\mathcal{C}_1,F_3}=(\alpha_{13},2\alpha_{13}). \\
        \end{eqnarray*}
        \par The corresponding orientation weights are
        \begin{eqnarray*}
            &&\dd \alpha_{12} \wedge \dd \alpha_{13} =\dd \mu \Rightarrow \nu_{\mathcal{C}_1}(F_1)=1 ,\\
            &&\dd \alpha_{23} \wedge \dd \alpha_{13} = - \dd \mu \Rightarrow \nu_{\mathcal{C}_1}(F_2)=-1 ,\\
            &&\dd \alpha_{13} \wedge \dd \alpha_{13} =0 \Rightarrow \nu_{\mathcal{C}_1}(F_3)=0 .
        \end{eqnarray*}

The polarisation selects the flag according to the position of $\kappa$ in $s^+(F,\mathcal{C})$. Using
        \begin{eqnarray*}
            {\bm \alpha} \cdot {\bm \kappa}=\frac{1}{3} \alpha_{12}(\kappa_1-2\kappa_2+\kappa_3)+\frac{1}{3} \alpha_{13}(\kappa_1+\kappa_2-2\kappa_3),
        \end{eqnarray*}
        so $\kappa \in s^+(F_1, \mathcal{C}_1)$ if $s_2=\sign(\kappa_1+\kappa_3-2\kappa_2)=1$ and $s_3=\sign(\kappa_1+\kappa_2-2\kappa_3)=1$.
        \begin{eqnarray*}
            {\bm \alpha} \cdot {\bm \kappa}=\frac{1}{3} \alpha_{23}(-\kappa_1+2\kappa_2-\kappa_3)+\frac{1}{3} \alpha_{13}(2\kappa_1-\kappa_2-\kappa_3),
        \end{eqnarray*}
        so $\kappa \in s^+(F_2, \mathcal{C}_1)$ if $s_2=-1$ and $s_1=\sign(\kappa_2+\kappa_3-2\kappa_1)=-1$.
        \par Hence
        \begin{eqnarray}
            &&\mathcal I_{\mathcal C_1}[\hat{Z}]= \label{DIC1} \\ &&\frac{1}{4}(1+s_2)(1+s_3)\underset{F_1}{\res}\hat{Z}({\bm \alpha} +\bm P,\bm r,X) -\frac{1}{4}(1-s_1)(1-s_2)\underset{F_2}{\res}\hat{Z}({\bm \alpha} +\bm P,\bm r,X)= \nonumber \\ &&-\frac{1}{4}(1+s_2)(1+s_3)B_3  +\frac{1}{4}(1-s_1)(1-s_2)B_1 .\nonumber
        \end{eqnarray}

The cone $\mathcal{C}_2$, defined by $\varepsilon_{12},\varepsilon_{13}>0$ and $\varepsilon_{23}<0$, is obtained from $\mathcal{C}_1$ by exchanging $2$ and $3$. Its contribution is therefore related to \eqref{DIC1} by the same permutation.

The volume form, flags, adapted bases and associated iterated residues remain unchanged.
        \par We have a new $\Delta_{\mathcal{C}_2}=\{\alpha_{12}, -\alpha_{23}, \alpha_{13}\}$ and new vectors $\ell_j^{\mathcal{C},F}$:
        \begin{eqnarray*}
            \ell^{\mathcal{C}_2,F_1}=(\alpha_{12},2\alpha_{12}), \\
            \ell^{\mathcal{C}_2,F_2}=(-\alpha_{23},2\alpha_{12}), \\
            \ell^{\mathcal{C}_2,F_3}=(\alpha_{13},2\alpha_{12}). \\
        \end{eqnarray*}
        The corresponding weights $\nu_{\mathcal{C}}(F)$ are
        \begin{eqnarray*}
            \nu_{\mathcal{C}_2}(F_1)=0 ,\\
            \nu_{\mathcal{C}_2}(F_2)=1 ,\\
            \nu_{\mathcal{C}_2}(F_3)=-1 .
        \end{eqnarray*}
        Finally,
        \begin{eqnarray*}
            {\bm \alpha} \cdot {\bm \kappa}=\frac{1}{3} (-\alpha_{23})(-\kappa_1-\kappa_2+2\kappa_3)+\frac{1}{3} \alpha_{12}(2\kappa_1-\kappa_2-\kappa_3),
        \end{eqnarray*}
        so $\kappa \in s^+(F_2, \mathcal{C}_2)$ if $s_3<0$ and $s_1<0$.
        \begin{eqnarray*}
            {\bm \alpha} \cdot {\bm \kappa}=\frac{1}{3} \alpha_{12}(\kappa_1-2\kappa_2+\kappa_3)+\frac{1}{3} \alpha_{13}(\kappa_1+\kappa_2-2\kappa_3),
        \end{eqnarray*}
        so $\kappa \in s^+(F_3, \mathcal{C}_2)$ if $s_2>0$ and $s_3>0$.
        \par Hence
        \begin{eqnarray}
            &&\mathcal I_{\mathcal C_2}[\hat{Z}]= \label{DIC2}\\
            && -\frac{1}{4}(1+s_2)(1+s_3)\underset{F_3}{\res}\hat{Z}({\bm \alpha} +\bm P,\bm r,X) +\frac{1}{4}(1-s_1)(1-s_3)\underset{F_2}{\res}\hat{Z}({\bm \alpha} +\bm P,\bm r,X)= \nonumber \\
            && \frac{1}{4}(1+s_2)(1+s_3)B_2 -\frac{1}{4}(1-s_1)(1-s_3)B_1,  \nonumber
        \end{eqnarray}

This agrees with \eqref{DIC1} after exchanging $2$ and $3$, under which all $B_i$ change sign.

        \end{examplethree*}

\section{Analysis of the results}\label{sec:analysis}
  \subsection{Comparison with the Jeffrey-Kirwan symplectic reduction}\label{ss:JK-compare}

The Jeffrey--Kirwan residue in \eqref{eqn:Z-loc} reflects the symplectic quotient underlying the calculation. Applying reduction directly \cite{BrionVergne1997} gives
\begin{equation}\label{eqn:JK-theorem}
    \mathcal{Z}=\int_{\mathcal{M}}\Omega_{\rm non-equiv}(\bm{E},\dd \bm{E})=\int_{\mathcal{K}//SL(N)}\Omega_{\rm non-equiv}(\bm{E},\dd \bm{E}).
\end{equation}

Here $\Omega_{\rm non-equiv}(\bm{E},\dd\bm{E})=\Omega_{\rm non-equiv}(\bm{E},\dd\bm{E},0)$ denotes the top-degree contribution in \eqref{eqn:Z-fin-dim}. Its equivariant extension on the unreduced space yields
\begin{equation}
    \mathcal{Z}=\frac1{N!}\sum_{\mathcal C}\lim_{t\to 0}\jk_{\alpha=0}\int_{\mathcal{K}}\Omega_{\rm non-equiv}(\bm{E},\dd \bm{E},{\rm Diag}(\alpha))e^{\ii t \mu_{K}(\alpha)}.
\end{equation}

Localising this integral on $\mathcal{K}$ reproduces \eqref{eqn:Z-loc}.

 \subsection{Weyl symmetry}\label{sec:weyl}

The sum over all cones in \eqref{eqn:answer1} makes Weyl symmetry manifest.

        \begin{exampletwo*}
            Summing over the two cones gives
            \begin{eqnarray}
                &&\mathcal{Z}= \nonumber\\
                &&\sum_{\bm r} \sum_{\bm P }\frac{1}{2} \left(\frac{1}{2}(1+\sign \kappa_{12} )\underset{\alpha_{12}=0}{\res}  \hat{Z}({\bm \alpha} +\bm P,\bm r,X)-\frac{1}{2}(1-\sign \kappa_{12} )\underset{\alpha_{12}=0}{\res}  \hat{Z}({\bm \alpha} +\bm P,\bm r,X) \right) \nonumber \\
                &&=\sum_{\bm r} \sum_{\bm P }\frac{1}{2}\sign \kappa_{12}\underset{\alpha_{12}=0}{\res}  \hat{Z}({\bm \alpha} +\bm P,\bm r,X), \label{eqn:su2sumovercones}
            \end{eqnarray}
            which is invariant under $1 \leftrightarrow 2$.
        \end{exampletwo*}

        \begin{examplethree*}
            Summing over the six cones gives
            \begin{equation}
                \mathcal{Z}=\sum_{\bm r} \sum_{\bm P }\frac{1}{6} \frac{1}{2}\left(  -s_2s_3 B_3 +s_1 s_3 B_3 +s_1 s_2 B_1-s_1s_3B_1+s_2s_3B_2-s_1s_2B_2 \right). \label{eqn:su3sumovercones}
            \end{equation}
            { Here $s_i=\operatorname{Sign}(\kappa_1+\kappa_2+\kappa_3-3\kappa_i)$ are the signs introduced just before \eqref{DIC1}.} The factor $1/2$ is fixed by the six-chamber sum. To check it explicitly, set $h_i^\pm=(1\pm s_i)/2$ and denote by $R_{ijk}$ the contribution of the chamber $\varepsilon_i>\varepsilon_j>\varepsilon_k$, before the Weyl prefactor $1/6$. With the residue orientations fixed above, \eqref{DIC1} and its Weyl transforms give
\begin{equation}\label{eqn:six-chamber-check}
\begin{aligned}
 R_{123}&=-h_2^+h_3^+B_3+h_1^-h_2^-B_1,&
 R_{132}&= h_2^+h_3^+B_2-h_1^-h_3^-B_1,\\
 R_{213}&= h_1^+h_3^+B_3-h_1^-h_2^-B_2,&
 R_{231}&=-h_1^+h_3^+B_1+h_2^-h_3^-B_2,\\
 R_{312}&=-h_1^+h_2^+B_2+h_1^-h_3^-B_3,&
 R_{321}&= h_1^+h_2^+B_1-h_2^-h_3^-B_3.
\end{aligned}
\end{equation}
For example, the coefficient of $B_1$ in their sum is
\begin{equation}
 h_1^-h_2^- -h_1^-h_3^- -h_1^+h_3^+ +h_1^+h_2^+
 =\frac12s_1(s_2-s_3).
\end{equation}
The other coefficients follow by cyclic permutation. Thus
\begin{equation}\label{eqn:rank-three-normalisation}
 \frac1{6}\sum_{\sigma\in S_3}R_{\sigma(1)\sigma(2)\sigma(3)}
 =\frac1{12}\bigl[
 s_1(s_2-s_3)B_1+s_2(s_3-s_1)B_2+s_3(s_1-s_2)B_3
 \bigr],
\end{equation}
which is precisely \eqref{eqn:su3sumovercones}. This calculation does not require the relation $B_1+B_2+B_3=0$. Under a Weyl permutation $\sigma$, the residue convention gives $B_i\mapsto\operatorname{sgn}(\sigma)B_{\sigma(i)}$, whereas $s_i\mapsto s_{\sigma(i)}$; the full expression is therefore Weyl invariant.
        \end{examplethree*}

Let $\mathscr K_{\rm ord}(c_1)$ denote divisor-wise ordered jump arrays satisfying $\sum_{u,\ell}k_u^{\divl{\ell}}[D_{\divl{\ell}}]=c_1$, and let $\widehat{\mathscr K}(c_1)$ be their distinct divisor-wise permutations. The equality of the cone contributions follows from the unresummed expression
        \begin{equation} \label{eqn:moreWeylsym}
            \mathcal{Z}(X,\omega)=\frac{1}{N!} \sum_{{\bm k} \in \mathscr K_{\rm ord}(c_1)}\sum_{\bm \sigma\in \frac{S_N^{\chi}}{G({\bm k})}} \sum_{\mathcal{C}}    \lim_{t \to 0}\underset{\bm a = \bm P(\bm \sigma(\bm k))}{\jk}   \ee^{\ii t \, { \bm a}\cdot {\bm \kappa(\bm\sigma(\bm k))}} \hat{Z}(\bm a , \bm r(\bm \sigma(\bm k)), X) .
        \end{equation}

After summing over the permutation data, all cone contributions are equal. Hence
        \begin{eqnarray}
            \mathcal{Z}(X,\omega)= \sum_{{\bm k} \in \mathscr K_{\rm ord}(c_1)}\sum_{\bm \sigma\in \frac{S_N^{\chi}}{G({\bm k})}}    &\lim_{t \to 0}&\underset{\bm a = \bm P(\bm \sigma(\bm k))}{\jk}   \ee^{\ii t \, { \bm a}\cdot {\bm \kappa(\bm \sigma(\bm k))}} \hat{Z}(\bm a , \bm r(\bm \sigma(\bm k)), X)  \label{eqn:Zasasumoverperm}\\
            =\sum_{\hat{\bm k} \in \widehat{\mathscr K}(c_1)}  &\lim_{t \to 0}&\underset{\bm a = \bm P(\hat{\bm k})}{\jk}   \ee^{\ii t \, { \bm a}\cdot {\bm \kappa}(\hat{\bm k})} \hat{Z}(\bm a , \bm r(\hat{\bm k}), X)  \label{eqn:Zasasumoverallk}\\ = \sum_{{\bm r} \in L(c_1)} \sum_{\bm P }    &\lim_{t \to 0}&\underset{\bm a = \bm P}{\jk}   \ee^{\ii t \, { \bm a}\cdot {\bm \kappa}(\bm r)} \hat{Z}(\bm a , \bm r, X) , \label{eqn:Zasasumoverfluxes}
        \end{eqnarray}

Here $\mathcal{C}$ may be any cone; Weyl symmetry is retained through the sums over the flux and permutation data.

In practice, one first sums over cones and simplifies the sign factors, as in \eqref{eqn:su2sumovercones} and \eqref{eqn:su3sumovercones}, and then uses the equality of the Weyl-related contributions.

    \begin{examplethree*}
        \begin{eqnarray}
            &&\mathcal{Z}=\sum_{{\bm k} \in \mathscr K_{\rm ord}(c_1)}\sum_{\bm \sigma\in \frac{S_3^{\chi}}{G({\bm k})}} \frac{1}{6} \frac{1}{2}\left(  -s_2s_3 B_3 +s_1 s_3 B_3 +s_1 s_2 B_1-s_1s_3B_1+s_2s_3B_2-s_1s_2B_2 \right) \nonumber\\  \label{eqn:s1s2B1}&&=\frac{1}{2}\sum_{{\bm k} \in \mathscr K_{\rm ord}(c_1)}\sum_{\bm \sigma\in \frac{S_3^{\chi}}{G({\bm k})}}  s_1 s_2 B_1
        \end{eqnarray}
    \end{examplethree*}

The last line of \eqref{eqn:s1s2B1} follows from the invariance of the complete summation domain under simultaneous Weyl relabelling. The six terms in the square brackets of \eqref{eqn:rank-three-normalisation} then have equal sums: a transposition relates each negatively signed term to a positively signed one, including the orientation sign of $B_i$. Their sum is consequently six times the sum of $s_1s_2B_1$. Multiplication by $1/12$ gives the coefficient $1/2$ in \eqref{eqn:s1s2B1} and Section~\ref{app:algorithm}. This relabelling argument applies to the full sum, not to an individual flux configuration.

We use the equivalent forms \eqref{eqn:Zasasumoverperm}--\eqref{eqn:Zasasumoverfluxes} depending on the task at hand.

    \subsection{Finite non-equivariant limit}

We study the non-equivariant limit  $\epsilon_{1,2}\to 0$ of $\mathcal{Z}$, using \eqref{eqn:Zasasumoverfluxes}.

 Schematically, the partition function can be written as
    \begin{equation}
       \mathcal{Z}=\sum_{\bm{r}}\sum_{\bm P} \lim_{t \to 0}\underset{\bm a = \bm P}{ \jk} \ee^{\ii t \alpha \cdot \kappa} Z(\bm a)= \sum_{F}s_{F} \underset{F}{\res}\hat{Z}(\bm \alpha + \bm P,\bm{r}),
\end{equation}
where the rightmost sum runs over the flags as explained in Section \ref{sec:residues}, and $s_{F}\in \{-1,0,1\}$ is the weight computed according to the procedure described there. We have suppressed the summation over the non-equivariant fluxes $\bm{r}$, because in this subsection we will assume that $\bm{r}$ is fixed. The signs $s_F$ depend on $\bm{r}$ and the polarisation form, but not on the point $\bm{P}$. The sum over the poles is in general infinite. However, if we write\footnote{See \cite{Bonelli:2020xps}  and Subsection \ref{ssec:residues-opt-global} for an explanation of the power of $q$.}
\begin{equation}
     \hat{Z}(\bm a ,\bm{r})=\sum_{n=0}^{\infty} \hat{Z}^{n}(\bm a,\bm{r})q^{\hat{c}_2(\hat{k})+n},
\end{equation}
where  $\hat{Z}^{n}$ is the contribution of the framed fixed points with $n$ point-like instantons on the $\ell$th patch (for each $\ell$), then each summand has finitely many poles. Thus, we can write the sum of the iterated residues at all poles as an iterated contour integral,
\begin{equation}
   \sum_{\bm P} \underset{F}{\res}\hat{Z}^{n}(\bm \alpha + \bm P,\bm{r})= \frac{1}{(2\pi \ii)^{N-1}}\oint_{|a_{u_{N-1}v_{N-1}}|=R_{N-1}} \ldots  \oint_{|a_{u_{1}v_{1}}|=R_{1}}  \dd \bm a \,  \hat{Z}^{n}(\bm a, \bm r) 
\end{equation}
where the choice of $u_i,v_i$ depends on the flag $F$, and the radii $R_1<R_2<\ldots<R_N$ are chosen so that the contours enclose all the poles of $\hat{Z}^{n}$. To show the existence of the non-equivariant limit, it is enough\footnote{We recall that we are treating $\mathcal{Z}$ as a formal power series in $q$, so we do not care about convergence of this series. The finiteness of the number of non-cancelled contributions at each power of $q$ is discussed in the next subsection.} to show that the expression above has such a limit for each $F$, $\bm{r}$ and $n$. 
        \begin{examplethree*}
        \begin{eqnarray}
            \mathcal{Z}(X,\omega)=\frac{1}{2}\sum_{{\bm r} \in L(c_1)}  s_1 s_2  \sum_{\bm P} \underset{\alpha_{12}=0}{\res} \, \underset{{\alpha_{23}=0}}{\res}\hat{Z}({\bm \alpha} +\bm P,\bm r,X) = \\
           \sum_{\bm{n}} \frac{1}{2}\sum_{{\bm r} \in L(c_1)}   \frac{s_1 s_2}{(2 \pi \ii)^2} \oint_{|a_{12}|=R_2} \oint_{|a_{23}|=R_1}\hat{Z}^{\bm{n}}({\bm a},\bm r,X)\,da_{23}\,da_{12} , \quad R_1<R_2, \, R_1 \to \infty .
        \end{eqnarray}
        The weight factors $s_1 s_2=\sign (\kappa_2+\kappa_3-2\kappa_1)\sign (\kappa_1+\kappa_3-2\kappa_2)$ depend only on the fixed polarisation $\omega$ and the flux $\bm r$.
    \end{examplethree*}
The key observation is that the positions of the poles are proportional to $\epsilon_{1,2}$. Thus, in the limit $\epsilon_{1,2}\to 0$ the poles can only move closer to the origin, and we can keep the contours fixed. This allows us to write

    \begin{eqnarray}
        \lim_{\epsilon_1,\epsilon_2 \to 0} \oint_{|a_{u_{N-1}v_{N-1}}|=R_{N-1}} \ldots  \oint_{|a_{u_{1}v_{1}}|=R_{1}}  \dd \bm a \,  \hat{Z}^{n}(\bm a, \bm r) = \\
  oint_{|a_{u_{N-1}v_{N-1}}|=R_{N-1}} \ldots  \oint_{|a_{u_{1}v_{1}}|=R_{1}}  \dd \bm a \,    \lim_{\epsilon_1,\epsilon_2 \to 0} \hat{Z}^{n}(\bm a, \bm r)
    \end{eqnarray}
    provided that the limit under the integral exists. 
It remains to examine the framed partition function. At this moment we can go back to working with the full framed partition function $\hat{Z}$ rather than with coefficients $\hat{Z}^n$. Indeed, since the expansion in $q$ is understood as a formal power series, it commutes with any limits.
We recall that
\begin{equation}\label{eqn:prepot-intro}
    Z_{\mathbb{C}^2}(\bm{a},\epsilon_1,\epsilon_2)=\ee^{ \frac{1}{\epsilon_1 \epsilon_2}\mathcal{F}(\bm a, \epsilon_1, \epsilon_2)}, 
\end{equation}
so
\begin{equation}\label{eqn:log-Z}
   \ln(\hat{Z}(\bm{a},\bm{r}))= \sum_{\ell}\frac{1}{\epsilon_1^{\patl{\ell}}\epsilon_2^{\patl{\ell}}}\mathcal{F}_{n_{\patl{\ell}}}(\bm{a}^{\patl{\ell}},\epsilon_1^{\patl{\ell}},\epsilon_2^{\patl{\ell}}),
\end{equation}
where
\begin{equation}
    \bm{a}^{\patl{\ell}}=\bm{a}+\hat{\bm{k}}^{\divl{\ell}}\epsilon_1^{\patl{\ell}}+\hat{\bm{k}}^{\divl{\ell+1}}\epsilon_2^{\patl{\ell}},
\end{equation}
and $\hat{\bm{k}}^{\divl{\ell}}=\hat{k}^{\divl{\ell}}_{\bullet}$. 

At this point we could refer to the general results in equivariant geometry, similar to what we describe in the next subsection. However, let us provide a straightforward algebraic computation that shows explicitly how the singular terms that arise in the computation cancel. First of all, due to the properties of the local equivariant parameters,
    \begin{equation}
       \left(\sum_l \frac{1}{\epsilon_1^{\patl{\ell}} \epsilon_2^{\patl{\ell}}}\right)=0,
    \end{equation}
    so the leading term with respect to $\epsilon_{1,2}$ in (\ref{eqn:log-Z}) cancels out.

 In the next orders of the non-equivariant limit, once we have a product $\epsilon_1^{\patl{\ell}}\epsilon_2^{\patl{\ell}}$, the singularity disappears. So, the only dangerous part is
 \begin{equation}\label{eqn:prep-sing}
 \sum_{m=1}^{\infty} \frac{1}{m!}\sum_{\ell}\left(\frac{\left(\epsilon_1^{\patl{\ell}}\right)^{m-1}}{\epsilon_2^{\patl{\ell}}}\frac{\partial \mathcal{F}(\bm{a}^{\patl{\ell}},\epsilon_1^{\patl{\ell}},\epsilon_2^{\patl{\ell}})}{\partial\left( \epsilon_1^{\patl{\ell}}\right)^m }\Bigg|_{\epsilon_1=\epsilon_2=0}+\frac{\left(\epsilon_2^{\patl{\ell}}\right)^{m-1}}{\epsilon_1^{\patl{\ell}}}\frac{\partial \mathcal{F}(\bm{a}^{\patl{\ell}},\epsilon_1^{\patl{\ell}},\epsilon_2^{\patl{\ell}})}{\partial\left( \epsilon_2^{\patl{\ell}}\right)^m }\Bigg|_{\epsilon_1=\epsilon_2=0} \right).
\end{equation}
\par 
Let us compute the derivatives. We have
\begin{equation}
    \frac{\partial \mathcal{F}(\bm{a}^{\patl{\ell}},\epsilon_1^{\patl{\ell}},\epsilon_2^{\patl{\ell}})}{\partial\left( \epsilon_1^{\patl{\ell}}\right)^m }\Bigg|_{\epsilon_1=\epsilon_2=0}=    \frac{\partial \mathcal{F}(\bm{a}+k_1^{\divl{\ell}}\epsilon,\epsilon,0)}{\partial\epsilon^m }\Bigg|_{\epsilon=0}=:C_m^{\divl{\ell}},
\end{equation}
\begin{equation}
    \frac{\partial \mathcal{F}(\bm{a}^{\patl{\ell}},\epsilon_1^{\patl{\ell}},\epsilon_2^{\patl{\ell}})}{\partial\left( \epsilon_2^{\patl{\ell}}\right)^m }\Bigg|_{\epsilon_1=\epsilon_2=0} =\frac{\partial \mathcal{F}(\bm{a}+k_1^{\divl{\ell+1}}\epsilon,0,\epsilon)}{\partial\epsilon^m }\Bigg|_{\epsilon=0}=C_m^{\divl{\ell+1}},
\end{equation}
where we replaced the dummy variable $\epsilon_{1,2}^{\patl{\ell}}$ with a generic symbol $\epsilon$ for clarity, and used the fact that $\mathcal{F}$ is symmetric with respect to permutation of the equivariant parameters. Shifting the index $\ell$ in the second term and using the relations between the local equivariant parameters from Appendix \ref{app:toric}, we can write the potential singularity (\ref{eqn:prep-sing}) as
\begin{eqnarray}
     \sum_{m=1}^{\infty} \frac{1}{m!}\sum_{\ell}C_{m}^{\divl{\ell}}\left(\frac{\left(\epsilon_1^{\patl{\ell}}\right)^{m-1}}{\epsilon_2^{\patl{\ell}}}+\frac{\left(\epsilon_2^{\patl{\ell-1}}\right)^{m-1}}{\epsilon_1^{\patl{\ell-1}}} \right)=    \\
     \nonumber
     \sum_{m=1}^{\infty} \frac{1}{m!}\sum_{\ell}C_{m}^{\divl{\ell}}\left(\frac{\left(\epsilon_1^{\patl{\ell}}\right)^{m-1}}{\epsilon_2^{\patl{\ell}}}-\frac{\left(\epsilon_1^{\patl{\ell}}+h_{\divl{\ell}}\epsilon_2^{\divl{\ell}}\right)^{m-1}}{\epsilon_2^{\patl{\ell}}} \right).
\end{eqnarray}

The right-hand side is clearly regular. Thus, the sum (\ref{eqn:log-Z}) has a finite non-equivariant limit, and so does $\hat{Z}$. At this point, one might object that the prepotential $\mathcal{F}(a,\epsilon_1,\epsilon_2)$ has cuts that will inevitably cross the contour. To see that this is not a problem, first of all we note that this does not happen for the instantonic contribution\footnote{We discuss separation of instantonic and perturbative parts in Subsection \ref{ssec:residues-opt-global}.} (as long as we deal with a formal power series of $q$). This follows just from the fact that the $q$-expansion of the instantonic contribution starts from $1$. 

For the perturbative part, one can verify that although the prepotential has logarithmic singularities, after summation over $\ell$ and exponentiation they give integer powers of $a_{uv}$. But it is simpler to just look at the finite expression for the one-loop and classical parts (see \cite[equations (4.4-4.9)]{Bonelli:2020xps}) to find that they indeed have a finite non-equivariant limit.

In this light, the form (\ref{eqn:prepot-intro}) is just a convenient tool, presenting certain algebraic properties of the instantonic partition function. The entire argument above can be written in completely algebraic terms.

We underline that the crucial point of the argument above is the possibility of keeping the contours fixed. We could do that because the formula (\ref{eqn:answer2}) contains the sum over all possible poles, without any selection directed by the stability conditions.  

    \subsection{Cancellation of non-stable contributions} \label{sec:cancellationnonstab}

The formulas (\ref{eqn:answer1}) and (\ref{eqn:answer2}) are not completely meaningful, because there is no guarantee that they give a finite number of contributions to any given order in terms of $q$. This happens because, as already mentioned in Subsection \ref{ss:abelian}, the Chern class of a reflexive hull of a framed fixed point sheaf $\hat{c}_2(k)$ is not bounded from below. It was also said there that the full second Chern class is positive for the fixed points that arise in the compactification of the moduli spaces of the stable sheaves. However, in (\ref{eqn:answer1}) and (\ref{eqn:answer2}) we sum over all fixed points, not just the stable ones. We can do that because the stability conditions are already embedded in the action we started with. So, the components of the space of bifiltrations that do not contain any stable configuration should just produce zero in the end.

In practice this means that we must limit the summation over $\hat{\bm{k}}$ to a finite region to compute the Donaldson invariants in a finite time. The summation region must contain all points satisfying the stability conditions, but as long as it stays invariant with respect to the partial Weyl permutations, it can be larger than the stability region, because the unstable configurations cancel out automatically\footnote{Of course, it may increase the computational time required.}. The stability conditions can be written as inequalities on the jumps $\bm{k}$ \cite{Klyachko1991moduli}. For the case of $U(3)$ theory on $\mathbb{P}^2$ they were explicitly listed in \cite{kool2011fixed,Bonelli:2020xps}. We do not reproduce them here to save space. 

{ Related cancellations occur in $PU(2)$ monopole theory with $h^{2,0}>0$ \cite[Theorem~11.1]{KoolManschotThomas2026} and in Laarakker's work on unstable Higgs loci \cite{Laarakker2018monopole,Laarakker2019vertical}. The analogy with our JK cancellations remains qualitative. A possible route to compare the results would be to compute the monopole contributions via supersymmetric localisation from the quiver representation of flag of sheaves \cite{Bonelli:2019lal,Bonelli:2019het}. }

In the rest of this subsection, we summarise an argument that shows the cancellation of the poles that do not satisfy the stability conditions directly, using only the properties of the partition function. We use the interpretation via equivariant cohomology developed in Subsection~\ref{ss:JK-compare} as inspiration.  { The following argument concerns the algebraic residue sum; its extension to the compactified geometric construction is part of the analytic input specified in Section~\ref{sec:sketch}.}

We write $\mathcal{K}_{\bm{k},\bm{\rho},\bm{Y}}$ for the space of bifiltrations with jumps $\bm{k}$, relative-position data $\bm{\rho}$ and Young diagrams $\bm{Y}$; for empty $\bm{Y}$, this reduces to the corresponding filtration space. The moment map is denoted by $\mu_K$. A direct residue-level verification of the unstable-orbit cancellation can be organised as follows.
\begin{enumerate}

\item Use the residue relation for Nekrasov partition functions, analogous to Zamolodchikov's recursion, to obtain a factorisation of the form
    \begin{equation}
        \hat{Z}_{\bm{\sigma}}(\bm{\alpha})=\frac{1}{\Delta_{\bm{k},\bm{\sigma},\varnothing}(\bm{\alpha})}W_{\bm{\sigma}}(\bm{\alpha}^{\divl{1}},\ldots,\bm{\alpha}^{\divl{\chi}})_{\bm{\alpha}^{\divl{\ell}}=\bm{\alpha}}
    \end{equation}

Here $\bm\sigma$ labels a fixed point and $\Delta_{\bm k,\bm\sigma,\varnothing}$ is the relevant Euler denominator, with multiplicities and signs determined by its tangent weights. The numerator is expected to obey the divisibility relation
    \begin{equation}\label{eqn:GKM-rel}
        W_{\bm{\sigma}}(\bm{\alpha}^{\divl{1}},\ldots, \bm{\alpha}^{\divl{\chi}})-W_{\bm{\sigma}\circ \bm{\tau}_{uv}^{\divl{\ell}}}(\bm{\alpha}^{\divl{1}},\ldots, \bm{\alpha}^{\divl{\chi}})\sim \alpha_{uv}^{\divl{\ell}},
    \end{equation}

where $\bm{\tau}_{uv}^{\divl{\ell}}$ exchanges $u$ and $v$ in the $\ell$th flux. The auxiliary parameters $\alpha^{\divl{\ell}}$ keep track of the independent divisor data.

\item Interpret \eqref{eqn:GKM-rel} as a moment-graph relation in the equivariant cohomology of flag varieties. The construction in \cite{Tymoczko2007} provides a framework for describing its solutions.

\item Apply the Jeffrey--Kirwan prescription \cite{Vergne2006} to the sum over $S_N^\chi/G(\bm{k})$. For an unstable orbit, the required cancellation is the vanishing of this total contribution, in agreement with the empty symplectic quotient.
\end{enumerate}

\subsection{Contribution of the isolated fixed points}\label{ssec:iso-fp}
The space $\mathcal{M}$ can be written as a disjoint union,
\begin{equation}
    \mathcal{M}=\bigsqcup_{d=0}^{\infty}\mathcal{M}_{d},
\end{equation}
where $\mathcal{M}_{d}$ is the $d$-dimensional component. Thus,
\begin{equation}
    \mathcal{Z}=\sum_{d=0}^{\infty}\mathcal{Z}_{d},
\end{equation}
where $\mathcal{Z}_{d}$ is the contribution of $\mathcal{M}_d$. The first term of this expansion is the sum of the contributions of isolated fixed points:
\begin{equation}
    \mathcal{Z}_0=\sum_{(\bm{k},\bm{\rho},\bm{Y})\in \mathcal{M}_{\rm 0-dim}}\Omega_{\rm non-equivariant}(\bm{E}_{\bm{k},\bm{\rho},\bm{Y}},0,0).
\end{equation}
Here we use the fact that the isolated fixed points are enumerated by the positions of the jumps $\bm{k}\in \mathbb{Z}^{N\chi}$, the tuple of permutations $\bm{\rho}\in S_N^{\chi}$ indicating a degeneracy cell and a $\chi\times N$-tuple of  Young diagrams $\bm{Y}$. { This labels the local fixed-point data; only tuples satisfying the isolation conditions stated below are included.} We underline that, although the enumeration of the isolated fixed points is very similar to the enumeration of the framed sheaves in Subsection \ref{ss:abelian}, the bifiltrations $\bm{E}_{\bm{k},\bm{\rho},\bm{Y}}$ and $\hat{\bm{E}}_{\bm{k},\bm{\sigma},\bm{Y}}$ (and the corresponding sheaves) are very different. The former are stable and unframed, while the latter are unstable and framed. 

Not all tuples $(\bm{k},\bm{\rho},\bm{Y})$ correspond to an isolated fixed point. The filtrations should be sufficiently degenerate (a restriction on $\rho$), or have enough coincident jumps (restriction on $\bm{k}$), and the Young diagrams should not admit { blinking groups, introduced in \cite[Section~3]{Sysoeva:2022syp}} (restriction on $\bm{Y}$). So, the summation is limited to the set  $\mathcal{M}_{\rm 0-dim}$.

The contribution of each isolated fixed point is
\begin{equation}
    \Omega_{\rm non-equiv}(\bm{E}_{\bm{k},\bm{\rho},\bm{Y}},0,0)=e_T(\mathcal{T}_{\bm{E}}\mathcal{M}_{\rm inst})^{-1}q^{k_c(\bm{k})}e^{\mathcal{O}(\bm{k})}=\left(\det_{\mathcal{T}_{\bm{E}}\mathcal{M}_{\rm inst}}(\ii L_{V}^E)\right)^{-1}q^{k_c(\bm{E}_{\bm{k},\bm{\rho},\bm{Y}})}e^{\mathcal{O}(\bm{E}_{\bm{k},\bm{\rho},\bm{Y}})}
\end{equation}
This result can equivalently be obtained by localisation of the integral over $\mathcal{M}_{\rm inst}$, or by counting contributions of the non-equivariant modes as in Subsection \ref{ssec:non-equiv}.  In the absence of the fermionic zero-modes and the equivariant parameter associated with the gauge group $\mathfrak{a}$, the right-hand side can be deduced from Klyachko's character \cite{klyachko1991vector} also for unframed sheaves, resulting in
\begin{equation}\label{eqn:Omega-isolated}
    \Omega_{\rm non-equivariant}(\bm{E}_{\bm{k},\bm{\rho},\bm{Y}},0,0)=\left(\prod_{\ell=1}^{\chi}Z^{Y^{\divl{\ell}}_{\bullet}}_{\mathbb{C}^2}(k_{\bullet}^{\divl{\ell}}\epsilon^{\patl{\ell}}_1+k_{\rho^{\patl{\ell}}(\bullet)}^{\divl{\ell+1}}\epsilon^{\patl{\ell}}_2,\epsilon_1^{\patl{\ell}},\epsilon_2^{\patl{\ell}},q_{\divl{\ell}})\right)'q^{\frac{N-1}{2N}c_1^2},
\end{equation}
where $k_{\rho^{\patl{\ell}}(\bullet)}^{\divl{\ell+1}}=(k_{\rho^{\patl{\ell}}(1)}^{\divl{\ell+1}},\ldots,k_{\rho^{\patl{\ell}}(N)}^{\divl{\ell+1}} )$, and the prime indicates that the singular factors are omitted.  In this case there is no analogue of the abelian fluxes $\hat{\bm{k}}$, appearing in (\ref{eqn:Omemga-nonew}), and combining the position of jumps $\bm{k}$ and the permutations $\bm{\sigma}$.
\par
From (\ref{eqn:Omega-isolated}) we have
\begin{equation}\label{eqn:answer-iso}
    \mathcal{Z}_0=\sum_{(\bm{k},\bm{\rho},\bm{Y})\in \mathcal{M}_0 } \left(\prod_{\ell=1}^{\chi}Z^{Y^{\divl{\ell}}_{\bullet}}_{\mathbb{C}^2}(k_{\bullet}^{\divl{\ell}}\epsilon^{\patl{\ell}}_1+k_{\rho^{\patl{\ell}}(\bullet)}^{\divl{\ell+1}}\epsilon^{\patl{\ell}}_2,\epsilon_1^{\patl{\ell}},\epsilon_2^{\patl{\ell}},q_{\divl{\ell}})\right)'q^{\frac{N-1}{2N}c_1^2}.
\end{equation}
In general, this gives only part of the partition function. However, if we limit ourselves to the lowest orders in the instanton-counting parameter $q$, $\mathcal{Z}_0$ can be the only contribution. This happens because the maximally degenerate (among the ones satisfying stability conditions) filtrations, on the one hand, are completely determined by the combinatorial data (and thus isolated), and on the other hand have lower second Chern class \cite{Klyachko1991moduli}. This idea was used in \cite{vanBree2023} to compute the lowest order contributions to the Donaldson invariants (see also Section \ref{sec:math-comparison}), with the Euler class computed via localisation in K-theory rather than Klyachko's character.

To understand how this expression can be compared with the lowest orders of (\ref{eqn:answer1}), let us consider the special case $N=2$, $\chi=3$ (so, $M=\mathbb{P}^2$). In this case, all smooth instantons are isolated. The point-like instantons make the situation more complicated, because new degrees of freedom appear when blinking groups are present \cite{Sysoeva:2022syp}. However, integration over these extra degrees of freedom does not require the Jeffrey-Kirwan construction and thus can be performed directly by localisation.  The details will be explained in \cite{BonelliToAppear}. The result is an exact expression
\begin{equation}
    \mathcal{Z}_{\mathbb{P}^2,U(2)}=\sum_{\bm{k}\in R_{\rm stable}(c_1)} \sum_{\bm{Y}}\left(\prod_{\ell=1}^{\chi}Z^{Y^{\divl{\ell}}_{\bullet}}_{\mathbb{C}^2}(k_{\bullet}^{\divl{\ell}}\epsilon^{\patl{\ell}}_1+k_{\rho^{\rm general}(\bullet)}^{\divl{\ell+1}}\epsilon^{\patl{\ell}}_2,\epsilon_1^{\patl{\ell}},\epsilon_2^{\patl{\ell}},q_{\divl{\ell}})\right)'q^{\frac{N-1}{2N}c_1^2}
\end{equation}
where the sum goes over the positions of the jumps satisfying Klyachko's stability inequalities, and all Young diagrams. This expression can be written as a residue of the form
\begin{equation}\label{eqn:Z-CP2U2}
     \mathcal{Z}_{\mathbb{P}^2,U(2)}=\sum_{\bm{k}\in R_{\rm stable}(c_1)} \res_{\alpha_{12}=0}\left(\prod_{\ell=1}^{\chi}Z_{\mathbb{C}^2}(k_{\bullet}^{\divl{\ell}}\epsilon^{\patl{\ell}}_1+k_{\rho^{\rm general}(\bullet)}^{\divl{\ell+1}}\epsilon^{\patl{\ell}}_2,\epsilon_1^{\patl{\ell}},\epsilon_2^{\patl{\ell}}+\bm{\alpha},q_{\divl{\ell}})\right)q^{\frac{N-1}{2N}c_1^2}.
\end{equation}
Here we summed each factor over the corresponding $N$-tuple of Young diagrams, and used the fact that the pole of the expression whose residue is taken is simple \cite{Bonelli:2020xps}, so taking the residue is the same as omitting the singular factor. This expression was derived in \cite{gottsche2008instanton}, also using equivariant localisation to isolated fixed points, but with a derivation of the Euler class independent of \cite{klyachko1991vector} of the tangent bundle.
\par
From Subsection \ref{sec:cancellationnonstab}, we know that the contribution of the unstable sheaves cancels out, so the only remaining difference between (\ref{eqn:Z-CP2U2}) and (\ref{eqn:answer1}) is the way the positions of the jumps are permuted. Since the residue is simple, only the leading orders of the partition functions contribute. So, only an overall sign of the contribution depends on the order of $k$s \cite{Sysoeva:2022syp}. As a result, the contributions of the unstable sheaves in (\ref{eqn:answer1}) cancel out, and the contributions of the stable ones are the same as in (\ref{eqn:Z-CP2U2}), up to combinatorial factors which are treated accurately in \cite{Sysoeva:2022syp}. 
\par 
In general, for $U(2)$-theory, by (\ref{eqn:Delta-equiv}) and (\ref{eqn:Delta-full}), the denominator of the total partition function behaves as $\Delta_{\bm{k},\bm{\sigma},\bm{Y}}(\bm{\alpha})\sim \alpha_{12}^{d-2}$, where $d$ is the dimension of the corresponding component of $\mathcal{K}$. Since $\mathcal{M}$ is constructed as quotient by a 3-dimensional group $PGL(2)$, we conclude that the poles of the total partition function of order $d-2$ correspond to the contributions of $\mathcal{M}_{d-3}$. In particular, for isolated fixed points we have $d=3$ and the argument above allows us to conclude that (\ref{eqn:answer-iso}) coincides with (\ref{eqn:answer1}) in the lowest orders of $q$. 
\par 
From (\ref{eqn:Delta-equiv}) and (\ref{eqn:Delta-full}) it is easy to see that the isolated fixed points correspond to simple poles also for higher $N$. Here we say that a function of several variables has a simple pole at a point if all the iterated residues (\ref{eqn:res-flag}) depend only on the leading behaviour of that function at that point, and at least some of the residues are non-zero. Then, as in the $N=2$ case, the prime in (\ref{eqn:answer-iso}) can be replaced by a residue, which turns out to be the Jeffrey-Kirwan residue, and the permutations of $k$s in the arguments of the partition function do not affect the residue. { For this comparison we use the simple-pole identification with the JK residue; a complete combinatorial derivation is deferred to \cite{BonelliToAppear}.}
\par
We conclude that the partition function (\ref{eqn:answer1}) agrees with the known results of \cite{vanBree2023,gottsche2008instanton} for the cases in which the fixed points are isolated.

    \subsection{Finite number of terms contributing to each order of \texorpdfstring{$q$}{q} for stable sheaves} \label{sec:finitenumber}
Without cancellation studied in Subsection \ref{sec:cancellationnonstab}, \eqref{eqn:answer1} and \eqref{eqn:answer2} clearly do not make any sense. After cancellation, we are left with the problem of finding a bound on the number of the components of the space of stable equivariant sheaves with given characteristic classes. In general, one can connect the sum of the Euler characteristics of those components (which are positive) to the Euler characteristic of the moduli space of (not only equivariant) stable sheaves, which is finite \cite{kool2011fixed}. So, we can at least expect that the number of these contributions is finite. In some cases, the exact numbers of these components are known \cite{kool2011fixed}. We do not know, however, a general bound. For this reason, in Subsection \ref{app:algorithm}, we introduce an artificial cut-off on the fluxes, that should be chosen experimentally. The finiteness of the non-equivariant limit is an independent check for missing contributions, because the contributions of individual stable components, in general, do not have a finite non-equivariant limit.

\section{Practical guide to symbolic computations in the \texorpdfstring{$N=3$}{N=3} case}\label{sec:guide}

\subsection{Overall algorithm}\label{app:algorithm}

For the rank-three calculation, we use \eqref{eqn:s1s2B1} in the explicit form
    \begin{eqnarray}
        \mathcal{Z}(X,\omega)=&&\frac{1}{2}\sum_{{\bm k} \in \mathscr K_{\rm ord}(c_1)}\sum_{\bm \sigma\in \frac{S_3^{\chi}}{G({\bm k})}}  \sign (\kappa_2+\kappa_3-2\kappa_1)\sign (\kappa_1+\kappa_3-2\kappa_2) \nonumber \\ && \cdot \underset{\alpha_{12}=0}{\res} \, \underset{{\alpha_{23}=0}}{\res}Z({\bm \alpha} +\bm P(\bm \sigma(\bm k)),\bm r(\bm \sigma(\bm k)),X).    \label{eqn:su3Zforcomp}
    \end{eqnarray}
The algorithm evaluates the JK-weighted flux sum. In the non-coprime sectors this includes semistable contributions with the boundary prescription discussed in Section~\ref{sec:math-comparison}; no additional multiplicative semistable weight is inserted. The empty stable locus in \eqref{eqn:empty-low-charge-sector} therefore does not require the full coefficient to vanish. The finiteness and boundary-justification issues described in Section~\ref{sec:finitenumber} remain. Necessary slope-semistability conditions serve as preliminary filters; any remaining unstable orbits cancel by Section~\ref{sec:cancellationnonstab}. The algorithm is:
    \begin{enumerate}

\item Fix $c_1$ and the desired truncation order in $q$, equivalently the relevant range of $c_2$ for the chosen classical weight.

\item Choose a flux cutoff $K$ and enumerate ordered tuples satisfying
        $$\sum_\ell k_{1 N}^{\divl{\ell}} \leq K.$$

\item Retain the tuples satisfying the chosen necessary slope-semistability inequalities, including equality cases when evaluating the full non-coprime sector. This reduces the computational cost; any unstable orbits that survive this filter have zero total weight. Direct checks on selected unstable orbits confirm the cancellation.

\item Determine the leading power of $q$ for each retained tuple and discard tuples whose contributions begin beyond the target order.

\item Check whether all retained tuples lie well inside the cutoff,
         $$\sum_\ell k_{1 N}^{\divl{\ell}} \ll K ,$$

If not, increase $K$ and repeat steps 2--4. Stability under increasing $K$ is a practical convergence test; without a proven flux bound it is not a completeness certificate.

{ No explicit effective flux bound is established here. Thus the reported truncations are checked by increasing $K$, rather than certified by a proven stopping criterion.}

Steps 1--5 determine the fluxes included in the truncated evaluation of \eqref{eqn:su3Zforcomp}.

\item Evaluate the JK weights and iterated residues for the selected fluxes and their Weyl permutations, then sum them according to \eqref{eqn:su3Zforcomp} wherever its reduction applies. At a semistability wall, use the boundary value of the full JK expression before applying any simplification that assumes regular parameters.

The residue evaluation is the most demanding computational step. The resulting $\mathbb{P}^2$ series are given in Section~\ref{sec:cp2-results}.

    \end{enumerate}
    \subsection{Computation of residues of the partition function}\label{ssec:residues-opt-global}
    To compute a residue of the full `framed' partition function $\hat{Z}$ we recall that the Nekrasov partition function $Z_{\mathbb{C}^2}$ in (\ref{eqn:Zhat}) is a product of the form 
    \begin{equation}
        Z_{\mathbb{C}^2}(a)=Z_{\rm cl+1l}(a)Z_{\rm inst}(a).
    \end{equation}
    For the instanton and one loop contributions we follow the notation adopted in \cite{Sysoeva:2022syp} (see (2.7), (2.10) for the instanton part and (3.9) for the one-loop part therein).
    The first factor is the product of the classical and one-loop contributions. Explicitly, on a single patch we use the following formulas.

    Writing $a=(a_1,\ldots,a_N)$ and $a_{uv}=a_u-a_v$, the classical factor on the traceless Cartan, $\sum_u a_u=0$, is \cite[Eq.~(3.7)]{Sysoeva:2022syp}
    \begin{equation}\label{eqn:nek-classical-explicit}
        Z_{\rm cl}(a;\epsilon_1,\epsilon_2,q)
        =q^{-\frac{1}{2\epsilon_1\epsilon_2}\sum_{u=1}^{N}a_u^2+\frac{N-1}{2N}c_1^2}.
    \end{equation}
    If the $U(N)$ trace part is retained, the convention of \eqref{eqn:action} instead gives
    \begin{equation}\label{eqn:nek-classical-trace}
        Z_{\rm cl}^{U(N)}(a;\epsilon_1,\epsilon_2,q)
        =q^{-\frac{1}{2\epsilon_1\epsilon_2}
        \left[\sum_u a_u^2-c\left(\sum_u a_u\right)^2\right]+\frac{N-1}{2N}c_1^2}.
    \end{equation}
    The instanton factor is the Young-diagram sum \cite[Eqs.~(2.7), (2.10)]{Sysoeva:2022syp}\cite{Flume:2002az,Bruzzo:2002xf}
    \begin{equation}\label{eqn:nek-instanton-explicit}
        Z_{\rm inst}(a;\epsilon_1,\epsilon_2,q)
        =\sum_{\vec Y=(Y_1,\ldots,Y_N)}
        q^{|\vec Y|}\prod_{u,v=1}^{N}
        \frac{1}{Z_{Y_u,Y_v}(a_u,a_v)},
        \qquad |\vec Y|=\sum_u|Y_u|,
    \end{equation}
    where, writing $\ell_{Y,i}$ and $\widetilde\ell_{Y,j}$ for the lengths of row $i$ and column $j$ of $Y$, respectively,
    \begin{equation}\label{eqn:nek-box-factor}
    \begin{aligned}
        Z_{Y_u,Y_v}(a_u,a_v)
        ={}&\prod_{(i,j)\in Y_u}
        \left[a_v-a_u+\epsilon_1(i-\widetilde\ell_{Y_v,j})
        -\epsilon_2(j-1-\ell_{Y_u,i})\right]\\
        &\times\prod_{(i,j)\in Y_v}
        \left[a_v-a_u-\epsilon_1(i-1-\widetilde\ell_{Y_u,j})
        +\epsilon_2(j-\ell_{Y_v,i})\right].
    \end{aligned}
    \end{equation}
    Finally, the pure vector-multiplet one-loop factor is given by zeta regularisation \cite[Eqs.~(3.9), (3.10), (3.13)]{Sysoeva:2022syp}:
    \begin{equation}\label{eqn:nek-oneloop-explicit}
        Z_{\rm 1l}(a;\epsilon_1,\epsilon_2)
        =\exp\left\{-\left.\frac{d}{ds}
        \left[\frac{\Lambda^s}{\Gamma(s)}
        \int_0^\infty dt\,t^{s-1}\chi_{\rm vec}(t;a)\right]
        \right|_{s=0}\right\},
    \end{equation}
    \begin{equation}\label{eqn:nek-vector-character}
        \chi_{\rm vec}(t;a)
        =\frac{\sum_{u<v}\left(e^{-t a_{uv}}+e^{t a_{uv}}\right)}
        {(1-e^{-t\epsilon_1})(1-e^{-t\epsilon_2})}.
    \end{equation}
    Here $\Lambda$ is the regularisation scale, and the integral and its derivative are understood by analytic continuation. We omit the $a$-independent central factor, as in the cited convention, and set $Z_{\rm cl+1l}=Z_{\rm cl}Z_{\rm 1l}$. The term with all diagrams empty in \eqref{eqn:nek-instanton-explicit} equals $1$.

    Thus the framed product factorises as
    \begin{equation}
        \hat{Z}(\alpha)=\hat{Z}(\alpha)_{\rm cl+1l}\hat{Z}_{\rm inst}(\alpha),
    \end{equation}
    where
    \begin{equation}\label{eqn:z-full-cl+1l}
        \hat{Z}_{\rm cl+1l}(\alpha)=\prod_{\ell=1}^{\chi}Z_{\rm cl+1l}(\hat{k}_{\bullet}^{\divl{\ell}}\epsilon^{\patl{\ell}}_1+\hat{k}_{\bullet}^{\divl{\ell+1}}\epsilon^{\patl{\ell}}_2+\alpha,\epsilon_1^{\patl{\ell}},\epsilon_2^{\patl{\ell}},q_{\divl{\ell}})
    \end{equation}
    was computed analytically \cite[Subsection 4.1]{Bonelli:2020xps}, while the second factor
        \begin{equation}\label{eqn:z-full-inst}
        \hat{Z}_{\rm inst}(\alpha)=\prod_{\ell=1}^{\chi}Z_{\rm inst}(\hat{k}_{\bullet}^{\divl{\ell}}\epsilon^{\patl{\ell}}_1+\hat{k}_{\bullet}^{\divl{\ell+1}}\epsilon^{\patl{\ell}}_2+\alpha,\epsilon_1^{\patl{\ell}},\epsilon_2^{\patl{\ell}},q_{\divl{\ell}})
    \end{equation}
    requires optimisation. 
    \par
    The first step is to optimise the expansion in the parameters $\alpha_{uv}$ and $q$. For one-loop and classical contributions, we have\footnote{See \cite[Subsection 4.1]{Bonelli:2020xps}.} 
    \begin{equation}
     \hat{Z}_{\rm cl+1l}(\alpha)\sim q^{\hat{c}_2}
     {\rm e}^{\Delta_{\Omega}}
     \prod_{u<v}\alpha_{uv}^{2-\hat{d}_{uv}},   
    \end{equation}
    where $\hat{c}_2(\hat{k})$ and $\Delta_{\Omega}$ are given by (\ref{eqn:c2-framed-locfree}) and (\ref{eqn:Delta-Omega}) respectively, and
    \begin{equation}
        \hat{d}_{uv}=\sum_{\ell}\hat{d}_{uv}^{\patl{\ell}},\quad \hat{d}_{uv}^{\patl{\ell}}=\begin{cases}
            1,\ {\rm{if}}\ \hat{k}_{uv}^{\divl{\ell}}\hat{k}_{uv}^{\divl{\ell+1}}<0\\
            0\ \rm{otherwise}.
        \end{cases}
    \end{equation}
    For $\hat{Z}_{\rm inst}^{\patl{\ell}}=Z_{\rm inst}(\hat{k}_{\bullet}^{\divl{\ell}}\epsilon^{\patl{\ell}}_1+\hat{k}_{\bullet}^{\divl{\ell+1}}\epsilon^{\patl{\ell}}_2+\alpha,\epsilon_1^{\patl{\ell}},\epsilon_2^{\patl{\ell}},q_{\divl{\ell}})$ from  \cite{Sysoeva:2022syp} we know that 
    \begin{equation}
        \hat{Z}_{\rm inst}^{\patl{\ell}}=\sum_{k=0}^{\infty}q^n\hat{Z}_{{\rm inst},n}^{\patl{\ell}},\ \hat{Z}_{{\rm inst},n}^{\patl{\ell}}\sim \prod_{u<v}\alpha_{uv}^{-\dot{d}_{uv,n}^{\patl{\ell}}},
    \end{equation}
    \begin{equation}
        \dot{d}_{uv,n}=\begin{cases}
              1\ {\rm{if}}\ n\geq \hat{k}_{uv}^{\divl{\ell}}\hat{k}_{uv}^{\divl{\ell+1}}>0\\
            0\ \rm{otherwise}.
        \end{cases}
    \end{equation}
    So, the framed partition function $\hat{{Z}}$ behaves as $\prod_{u<v}\alpha_{uv}^{2-d_{uv}}$, where
    \begin{equation}
        d_{uv}=\sum_{\ell}(\hat{d}_{uv}^{\patl{\ell}}+\dot{d}_{uv}^{\patl{\ell}}(n^{\patl{\ell}})),
    \end{equation}
    where $n^{\patl{\ell}}$ is the order of $q$\footnote{{ This is the instanton order of the auxiliary framed factor on the $\ell$th patch. It need not equal the number of point-like instantons in the original unframed configuration; only the full glued contribution has the prescribed total topological charge.}} in which we take $\hat{Z}_{\rm inst}^{\patl{\ell}}$.
    \par
    Let us specialise to the case $N=3$, and for definiteness assume that we want to compute the iterative residue $\res_{\alpha_{12}=0}\res_{\alpha_{23}=0}$. This residue is non-trivial if
    \begin{equation}\label{eqn:d-bound}
        d_{23}>2,\ d_{12}+d_{13}>2.
    \end{equation}
    At the same time
    \begin{equation}\label{eqn:n-bound}
        n=\hat{c}_2(\hat{k})+\sum_{\ell}n^{\patl{\ell}}
    \end{equation}
    is the total order of $q$ in which we want to make the computation. The two restrictions (\ref{eqn:d-bound}-\ref{eqn:n-bound}) give a list of $n^{\patl{\ell}}$ to consider. Summing over all such allowed combinations by hand is computationally much easier than expanding each $Z_{\rm inst}^{\patl{\ell}}$ to an estimated maximal order in $q$ and then computing the product in a computer algebra system.
    \par 
    Computation of the instantonic partition function at higher orders\footnote{We recall that $\hat{c}_2$ is often negative (see e.g. \cite{Bonelli:2020xps}), so even to compute $\mathcal{Z}$ to smaller orders of $q$, we sometimes need to find higher orders of $Z_{\rm inst}^{\patl{\ell}}$.} of $q$ is itself a non-trivial problem. We do not need the full algebraic expression of  $Z_{\rm inst}^{\patl{\ell}}$ at an arbitrary point, but only an expansion in the small parameters $\alpha_{uv}$. It is still a computationally difficult task, so we intend to do it as economically as possible. In general, we can write an expansion in terms of the independent variables $\alpha_{12}$, $\alpha_{23}$
    \begin{equation}
        Z_{\rm 1l+cl}=\frac{1}{\prod_{u<v}\alpha_{uv}^{\hat{d}_{uv}-2}}\sum_{s=0}^{\infty}\sum_{t=0}^{\infty}Z_{{\rm 1l+cl}}^{s,t}\alpha_{23}^s\alpha_{12}^t,
    \end{equation}
      \begin{equation}
        Z_{{\rm inst},n}^{\patl{\ell}}=\frac{1}{\prod_{u<v}\alpha_{uv}^{\dot{d}_{uv}(n)-2}}\sum_{s^{\patl{\ell}}=0}^{\infty}\sum_{t^{\patl{\ell}}=0}^{\infty}  Z_{{\rm inst},n}^{\patl{\ell},s^{\patl{\ell}},t^{\patl{\ell}}}\alpha_{23}^{s^{\patl{\ell}}}\alpha_{12}^{t^{\patl{\ell}}},
    \end{equation}
    and the residue comes only from the terms such that
    \begin{equation}
        d_{23}-s-\sum_{\ell}s^{\patl{\ell}}-2=1,\ d_{12}+d_{13}-t-\sum_{\ell}t^{\patl{\ell}}-2=1.
    \end{equation}
    This gives a list of the values of $s$, $t$, $s^{\patl{\ell}}$ and $t^{\patl{\ell}}$ to consider.
    \subsection{Optimisation of the recurrence relation application}

    To reduce the computational cost of evaluating the instanton partition function, one may attempt to use a generalisation of the Zamolodchikov recurrence relation \cite{Sysoeva:2022syp}. However, although this approach is less computationally demanding than the combinatorial one, it still requires substantial computational resources. For this reason, throughout the computational part of this work, we do not apply either the recurrence relation or the residue formula directly to the instanton partition function. Instead, we use them only to determine the coefficients recursively in its expansion. Let us elaborate.
    \par Since this subsection is related to the computations on a single patch, we will drop the $\ell$ index and keep only the $u$ index.
    \par It follows from the asymptotic behaviour of the instanton partition function and the known structure of its poles (see again \cite{Sysoeva:2022syp}) that\footnote{The superscript $I$ refers to the instanton part of the partition function.}

    \begin{equation} \label{eqn:ansatzZinst}
        Z_{\rm inst}(a) = 1 + \sum_{(\bm{m},\bm{n}) \in S} \frac{A^I(\bm{m},\bm{n})+\sum_u B_u^I(\bm{m},\bm{n}) \alpha_u}{(a_{12}-\epsilon_{m_{12},n_{12}})(a_{23}-\epsilon_{m_{23},n_{23}})(a_{13}-\epsilon_{m_{13},n_{13}})}.
    \end{equation}
    Here 
    \begin{equation} \nonumber
        S=\{(\bm{m},\bm{n})\in L^2| (m_i-m_j)(n_i-n_j)>0,\ \forall 1\leq i < j \leq 3\},\ L=\{\bm{m}\in \mathbb{Z}^3| m_1+m_2+m_3=0\},
    \end{equation}
    \begin{equation}
        \epsilon_{m,n}=m\epsilon_1+n\epsilon_2,
    \end{equation}
    and the coefficients $A^I$, $B^I_u$ are independent of $\alpha_u$, but are functions of $(\bm{m},\bm{n})$, $\epsilon_{1,2}$ and $q$. The superscript $I$ specifies that these coefficients are related to the instantonic contributions. We shall compute these coefficients recursively. Note that
    \begin{equation} \label{eqn:sumBI}
        \sum_u B_u^I = 0
    \end{equation}
    due to the fact that the partition function depends only on the difference variables $\alpha_{uv}$.
    \par Instead of the recurrence relation itself, we use the partial Weyl symmetry for the full partition function\footnote{There is nothing abstruse about this duality.}
    \begin{equation} \label{PartialWeyl}
        \lim_{a_{uv} \rightarrow \epsilon_{m,n}}\frac{{Z}_{\mathbb{C}^2}({\bf a})}{{Z}_{\mathbb{C}^2}({\bf \hat{a}}^{(uv)})}=-{\rm Sign}(\epsilon_1), \quad m,n \in \mathbb{Z}\setminus \{0\}.
    \end{equation}
    The points $\bf a$ and $\bf \hat{a}$ are connected by a partial Weyl permutation
    \begin{eqnarray} \label{permutation}
     \begin{aligned}[c]
        a_1 = \alpha_1+m_1 \epsilon_1 + n_1 \epsilon_2   \\
        \ldots \qquad \\
        a_u = \alpha_u+m_u \epsilon_1 + n_u \epsilon_2  \\
        \ldots \qquad\\
        a_v = \alpha_v+m_v \epsilon_1 + n_v \epsilon_2  \\
        \ldots \qquad \\
        a_N = \alpha_N+m_N \epsilon_1 + n_N \epsilon_2
        \end{aligned}
            \quad  &\rightarrow& \quad
        \begin{aligned}[c]
         \hat{a}_1^{(uv)} = \alpha_1+m_1 \epsilon_1 + n_1 \epsilon_2   \\
          \ldots \qquad \\
           \hat{a}_u^{(uv)}= \alpha_u+m_u \epsilon_1 + n_v \epsilon_2  \\
            \ldots \qquad\\
          \hat{a}_v^{(uv)} = \alpha_v+m_v \epsilon_1 + n_u \epsilon_2  \\
          \ldots \qquad \\
           \hat{a}_N^{(uv)} = \alpha_N+m_N \epsilon_1 + n_N \epsilon_2
        \end{aligned} 
    \end{eqnarray}
    $m_u-m_v=m$, $n_u-n_v=n$.
    \par Here the limit is taken only with respect to the variable corresponding to the permuted coefficients, while for the rest of the variables the relation is valid to all orders \cite{Sysoeva:2022syp}.
    \par 
    Since $Z_{\rm inst}$ is an analytic function of $\epsilon_{1,2}$, without loss of generality, we can assume that $\epsilon_1,\epsilon_2<0$. Then the full partition function is a regular function of ${\bm a}\in \mathbb{C}^{N-1}$, and (\ref{PartialWeyl}) gives 
    \begin{equation}  \label{eqn:leadzfull}
       {Z}_{\mathbb{C}^2}({\bf a})=Z_{\mathbb{C}^2}({\bf \hat{a}}^{(uv)})+\mathcal{O}(\alpha_{uv}).
    \end{equation}

    \par For $\bm{m},\bm{n}\in L$ such that $m_1>m_2>m_3$ and $n_1>n_2>n_3$, and a pair of permutations $\sigma,\sigma'\in S^3$, we define
    \begin{equation}
        a_u
        \begin{pmatrix}
            \sigma_1& \sigma'_1 \\
            \sigma_2 &  \sigma'_2 \\
            \sigma_3 & \sigma'_3
        \end{pmatrix}=
            \epsilon_{m_{\sigma_u},n_{\sigma_u}}+\alpha_{u}.
    \end{equation}
    For the rest of this subsection, we will omit $a$, and write only the permutations.
    \par To find the coefficients $A^I$, $B^I_u$, we need to study the behaviour at the points of the form above at $\sigma=\sigma'$. Due to the Weyl symmetry, it is enough to consider the case
    \begin{equation}\label{eqn:very-sing-point}
        \begin{pmatrix}
            1& 1 \\
            2 &  2 \\
            3 & 3
        \end{pmatrix}.
    \end{equation}
    Until the end of this subsection, we assume that $\bm{m}$, $\bm{n}$ are fixed, and consider the corresponding point (\ref{eqn:very-sing-point}). 
    The instanton partition function at this point is singular in all three variables $\alpha_{12}$, $\alpha_{13}$, $\alpha_{23}$ and is dominated by one of the terms in the sum (\ref{eqn:ansatzZinst}). We are to find the coefficients appearing in this dominant term.
    \par Note that with only one partial Weyl permutation $n_1 \leftrightarrow n_3$ we arrive at a regular point where the instanton partition function has no singularities.
    \par Due to (\ref{eqn:leadzfull}) we have 
        \begin{eqnarray}\label{eqn:z-is-just-z}
    \left( \left(A^I\begin{pmatrix}
            1& 1 \\
            2 &  2 \\
            3 & 3
        \end{pmatrix} +\sum_u B^I_u \begin{pmatrix}
            1& 1 \\
            2 &  2 \\
            3 & 3
        \end{pmatrix}\right)\frac{ Z_{\rm 1l} \begin{pmatrix}
            1& 1 \\
            2 &  2 \\
            3 & 3
        \end{pmatrix} }{\alpha_{12}\alpha_{23}\alpha_{13}}Z_{\rm cl} \begin{pmatrix}
            1& 1 \\
            2 &  2 \\
            3 & 3
        \end{pmatrix}\right)_{\alpha_1=\alpha_3}= \nonumber \\ \left(Z_{\rm inst}\begin{pmatrix}
            1& 3\\
            2 &  2 \\
            3 & 1
        \end{pmatrix} Z_{\rm 1l} \begin{pmatrix}
            1& 3 \\
            2 &  2 \\
            3 & 1
        \end{pmatrix} Z_{\rm cl} \begin{pmatrix}
            1& 3 \\
            2 &  2 \\
            3 & 1
        \end{pmatrix}\right)_{\alpha_1=\alpha_3},
    \end{eqnarray}
    to all orders of $\alpha_{23}=-\alpha_{12}$.
    \par Note that
    \begin{equation}
        \frac{ Z_{\rm 1l} \begin{pmatrix}
            1& 1 \\
            2 &  2 \\
            3 & 3
        \end{pmatrix} }{\alpha_{12}\alpha_{23}\alpha_{13}}
    \end{equation}
    is a regular function of $\bm \alpha$.
   \par Comparing the left- and right-hand sides at $\alpha_1=\alpha_2=\alpha_3=0$, we get
    \begin{eqnarray}
        A^I &=& \left(\alpha_{12}\alpha_{13}\alpha_{23}\frac{Z_{\rm 1l} \begin{pmatrix}
            1& 3 \\
            2 &  2 \\
            3 & 1
        \end{pmatrix} Z_{\rm cl} \begin{pmatrix}
            1& 3 \\
            2 &  2 \\
            3 & 1
        \end{pmatrix} }{Z_{\rm 1l} \begin{pmatrix}
            1& 1 \\
            2 &  2 \\
            3 & 3
        \end{pmatrix} Z_{\rm cl} \begin{pmatrix}
            1& 1 \\
            2 &  2 \\
            3 & 3
        \end{pmatrix} } Z_{\rm inst}\begin{pmatrix}
            1& 3\\
            2 &  2 \\
            3 & 1
        \end{pmatrix}   \right) \Bigg|_{\alpha_u=0} \label{eqn:Arecurrent}  \\ &\triangleq&
        \left( G Z_{\rm inst}\begin{pmatrix}
            1& 3\\
            2 &  2 \\
            3 & 1
        \end{pmatrix}  \right)\Bigg|_{\alpha_u=0} . \nonumber
    \end{eqnarray}
    The ratio of the one-loop factors provides a coefficient in the form of a finite product of rational functions of the equivariant parameters and cancels the $\bm \alpha$ factor, and the ratio of the classical partition functions simply gives the factor $q^{m_{13}n_{13}}$ \cite{Sysoeva:2022syp}.  The latter allows us to use (\ref{eqn:Arecurrent}) recursively.
    \par Taking the first derivative with respect to $\alpha_2$ of (\ref{eqn:z-is-just-z}) (while keeping $\alpha_{13}=0$ and $\alpha_1+\alpha_2+\alpha_3=0$), we get
    \begin{eqnarray}
        && A^I \frac{\partial}{\partial \alpha_2} \left( \frac{Z_{\rm 1l} \begin{pmatrix}
            1& 1 \\
            2 &  2 \\
            3 & 3
        \end{pmatrix}Z_{\rm cl} \begin{pmatrix}
            1& 1 \\
            2 &  2 \\
            3 & 3
        \end{pmatrix}}{\alpha_{12}\alpha_{23}\alpha_{13}}\right)\Bigg|_{\alpha_u=0} + B_2^I \left( \frac{Z_{\rm 1l} \begin{pmatrix}
            1& 1 \\
            2 &  2 \\
            3 & 3
        \end{pmatrix}Z_{\rm cl} \begin{pmatrix}
            1& 1 \\
            2 &  2 \\
            3 & 3
        \end{pmatrix}}{\alpha_{12}\alpha_{23}\alpha_{13}}\right)\Bigg|_{\alpha_u=0}  = \nonumber \\
        && Z_{\rm inst} \begin{pmatrix}
            1& 3 \\
            2 &  2 \\
            3 & 1
        \end{pmatrix} \frac{\partial}{\partial \alpha_2} \left( Z_{\rm 1l} \begin{pmatrix}
            1& 3\\
            2 &  2 \\
            3 & 1
        \end{pmatrix} Z_{\rm cl} \begin{pmatrix}
            1& 3\\
            2 &  2 \\
            3 & 1
        \end{pmatrix}  \right)\Bigg|_{\alpha_u=0} + Z_{\rm 1l} \begin{pmatrix}
            1& 3\\
            2 &  2 \\
            3 & 1
        \end{pmatrix} Z_{\rm cl} \begin{pmatrix}
            1& 3\\
            2 &  2 \\
            3 & 1
        \end{pmatrix}  \frac{\partial}{\partial \alpha_2} Z_{\rm inst} \begin{pmatrix}
            1& 3 \\
            2 &  2 \\
            3 & 1
        \end{pmatrix} \Bigg|_{\alpha_u=0}  \nonumber
    \end{eqnarray}
    and therefore
    \begin{eqnarray}
        B_2^I&=& -A^I \frac{\partial}{\partial \alpha_2} \ln \left( \frac{Z_{\rm 1l} \begin{pmatrix}
            1& 1 \\
            2 &  2 \\
            3 & 3
        \end{pmatrix}Z_{\rm cl} \begin{pmatrix}
            1& 1 \\
            2 &  2 \\
            3 & 3
        \end{pmatrix}}{\alpha_{12}\alpha_{23}\alpha_{13}}\right)\Bigg|_{\alpha_2=0}+A^I  \ln \left( Z_{\rm 1l} \begin{pmatrix}
            1& 3 \\
            2 &  2 \\
            3 & 1
        \end{pmatrix}Z_{\rm cl} \begin{pmatrix}
            1& 3 \\
            2 &  2 \\
            3 & 1
        \end{pmatrix}\right)\Bigg|_{\alpha_2=0} \nonumber \\
        &+& G  \frac{\partial}{\partial \alpha_2}Z_{\rm inst} \begin{pmatrix}
            1& 3 \\
            2 &  2 \\
            3 & 1
        \end{pmatrix} \Bigg|_{\alpha_2=0}=A^I \frac{\partial}{\partial \alpha_2} \ln G  \Bigg|_{\alpha_2=0}+ G  \frac{\partial}{\partial \alpha_2}Z_{\rm inst} \begin{pmatrix}
            1& 3 \\
            2 &  2 \\
            3 & 1
        \end{pmatrix} \Bigg|_{\alpha_2=0} . \label{eqn:this-is-B2}
    \end{eqnarray}
    Both terms in the last equation contain the $q^{m_{13}n_{13}}$ factor, so again we can compute $B_2^I$ recursively.
    \par Finally, to be able to find all the necessary residues of $Z_{\rm inst}$, we need one more of the $B^I$-coefficients. Unfortunately, the same relation (\ref{eqn:z-is-just-z}) is of no help in this task, since it is valid only with $\alpha_{13}=0$ and cannot be expanded in a series in terms of $\alpha_{1,3}$.
    \par One can note that the partial Weyl permutations
    \begin{equation} \label{eqn:toosingularparialWeyl}
        \begin{pmatrix}
            1& 1 \\
            2 &  2 \\
            3 & 3
        \end{pmatrix} \rightarrow \begin{pmatrix}
            1& 1 \\
            2 &  3 \\
            3 & 2
        \end{pmatrix} , \qquad \begin{pmatrix}
            1& 1 \\
            2 &  2 \\
            3 & 3
        \end{pmatrix} \rightarrow \begin{pmatrix}
            1& 2 \\
            2 &  1 \\
            3 & 3
        \end{pmatrix}
    \end{equation}
    lead to a relation for either $B_3^I$ or $B_1^I$ in the same way as we got (\ref{eqn:this-is-B2}). While this is true, the resulting expression is not that useful. The reason is that (\ref{eqn:toosingularparialWeyl}) connects a maximally singular point
    \begin{equation} \label{eqn:mostsing}
         \begin{pmatrix}
            1& 1 \\
            2 &  2 \\
            3 & 3
        \end{pmatrix}
    \end{equation}
    to points with a double singularity
    \begin{equation}  \label{eqn:highsing}
         \begin{pmatrix}
            1& 1 \\
            2 &  3 \\
            3 & 2
        \end{pmatrix}, \qquad  \begin{pmatrix}
            1& 2 \\
            2 &  1 \\
            3 & 3
        \end{pmatrix},
    \end{equation}
    unlike the partial Weyl permutation in the previous case, which brought us to a regular point
    \begin{equation} \label{eqn:regular}
         \begin{pmatrix}
            1& 3 \\
            2 &  2 \\
            3 & 1
        \end{pmatrix}.
    \end{equation}
    The high order of the singularity at the points (\ref{eqn:highsing}) will lead to a low power of $q$ (such as $q^{m_{23}n_{23}}$ and $q^{m_{12}n_{12}}$) in the resulting relations and will not significantly benefit us in terms of computational resources. In fact, for certain degenerate points it will bring no power of $q$ at all and the recursive approach will not be applicable.
    \par Unfortunately, there is no way to connect a maximally singular point (\ref{eqn:mostsing}) with a regular point (\ref{eqn:regular}) with a partial Weyl permutation in one jump without touching the coefficients of $a_1$ and $a_3$. However, we can connect it with points with low singularity
    \begin{equation} \label{eqn:lowsing}
        \begin{pmatrix}
            1& 3 \\
            2 &  1 \\
            3 & 2
        \end{pmatrix}, \qquad \begin{pmatrix}
            1& 2 \\
            2 &  3 \\
            3 & 1
        \end{pmatrix}.
    \end{equation}
    Note that the full partition function is regular by assumption and in a neighbourhood of any point we can write it as
    \begin{equation}
        Z_{\mathbb{C}^2}=A({\bm m},{\bm n})+\sum_u B_u ({\bm m},{\bm n}) \alpha_u + \mathcal{O}({\bm \alpha}^2). 
    \end{equation}
    Since $Z_{\mathbb{C}^2}$ is a function only of difference variables, we again have
    \begin{equation}
        \sum_u B_u = 0 .
    \end{equation}
    Now we look at the relation
    \begin{equation}
        B_1 \begin{pmatrix}
            1& 1 \\
            2 &  3 \\
            3 & 2
        \end{pmatrix} +
        B_2 \begin{pmatrix}
            1& 1 \\
            2 &  3 \\
            3 & 2
        \end{pmatrix} +
        B_3 \begin{pmatrix}
            1& 1 \\
            2 &  3 \\
            3 & 2
        \end{pmatrix} =0.
    \end{equation}
    By partial Weyl symmetry, which implies that $B_u$ depends on the $u$-th line only, we get
    
    \begin{equation}\label{eqn:B123-permuted}
        B_1 \begin{pmatrix}
            1& 1 \\
            2 &  2 \\
            3 & 3
        \end{pmatrix} + B_2 \begin{pmatrix}
            1& 2 \\
            2 &  3 \\
            3 & 1
        \end{pmatrix}+B_3 \begin{pmatrix}
            1& 3 \\
            2 &  1 \\
            3 & 2
            \end{pmatrix} =0.
    \end{equation}
    The coefficient 
    \begin{equation}
         B_1 \begin{pmatrix}
            1& 1 \\
            2 &  2 \\
            3 & 3
        \end{pmatrix}
    \end{equation}
    of the full partition function contains
    \begin{equation}
        B_1^I \begin{pmatrix}
            1& 1 \\
            2 &  2 \\
            3 & 3
        \end{pmatrix}
    \end{equation}
    which we are after, while coefficients
    \begin{equation}\label{eqn:b-one-sing}
        B_2 \begin{pmatrix}
            1& 2 \\
            2 &  3 \\
            3 & 1
        \end{pmatrix}, \qquad B_3 \begin{pmatrix}
            1& 3 \\
            2 &  1 \\
            3 & 2
            \end{pmatrix}
    \end{equation}
    are taken at the points with low singularity (\ref{eqn:lowsing}). To find the former we write
    \begin{equation}
        Z_{\rm inst}\begin{pmatrix}
            1& 2 \\
            2 &  3 \\
            3 & 1
        \end{pmatrix}= \frac{C^{I}+\sum_{u}D^{I}_u\alpha_u+\mathcal{O}(\alpha^2)}{\alpha_{12}},
    \end{equation}
    where the coefficients $C^{I}$, $D^{I}_u$, depending on the values of $m,n$ we are looking at, $\epsilon_{1,2}$ and $q$, can be found from (\ref{eqn:ansatzZinst}) via the coefficients $A^I$ and $B^{I}_u$ at the whole lattice. On the other hand,
    \begin{equation}
        \frac{ Z_{\rm 1l}\begin{pmatrix}
            1& 2 \\
            2 &  3 \\
            3 & 1
        \end{pmatrix}}
        {\alpha_{12}}
    \end{equation}
    is regular at $\alpha=0$. Acting as before, we can compute the first coefficient in (\ref{eqn:b-one-sing}) via the coefficients $C^{I}$, $D^{I}_u$, the value of
    \begin{equation}
         \frac{ Z_{\rm 1l}\begin{pmatrix}
            1& 2 \\
            2 &  3 \\
            3 & 1
        \end{pmatrix}Z_{\rm cl}\begin{pmatrix}
            1& 2 \\
            2 &  3 \\
            3 & 1
        \end{pmatrix}}{\alpha_{12}}
    \end{equation}
    and its derivative. Computation of the second coefficient in (\ref{eqn:b-one-sing}) proceeds along the same lines. 
    Putting this into (\ref{eqn:B123-permuted}), we get
    \begin{equation}
        B_1^I \begin{pmatrix}
            1& 1 \\
            2 &  2 \\
            3 & 3
        \end{pmatrix}
    \end{equation}
    as a sum of terms with an explicit factor of $q$ raised to a sufficiently high power to gain sufficient computational benefits (such as $q^{m_{13}n_{13}}$, $q^{m_{12}n_{12}+m_{23}n_{13}}$ and $q^{m_{12}n_{13}+m_{23}n_{23}}$). As before, the infinite products in the one-loop partition function cancel leaving only finite products computed in \cite{Sysoeva:2022syp}.
    \par Finally, $B_3^I$ can be found from (\ref{eqn:sumBI}).
    \par
    In practice, many of the coefficients $A^I$, $B^I_u$, $C^I$, $D^I_u$, as well as values of $Z_{\rm inst}$ and its derivatives at the lattice points, appear in the computation many times. This happens due to the very nature of the recurrence scheme, and due to the presence of a large sum over the orbit of the partial Weyl group. For this reason, we created a database of the relevant coefficients. When a coefficient appears in the computation, the program first checks if it, or its full Weyl permutation, is already present in the database up to the desired order of $q$. If not, then the coefficient is computed recursively, and the result is stored in the database.
    \section{\texorpdfstring{Results for $\mathbb{P}^2$}{CP2}}\label{sec:cp2-results}
    We apply the rank-three algorithm described in Section~\ref{app:algorithm}. The local charts and weights in Table~\ref{cp2obs} follow the conventions of Appendix~\ref{app:toric}. $a_u^{\patl{\ell}}$ is the argument of the corresponding $Z_{\mathbb{C}^2}$ factor. We choose
    \begin{equation}
        \Omega=\sum_{\ell}x^{\ell}[D_{\divl{\ell}}]+\sum_{\ell,\ell'}x^{\ell\ell'}[D_{\divl{\ell}}]\cdot [D_{\divl{\ell'}}]+T[X],
    \end{equation}
    where $T$ is a polynomial of $\epsilon_{1,2}$. 
    \begin{table}[!ht]
        \footnotesize
        \begin{eqnarray}
            \left.
            \begin{array}{|c|c|c|c|c|}
                \hline
                \ell &    (z_1^{\patl{\ell}},z_2^{\patl{\ell}}) &   (\epsilon^{\patl{\ell}}_1,\epsilon^{\patl{\ell}}_2)  &     a^{ \patl{\ell} }_u   &   \Omega_{\patl{\ell}} \\
                \hline
                1 &    \left( {\frac{y_1}{y_3}},{\frac{y_2}{y_3}} \right) &   (\epsilon_1,\epsilon_2) & \alpha_u +\hat{k}^{\divl{1}}_u \epsilon_1 + \hat{k}^{\divl{2}}_u \epsilon_2  & x^1 \epsilon_1+ x^2 \epsilon_2 +x^{12}\, \epsilon_1\, \epsilon_2 +T  \\
                2&   \left( {\frac{y_2}{y_1}} , {\frac{y_3}{y_1}} \right)  &    (\epsilon_2-\epsilon_1,-\epsilon_1 )  & \alpha_u+\hat{k}^{\divl{2}}_u (\epsilon_2-\epsilon_1) - \hat{k}^{\divl{3}} \epsilon_1  & x^2 (\epsilon_2-\epsilon_1)- x^3 \epsilon_1+x^{23}\, (\epsilon_1^2-\epsilon_1\, \epsilon_2)+T   \\
                3 &    \left( {\frac{y_3}{y_2}} , {\frac{y_1}{y_2}} \right)   & (-\epsilon_2, \epsilon_1-\epsilon_2)    & \alpha_u -\hat{k}^{\divl{3}} \epsilon_2+\hat{k}^{\divl{1}} (\epsilon_1-\epsilon_2) &  x^1(\epsilon_1-\epsilon_2)-x^3 \epsilon_2+x^{13}\, (\epsilon_2^2-\epsilon_1\, \epsilon_2) +T \\
                \hline
            \end{array}
            \right.   \nonumber
        \end{eqnarray}
    \caption{ Observables on $\mathbb{P}^2$.  }
    \label{cp2obs}
    \end{table}

    \begin{equation}
        x^3=z \quad, \quad  x^{13}=x^{23}=-x^{12}=x    \quad, \quad T=x \epsilon_1 \epsilon_2  \quad, \quad x^1=x^2=0
    \end{equation}

For a fixed determinant on $\mathbb{P}^2$, the virtual complex dimension is
\begin{equation}\label{eqn:virtual-dimension}
 d=2Nc_2-(N-1)c_1^2-(N^2-1),\qquad d\big|_{N=3}=6c_2-2c_1^2-8.
\end{equation}
Assigning degrees $\deg x=2$, $\deg z=1$ and $\deg\epsilon_i=-1$, every displayed monomial at fixed $c_2$ has degree $d$. This homogeneity provides a useful consistency check on both the ordinary and equivariant terms.

The full equivariant expressions are lengthy even at order $q^2$. We therefore expand in $\epsilon_1$ and $\epsilon_2$ and display the resulting shorter series, with the relative Weyl-chamber normalisation established in Section~\ref{sec:weyl}. These are the outputs of the residue calculation. Their comparison with the mathematically normalised intersection numbers, including an unresolved overall factor and a stability issue in the $c_1=0$ sector, is given below; they are not all certified stable-sheaf invariants.
    \begin{itemize}
        \item $c_1=0$\\
        Points contributing to $q^2$ (up to column permutations)
        \begingroup\footnotesize
\begin{eqnarray*}
            (1,2,3|1,1,1), \,(1,2,3|0,1,2), \,(2,2,2|1,1,1), \,(2,3,1|1,2,0), \,(1,3,3|1,2,2), \,(1,3,3|0,1,1)
        \end{eqnarray*}
\endgroup
        Points contributing to $q^3$ (up to column permutations)
        \begingroup\footnotesize
\begin{eqnarray*}
            &&(2,2,3|2,1,2), \, (3,2,2|3,1,1), \, (2,2,3|1,1,0), \, (2,2,3|1,0,1), \, (1,3,4|1,2,1), \, (1,3,4|1,1,2), \\
            &&(1,3,4|0,2,2), \, (1,4,3|0,3,1), \, (2,2,4|1,1,2), \, (3,2,3|2,1,1), \, (1,4,4|1,3,2), \, (2,3,4|1,2,3), \\
            && (1,4,4|0,2,1), \, (2,3,4|1,1,1)
        \end{eqnarray*}
\endgroup

        \begingroup\footnotesize
\begin{eqnarray*}
            &&Z=\frac{q^2}{6}(28 x^2-124x z^2+3z^4)+\frac{q^2z}{9}(220x^2+112 x z^2-3z^4)(\epsilon_1+\epsilon_2) \\ &&+\frac{q^2}{324}\Big(16x^3(146\epsilon_1^2+349\epsilon_1\epsilon_2  +146\epsilon_2^2) \\ && +9z^6(5\epsilon_1^2+7\epsilon_1\epsilon_2+5\epsilon_2^2)+36x^2z^2(19\epsilon_1^2-575\epsilon_1\epsilon_2+19\epsilon_2^2)-36xz^4(56 \epsilon_1^2+41\epsilon_1\epsilon_2+56\epsilon_2^2) \Big) \\
            &&+\frac{q^3}{8164800}(5481280x^5-32256000x^4z^2-3301200x^3z^4+385560x^2z^6-4050xz^8-27z^{10}) \\
            &&+\frac{q^3 z (\epsilon_1+\epsilon_2)}{8164800} (37526720x^5+41059200x^4z^2+1758960x^3z^4-363960x^2z^6+4230xz^8+27z^{10})\\
            &&-\frac{q^3}{3233260800}\Big(64152x z^{10} (15 \epsilon_1^2+26\epsilon_1\epsilon_2+15\epsilon_2^2)+81z^{12}(71\epsilon_1^2+127\epsilon_1\epsilon_2+71\epsilon_2^2) \\ &&+1330560x^3z^6(200\epsilon_1^2+173\epsilon_1\epsilon_2+200\epsilon_2^2)+3326400x^4z^4(3608\epsilon_1^2+4771\epsilon_1\epsilon_2+3608\epsilon_2^2)  \\ &&+443520x^5z^2(4348\epsilon_1^2+155891\epsilon_1\epsilon_2+4348\epsilon_2^2)-17820x^2z^8(4553\epsilon_1^2+6733\epsilon_1\epsilon_2+4553\epsilon_2^2) \\ &&+24640x^6(219245\epsilon_1^2+383863\epsilon_1\epsilon_2+219245\epsilon_2^2) \Big) + \mathcal{O}(q^4,\epsilon^3)
        \end{eqnarray*}
\endgroup

        \item $c_1=2$ \\
        Points contributing to $q^3$ (up to column permutations)
        \begin{equation*}
            (1,2,2|1,1,1)
        \end{equation*}
        \begingroup\footnotesize
\begin{eqnarray*}
            &&Z=-\frac{2}{3}q^3(30x+z^2)+\frac{2}{27}q^3z(162x+5z^2)(\epsilon_1+\epsilon_2) \\
            &&+\frac{q^3}{162}\Big(972x^2(\epsilon_1^2-3\epsilon_1\epsilon_2+\epsilon_2^2)-72xz^2(8\epsilon_1^2+17\epsilon_1\epsilon_2+8\epsilon_2^2)-z^4(17\epsilon_1^2+33\epsilon_1\epsilon_2+17\epsilon_2^2)\Big)  \\&&+\mathcal{O}(q^4,\epsilon^3)
        \end{eqnarray*}
\endgroup

        \item $c_1=1$ \\
        Points contributing to $q^2$ (up to column permutations)
        \begin{equation*}
            (1,2,2|0,1,1)
        \end{equation*}
        \begingroup\footnotesize
\begin{eqnarray*}
            &&Z=-\frac{2}{3}q^2(30x+z^2)+\frac{2}{27}q^2z(162x+5z^2)(\epsilon_1+\epsilon_2) \\
            &&+\frac{q^2}{162}\Big(972x^2(\epsilon_1^2-3\epsilon_1\epsilon_2+\epsilon_2^2)-72xz^2(8\epsilon_1^2+17\epsilon_1\epsilon_2+8\epsilon_2^2)-z^4(17\epsilon_1^2+33\epsilon_1\epsilon_2+17\epsilon_2^2)\Big)\\
            && +\mathcal{O}(q^3,\epsilon^3)
        \end{eqnarray*}
\endgroup

The coefficients agree with those in the $c_1=2$ sector, with a shift in the power of $q$ induced by the chosen classical weight. We retain this convention throughout.
    \end{itemize}

\subsection{Comparison with the literature and semistable contributions}\label{sec:math-comparison}

A direct mathematical check is available for $\mathcal N=M_{\mathbb P^2}(3,H,2)$. Let $p=H^2$ be the point class and $\mathscr E$ a universal sheaf. In the determinant-normalised convention of \cite[Definition~1.3 and Appendix~A, pp.~26--27]{vanBree2023}, set
\begin{equation}\label{eqn:math-mu}
 \mu(\gamma)=(\pi_{\mathcal N})_*
 \left[\pi_M^*\gamma\,
 \left(-\operatorname{ch}_2(\mathscr E)+\frac{c_1(\mathscr E)^2}{6}\right)\right].
\end{equation}
The rank-three table gives $\int_{\mathcal N}R_0\mu(p)=10/3$ and $\int_{\mathcal N}R_0\mu(H)^2=2/9$. Since $R_0D=(\deg D)D$ \cite[Proposition~2.5]{vanBree2023}, both integrands have degree two, and hence
\begin{equation}\label{eqn:math-lowest-check}
 \int_{\mathcal N}\mu(p)=\frac53,\qquad
 \int_{\mathcal N}\mu(H)^2=\frac19,\qquad
 \int_{\mathcal N}e^{x\mu(p)+z\mu(H)}=\frac{30x+z^2}{18}.
\end{equation}
Thus the relative coefficient $30:1$ agrees. Under the direct identification of the point and surface variables, the displayed $c_1=1$, $q^2$ residue coefficient is $-12$ times \eqref{eqn:math-lowest-check}; the measure and observable conventions must therefore be matched before claiming absolute agreement. The same polynomial also occurs in \cite[Eq.~(7.26)]{Bonelli:2020xps}. The identical $c_1=2$, $q^3$ shape is consistent with dualising and tensoring by $\mathcal O(1)$: $(c_1,c_2)=(1,2)$ becomes $(2,3)$ and the determinant-normalised quadratic class is preserved.

The $c_1=0$ sector also contains strictly slope-semistable configurations, so comparison with a moduli space of slope-stable sheaves alone does not test the full JK-weighted series. In particular, a slope-stable torsion-free sheaf $\mathcal E$ with $(r,c_1,c_2)=(3,0,2)$ would have $H^0(\mathcal E)=0$, since a section would give a subsheaf $\mathcal O$ of equal slope. Also $H^2(\mathcal E)=\operatorname{Hom}(\mathcal E,\mathcal O(-3))^*=0$ by stability. Riemann--Roch, however, gives
\begin{equation}\label{eqn:empty-low-charge-sector}
 \chi(\mathcal E)=r+\frac32c_1+\frac12c_1^2-c_2=1,
\end{equation}
contradicting $\chi(\mathcal E)=-h^1(\mathcal E)\leq0$. Therefore this slope-stable locus is empty. This does not imply that the full gauge-theory coefficient must vanish: the JK prescription also includes semistable sectors, whose geometric contributions need not coincide with those of the stable moduli space. The nonzero $q^2$ polynomial is consequently not, by itself, evidence for a failure of unstable-orbit cancellation. Identifying its individual semistable contributions and matching their observable normalisations remain separate questions.

\paragraph{JK weights and semistability.}
The weights of semistable configurations are determined by the Jeffrey--Kirwan prescription and the complete flux-orbit sum. In rank two this procedure reduces to the by now familiar relative factor $1/2$ for strictly semistable contributions \cite{Bershtein:2015xfa,Bonelli:2020xps}. It has been shown in \cite{Bershtein:2015xfa,Bershtein:2016mxz} that this prescription correctly reproduces in the non-equivariant limit the Donaldson invariants for $\mathbb{P}^2$, $c_1=0$ computed in \cite{ellingsrud1995wall}. In rank three no analogous universal multiplicative factor has been established. One therefore evaluates the JK-weighted orbit sums without inserting an additional semistable factor. 

At a generic semistability wall the symmetric boundary prescription averages the two adjacent chamber residues. If only one chamber contributes, this gives half its contribution. In higher rank, several walls and incidence types can enter a single orbit, and the resulting orbit sum need not reduce to a common residue times one numerical factor. At intersections of walls the boundary prescription must be applied to the full chamber expression; the formulas derived for regular parameters do not by themselves fix every such boundary value. This issue is distinct from introducing an extra weight for semistable sheaves. { The differential-geometric derivation above applies to the stable locus. For semistable sectors we use the stated boundary prescription on the full JK expression, before any regular-chamber simplification, without an additional orbit weight. Its geometric justification at boundary strata remains an assumption of this extension \cite{BonelliToAppear}.}

Supporting checks come from consistency of the non-equivariant limit of rank three Donaldson invariants of $\mathbb{P}^2$ and from the refined Vafa--Witten calculation of \cite{KhlaifPiolineTanziniRVWToAppear}. There the rank-three origin residues are summed with the JK prescription, while the mass-pole and mass--instanton residues form a separate contribution. Together they reproduce the rational refined invariants for $c_1=0$ through order $q^5$. This agreement supports the JK treatment and provides no evidence for an additional universal semistable factor. It tests the combined Vafa--Witten answer, however, rather than proving a weight for each individual semistable stratum. The additional mass sectors belong to that theory and are absent in the Donaldson--Witten calculation considered here; they do not modify the JK weights of its flux orbits.

For $c_1=0$, $q^3$, we have not established a coefficient-by-coefficient mathematical match. Higher-rank Donaldson formulae in \cite[Section~5.3]{Gottsche:2020ass} assume $p_g>0$, so they do not directly specialise to $\mathbb P^2$, where $p_g=0$. Consequently those formulae cannot be used to certify the remaining polynomial or to fix its overall normalisation. Two different routes for an independent evaluation of Donaldson invariants on toric surfaces are given by the rank three $u$-plane integral \cite{Marino:1998bm,Furrer:2026aea} and by the extension to rank three of the wall-crossing formulae developed in \cite{gottsche2008instanton}. It would be interesting to pursue this further.

\appendix

\section{Toric geometry and conventions}\label{app:toric}

We collect the toric conventions used in the main text, following \cite{fulton1993introduction,klyachko1990equivariant}. Let $M$ be a smooth compact toric surface.
    \begin{enumerate}

\item The fan of $M$ is specified by cyclically ordered primitive vectors $v_{\divl{1}},\ldots,v_{\divl{\chi}}\in\mathbb{Z}^2$, where $\chi\geq3$ is the Euler characteristic.
\item The vectors of the fan are related by
   \begin{equation}
        v_{\divl{\ell-1}}+v_{\divl{\ell+1}}=h_{\divl{\ell}}v_{\divl{\ell}}
    \end{equation}
    for some integer $h_{\divl{\ell}}$.
\item The surface is covered by $\chi$ affine patches $U_{\patl{\ell}}\cong\mathbb{C}^2$. Their common intersection is the dense torus $U_c\cong(\mathbb{C}^*)^2$.

\item The multiplication action of $(\mathbb{C}^*)^2$ on $U_c$ extends to $M$. In particular, we have an action of the compact torus $T=U(1)^2\subset (\mathbb{C}^*)^2$, to which we refer as the geometric torus.

\item On each patch, we choose coordinates $z_1^{\patl{\ell}},z_2^{\patl{\ell}}$ in which the compact torus acts diagonally:
        \begin{eqnarray}\label{eqn:T-action}
       z_{i}^{\patl{\ell}}\left( (e^{\ii \epsilon_1},e^{\ii \epsilon_2})p\right)= e^{\ii \epsilon_i^{\patl{\ell}}}z_{i}^{\patl{\ell}}(p), \ i=1,2\ \ell=1,\ldots,\chi,\ p\in U_{\patl{\ell}},\   (e^{\ii \epsilon_1},e^{\ii \epsilon_2})\in   T
        \end{eqnarray}

Here $\epsilon_i^{\patl{\ell}}$ are integer linear combinations of $\epsilon_1$ and $\epsilon_2$ defined by the relations
\begin{equation}
    \epsilon_{i}^{\patl{1}}=\epsilon_i\ (i=1,2);\qquad \epsilon_1^{\patl{\ell+1}}=\epsilon_2^{\patl{\ell}}+h_{\divl{\ell+1}}\epsilon_1^{\patl{\ell}} ;\qquad \epsilon_2^{\patl{\ell+1}}=-\epsilon_1^{\patl{\ell+1}}.
\end{equation}
 Each patch contains a unique fixed point $p_{\patl{\ell}}$, at which both local coordinates vanish.
   \item The infinitesimal version of the action (\ref{eqn:action}) is given by the vector field
\begin{equation}\label{eqn:toric-generator}
 V\big|_{U_{\patl{\ell}}}=-\ii \sum_{i=1}^2\epsilon_i^{\patl{\ell}}
 \left(z_i^{\patl{\ell}}\frac{\partial}{\partial z_i^{\patl{\ell}}}
 -\bar z_i^{\patl{\ell}}\frac{\partial}{\partial\bar z_i^{\patl{\ell}}}\right),
 \qquad L_Vz_i^{\patl{\ell}}=-\ii\epsilon_i^{\patl{\ell}}z_i^{\patl{\ell}},
\end{equation}
where  $\epsilon_i^{\patl{\ell}}$ are as above.
       We use the same symbols $\epsilon_{1,2}$ to denote the coordinates on the abelian Lie algebra of $T$, as we used for the coordinates on $T$ itself, but this will lead to no confusion. The minus sign is introduced so that $V$ realises the pull-back action on scalar functions.
        \item $M$ contains exactly $\chi$ $\mathbb{C}^{*2}$-invariant divisors $D_{\divl{\ell}}$ ($\ell=1,\ldots, \chi$). We have:
        \begin{equation}
            D_{\divl{\ell}}\cap D_{\divl{\ell'}}=\begin{cases}
 D_{\divl{\ell}},&\ell'=\ell,\\
 p_{\patl{\ell}},&\ell'=\ell+1,\\
 p_{\patl{\ell'}},&\ell=\ell'+1,\\
 \varnothing,&\text{otherwise},
 \end{cases}
        \end{equation}
        and
        \begin{equation}
            D_{\divl{\ell}}\cap U_{\patl{\ell'}}=\begin{cases}
                \{p\in U_{\patl{\ell'}}: z_{1}^{\patl{\ell'}}=0\},\ \ell'=\ell \\
                \{p\in U_{\patl{\ell'}}: z_{2}^{\patl{\ell'}}=0\},\ \ell'=\ell-1 \ ({\rm mod}\ \chi) \\

                \varnothing, \ \rm{otherwise}.
            \end{cases}
        \end{equation}
           \item The intersection form of the corresponding homology classes $C_{\divl{\ell},\divl{\ell'}}=[D_{\divl{\ell}}]\cdot [D_{\divl{\ell}}]$ is
    \begin{equation}
        C_{\divl{\ell}\divl{\ell'}}=\begin{cases}
            -h_{\divl{\ell}},\ \ell'=\ell,\\
            1, \ \ell=\ell'\pm 1,\\
            0,\ \rm{otherwise}.
        \end{cases}
    \end{equation}

    \end{enumerate}
 
Parenthesised indices $\divl{\ell}$ label divisors and fan vectors; square-bracketed indices $\patl{\ell}$ label patches and fixed points. These cyclic indices are understood modulo $\chi$.

\bibliographystyle{unsrt}
\bibliography{draft-revised-7}

\end{document}